\documentclass[11pt,a4paper]{article}
\usepackage[paperwidth=210mm,paperheight=297mm,textwidth=159mm,textheight=251mm,top=24mm,hcentering,headheight=14pt]{geometry}
\usepackage[T1]{fontenc}
\usepackage{amsmath,amsthm,mathtools}
\usepackage{newtxtext,newtxmath,microtype}
\usepackage{booktabs,array,enumitem,needspace,float,caption}
\usepackage[bottom,hang,flushmargin]{footmisc}
\usepackage{tikz,tabularx}
\usetikzlibrary{arrows.meta,calc}
\usepackage{cite}
\usepackage[section,above,below]{placeins}
\usepackage{etoolbox}
\usepackage{tocloft}
\definecolor{contentsblue}{RGB}{21,66,131}
\definecolor{mswblue}{RGB}{22,66,108}
\definecolor{mswteal}{RGB}{0,99,91}
\definecolor{mswpale}{RGB}{235,242,249}
\definecolor{mswwash}{RGB}{228,242,238}
\definecolor{mswgray}{RGB}{75,84,94}
\newtheorem{auxresult}{Theorem}[section]

\newtheorem{incidencelemma}[auxresult]{Lemma}
\newcommand{\mswsnapshot}{f5b01a9e5c9a5743d003eac9a0337383ea6eee11}
\newcommand{\snapshotlink}{\href{\repositoryURL/tree/\mswsnapshot}{\texttt{f5b01a9}}}
\newcommand{\supplink}[2]{\href{\repositoryURL/blob/\mswsnapshot/#1}{#2}}

\newcommand{\fixedsnapshot}{550b911008cb489397e8dc4a8929d980197ac4ec}
\newcommand{\fixedlink}[2]{\href{\repositoryURL/blob/\fixedsnapshot/data/X10/fixed/#1}{#2}}
\newcommand{\leanlink}{\href{\repositoryURL/blob/655c6a81824651bcbade6729302c93e69dc9ab02/README.md\#geometric-hypotheses-in-section-8}{Lean guide}}
\usepackage[pdfencoding=auto,psdextra,hidelinks,bookmarksnumbered=true,hypertexnames=false]{hyperref}
\hypersetup{bookmarksdepth=2,pdfdisplaydoctitle=true,pdftitle={Higher rank polar MSW indices on compact Calabi\textendash{}Yau threefolds through worldsheet construction},pdfauthor={Zhi-Zhen Wang},pdfsubject={Polar MSW indices on four compact Calabi-Yau hypersurfaces},pdfkeywords={MSW string, D4-D2-D0, Calabi-Yau threefolds, BPS indices}}
\usepackage{bookmark}
\bookmarksetup{depth=2,open,openlevel=1}

\makeatletter
\def\MSWheading{Introduction}
\def\ps@msw{%
  \let\@oddfoot\@empty\let\@evenfoot\@empty
  \let\@mkboth\@gobbletwo
  \def\sectionmark##1{%
    \ifdim\pagetotal>.54\textheight\markright{\MSWheading}\fi
    \gdef\MSWheading{##1}\markright{##1}}%
  \let\subsectionmark\@gobble
  \def\@oddhead{\normalfont\fontsize{9}{11}\selectfont
    \ifodd\c@page
      \hfil\rightmark\hfil\llap{\thepage}%
    \else
      \rlap{\thepage}\hfil Zhi-Zhen Wang\hfil
    \fi}%
  \let\@evenhead\@oddhead}
\makeatother
\newcommand{\compactcontents}{%
  \par\begingroup\small\parskip=0pt
  \vspace{.9em}\noindent{\normalsize\bfseries Contents}\par\vspace{2pt}
  \pdfbookmark[1]{Contents}{contents}
  \color{contentsblue}
  \makeatletter\csname @starttoc\endcsname{toc}\makeatother
  \endgroup}
\newcommand{\PT}{\mathrm{PT}}
\newcommand{\GV}{\mathrm{GV}}
\newcommand{\DT}{\mathrm{DT}}
\newcommand{\Str}{\operatorname{Str}}

\newcommand{\manualhead}[1]{\par\addvspace{8pt}\pdfbookmark[2]{#1}{calculation.\thesection}\noindent\textit{#1.}\enspace\ignorespaces}

\setlist{topsep=4pt,itemsep=2.5pt,parsep=0pt,leftmargin=1.6em}
\makeatletter
\renewcommand{\@seccntformat}[1]{\csname the#1\endcsname.\hspace{.5em}}
\renewcommand{\section}{\@startsection{section}{1}{\z@}
  {-15pt \@plus-4pt \@minus-3pt}{6pt \@plus2pt}{\normalfont\large\bfseries}}
\renewcommand{\subsection}{\@startsection{subsection}{2}{\z@}
  {-10pt \@plus-3pt \@minus-2pt}{4pt \@plus1pt}{\normalfont\normalsize\itshape}}
\renewcommand{\paragraph}[1]{\@startsection{paragraph}{4}{\z@}
  {-7pt \@plus-2pt \@minus-1pt}{-.45em}{\normalfont\normalsize\itshape}*{#1.}}
\makeatother
\newcommand{\newsec}[1]{\Needspace{6\baselineskip}\section{#1}}
\newcommand{\newsub}[1]{\Needspace{4\baselineskip}\subsection{#1}}
\newtheorem{theorem}{Theorem}[section]
\newtheorem{lemma}[theorem]{Lemma}
\newtheorem{proposition}[theorem]{Proposition}
\newtheorem{corollary}[theorem]{Corollary}
\newcommand{\shHom}{\mathcal H\!om}
\newcommand{\repositoryURL}{https://github.com/HaibaraOperator/MSW-worldsheet-for-higher-rank-invariants}
\newcommand{\repositorylink}{\href{\repositoryURL}{\texttt{\repositoryURL}}}
\DeclareRobustCommand{\mswdata}[1]{\href{\repositoryURL/tree/\mswsnapshot/data/#1}{\texttt{data/#1}}}
\newcommand{\mswcoverage}{\href{\repositoryURL/blob/\mswsnapshot/data/X10/X10-coverage.md}{coverage report}}

\newcommand{\oo}{\mathcal O}
\newcommand{\PP}{\mathbb P}
\newcommand{\CC}{\mathbb C}
\newcommand{\ZZ}{\mathbb Z}
\newcommand{\rank}{\operatorname{rk}}
\newcommand{\ch}{\operatorname{ch}}
\newcommand{\gr}{\operatorname{Gr}}
\newcommand{\cD}{\mathcal D}

\newcommand{\cM}{\mathcal M}

\newcommand{\I}{\mathcal I}
\newcommand{\ext}{\operatorname{Ext}}
\newcommand{\shExt}{\mathcal E xt}
\newcommand{\hm}{\operatorname{Hom}}
\newcommand{\im}{\operatorname{im}}

\newcommand{\Sym}{\operatorname{Sym}}
\newcommand{\Hilb}{\operatorname{Hilb}}

\newcommand{\GL}{\mathrm{GL}}

\newcommand{\Om}{\overline\Omega}
\newcommand{\Kbar}{\overline K}

\newcommand{\tagg}[1]{\textup{\textsf{#1}}}
\newcommand{\file}[1]{\texttt{\small\detokenize{#1}}}

\renewcommand{\arraystretch}{1.11}
\allowdisplaybreaks[2]
\numberwithin{equation}{section}
\begin{document}
\setlength{\abovedisplayskip}{8pt plus 2pt minus 3pt}
\setlength{\belowdisplayskip}{8pt plus 2pt minus 3pt}
\setlength{\abovedisplayshortskip}{0pt plus 2pt}
\setlength{\belowdisplayshortskip}{5pt plus 2pt minus 2pt}
\thispagestyle{empty}
\noindent{\raggedright\fontsize{19}{23}\selectfont\bfseries
Higher rank polar MSW indices\\
on compact Calabi--Yau threefolds\\
through worldsheet construction\par}
\vspace{1.15em}

\noindent{\large\bfseries Zhi-Zhen Wang\textsuperscript{1,2}\par}
\vspace{.35em}
{\small\noindent\textsuperscript{1} Beijing Institute of Mathematical Sciences and Applications (BIMSA), Beijing, China\par
\noindent\textsuperscript{2} Trinity College Dublin (TCD), Dublin, Ireland\par
\noindent\href{mailto:wzzphy4869l@gmail.com}{\texttt{wzzphy4869l@gmail.com}}\par}
\vspace{1.1em}
\noindent\textbf{Abstract.}
We compute protected D4--D2--D0 indices on compact Calabi--Yau hypersurfaces by following the flux and point excitations of a wrapped M5-brane to large volume. On the decantic threefold, a compact $(0,4)$ trace reproduces the primitive elliptic genus. For several branes, the relative currents on a split configuration predict the energy at which a matrix of linear open-string fields can contribute. We determine the multiplicities by counting D4 configurations at fixed stability. At rank three an antisymmetric matrix passes the gauge stability test but leaves one D6 mode and one anti-D6 mode unpaired in the bulk. Excluding this orbit cancels a unit contribution from the common base point of the hyperplanes on the decantic $X_{10}$. On this threefold we derive a closed formula for the first $r-2$ neutral coefficients at every D4 charge $r\ge3$. At flux $d>0$ and $r\ge3d+11$, each state below excitation $r-d-2$ has a unique description by a curve and point defects. A second curve occurs at the endpoint. We derive these results at fixed stability, independently of Gopakumar--Vafa inputs and wall crossing, and give a separate DT--PT comparison using a corrected stability bound. We obtain selected polar coefficients through rank ten on all four hypersurfaces. Of $24\,261$ non-zero entries in the decantic extension to ranks 11--50, $2\,300$ follow from direct formulae. The comparison detects discrepancies among the conditional entries. A separate conditional reconstruction fills the decantic polar sectors through rank four. The repository contains the data and partial Lean formalizations.
\par
\compactcontents

\newpage
\section{Introduction}\label{sec:intro}

Counting D4--D2--D0 states gives direct access to the high-genus expansion of the topological string. On the decantic $X_{10}$, a hypersurface of degree $10$ in $\mathbb{P}_{1,1,1,2,5}$, just three terms of the MSW index reproduce the degree-five curve invariants at genera 16, 15 and 14. The same index has an independent description in terms of a moving D4-brane. Already the first excited level tests both descriptions. A point on the brane removes one parameter from its motion, except at the base point where all hyperplanes meet. This exception accounts for one unit in the signed count and hence changes infinitely many Fourier coefficients. For several D4-branes, the count depends on which relative excitations form genuine bound states.

\paragraph{Counting curves and counting particles}
The closed topological string organizes Gromov--Witten (GW) invariants by curve class and genus. Mirror symmetry and the holomorphic anomaly equation give access to high genus, once enough boundary data are known \cite{Candelas,BCOV}. Calculations of the topological string on compact threefolds range from high-genus amplitudes to refined BPS counts \cite{HKQ,HKKW}. On the quintic, orbifold regularity, the conifold gap and constant maps fix 131 of the 151 ambiguity coefficients at genus~51. The nineteen vanishings below degree twenty and the extremal degree-twenty invariant supply the remaining data \cite{HKQ}. In M-theory the same amplitudes organize a spin index of M2-branes wrapped on curves. The resulting Gopakumar--Vafa (GV) invariants separate the particle spectrum from repeated wrappings \cite{GV}. Compactifying one more direction turns momentum into D0 charge. At fixed curve degree it is then natural to sum over D0 charge before expanding in genus.

A D6-brane bound to curves and points leads to Donaldson--Thomas (DT) theory. Stable pairs (PT) separate the part carried by the curve from the degree-zero gas of points \cite{Thomas,MNOP,PT,Bridgeland}. In the one-parameter examples considered here these descriptions suggest two ways of approaching the high-genus end of the expansion. One approach integrates the holomorphic anomaly equation and uses the resulting genus bounds. The other obtains boundary data from the D4 spectrum by applying the wall-crossing formula \cite{KS}. This second approach is particularly effective near the largest allowed genus, where few charge decompositions survive.

\paragraph{From local surfaces to compact threefolds}
For non-compact Calabi--Yau threefolds, a substantial body of explicit calculations is available. The topological vertex computes amplitudes at every genus for toric threefolds \cite{Vertex}. In the local surface geometry $X=\operatorname{Tot}(K_S)$, D4-branes wrapping the compact zero section $S$ admit a gauge-theory description on $S$, namely the Vafa--Witten (VW) invariants of $S$ \cite{LocalD4,VW}. This has led to proposed generating functions at arbitrary rank for several families of surfaces, including $\PP^2$, Hirzebruch surfaces and del Pezzo surfaces \cite{LocalVW,Blowup,RationalBPS,SurfaceBPS,VWIterated}. For elliptically fibred threefolds, T-duality along the fibre relates the topological string free energy to D4 indices. This relation has been tested for three D4-branes on a rational elliptic surface \cite{EllipticCY}.

For compact threefolds, explicit MSW generating series beyond a single unit of D4 charge are known in far fewer examples \cite{AFKP,CYC}. One can see a physical difference already in the zero modes. The zero section of a local del Pezzo surface is rigid, since $H^0(S,K_S)=0$. A hyperplane $P$ on the compact decantic has two complex deformations. A flux that preserves supersymmetry for one position of the brane can lift some of this motion. Counting the bound states therefore requires us to follow the flux and the moving surface together.

\paragraph{The role of the string index}
An M5-brane wrapped on a divisor gives a string in five dimensions. On a circle its magnetic charge is the D4 charge, its tensor flux carries D2 charge and its left-moving level measures momentum after subtracting the diagonal flux energy \cite{MSW,MMT}. Supersymmetry turns this spectrum into a modified elliptic genus. The first explicit calculations on compact hypersurfaces combined modularity with counts of low-energy states \cite{GSY,GY}. A reconstruction from polar terms explains why so few states can determine an infinite series \cite{Farey,Modern}. The resulting relations among the polar coefficients test proposed ground state multiplicities \cite{Space}.

There are two complementary ways to find these polar terms. In four dimensions a state can be assembled from constituents whose stability depends on the background moduli \cite{DM,Stability,Flows}. Following the allowed splittings relates polar indices to D6 and anti-D6 bound states \cite{Split,Meiosis,Multicentre}. In particular the refinement of the point count on the decantic led to the prediction $-575$ \cite{Meiosis}. This correction is illustrated in \cite{AGMP,AFKPS}. In two dimensions the aim is to construct a supersymmetric trace with the correct charge lattice and fermion zero modes. This approach has also been effective for strings stretched between five-branes and for strings of six-dimensional theories, where the trace resolves the spectrum into representations of current algebras \cite{Mstrings,Minimal,CL}.

For several units of magnetic charge, the string itself can split. The statistics of identical constituents and generalized DT theory lead to the rational weight $1/k^2$ for a $k$-fold cover \cite{MPS,JS,KS}. The modular behaviour of the resulting series has a precursor in the duality of twisted gauge theory on $\PP^2$ \cite{VW}. For wrapped branes, duality requires a mock modular completion with contributions from lower magnetic charges \cite{ABMP,AP}. The modular anomaly determines how those lower charges enter and has led to explicit solutions for the anomalous part \cite{ABanomaly,ABmock}. The polar multiplicities supply the boundary data for this reconstruction. On compact one-parameter threefolds, the modular bootstrap provided a systematic test of proposed values across the thirteen one-parameter complete intersections and found an integral modular series for ten of them \cite{AGMP}.

\paragraph{From relations between indices to a direct count}
Stability inequalities and wall-crossing formulae relate rank-zero DT invariants to curve counts \cite{BMT,Toda,FT,FT1,Feyz}. For sufficiently polar charges, the theorem of \cite[Thm.~1.1]{Feyz} expresses the index as a sum of products of rank-one DT and PT invariants. Klemm et al.~\cite[Sect.~4.1 and App.~A.6]{AFKPS} strengthen the numerical range and combine wall crossing with high-genus calculations. In the primitive sector they use PT invariants to fix the polar terms and then use modularity in the reverse direction to obtain more curve invariants. The extension to two D4-branes on the decantic tests depth-one mock modularity \cite{AFKP}. More recently the rank-two quintic and the rank-three decantic have provided tests at depths one and two, respectively \cite{CYC}. The rank-three series extends the direct integration on the decantic from genus~95 to genus~120 \cite[Sect.~6.4]{CYC}. Further examples extend the primitive calculation beyond the usual hypergeometric families \cite{DetCY}.

Here we keep the large-volume stability condition fixed. We determine the support, flux and point defects of each contributing D4-brane. The direct count is independent of GV tables and wall-crossing identities. In the common range the two methods address the same index. The geometric argument also identifies the individual branes, the degenerations that change the count and the first state requiring a second flux curve. Section~\ref{sec:uniform} compares the two descriptions explicitly. We state the additional relation used when translating a primitive index into PT or GV data.

\paragraph{The distinction at three branes}
A configuration of branes and antibranes can bind through a matrix of open-string fields. The gauge theory tests how the matrix acts on every fixed subspace of the Chan--Paton indices. Pairing all bulk modes requires the matrix to have full rank at a generic point of the threefold. At rank three two effects enter at the same energy. The common zero of the linear fields contributes an extra unit to the point count. The antisymmetric matrix passes the subspace test. Its position-dependent kernel leaves two bulk modes unpaired, so the support condition removes one orbit. These units cancel. At higher rank one has to remove all bound configurations containing the excluded factor.

\paragraph{Results at arbitrary rank}
On the decantic, the energy needed to introduce a second flux curve grows with the D4 charge. This gives two counting rules that apply at arbitrary rank. For $r\ge3$, the first $r-2$ neutral coefficients count point defects on a moving surface. Each defect removes one independent parameter of its equation (Theorem~\ref{thm:neutral}). At fixed positive flux $d$ and $r\ge3d+11$, every state below excitation $r-d-2$ has a unique description by one degree-$d$ curve and point defects. The excitation is the sum of the genus lost by the curve and the point charge. A second curve becomes possible precisely at the upper endpoint (Theorem~\ref{thm:fixedflux}).

\paragraph{Results and organization}
Section~\ref{sec:observable} presents the main results at arbitrary rank, the low-lying coefficients and their multicover convention. Section~\ref{sec:method} derives the flux threshold in the relative string lattice and separates it from the constraints of modularity. Section~\ref{sec:bound} follows one unit of string momentum into the D4 description. Sections~\ref{sec:geometry} and \ref{sec:one} count the charged states and carry out the rank-three test. Section~\ref{sec:higher} treats the first corrections to this picture. Section~\ref{sec:uniform} proves the results of Sect.~\ref{sec:early} and classifies the first corrections. Section~\ref{sec:other} follows the construction through three further hypersurfaces. Section~\ref{sec:conclusion} discusses the outlook.

Appendices~\ref{app:profiles} and~\ref{app:static} supply the finite-rank tests and the numerical bound for the decantic. Appendix~\ref{app:oct} treats the octic, and Appendices~\ref{app:filtered} and~\ref{app:others} give the projection and flux bounds for the quintic and sextic. Appendices~\ref{app:otherdata} and~\ref{app:highdata} collect the higher-rank tables.

The \href{\repositoryURL}{repository}\footnote{\repositorylink\newline
The snapshot \snapshotlink{} contains the partial Lean formalizations of Theorems~\ref{thm:neutral} and~\ref{thm:fixedflux}, selected MSW coefficients through rank~50 for the decantic (\mswdata{X10}) and through rank~10 for the quintic (\mswdata{X5}), sextic (\mswdata{X6}) and octic (\mswdata{X8}), and the PT and GV data used in the worldsheet comparisons.} gives the full list of computed coefficients. The coverage tables specify the range in each charge sector and the assumptions used in the calculation.

\newsec{Charges and results for the decantic}\label{sec:observable}
\newsub{Two uses of rank}
We use the charge conventions of Klemm et al.~\cite{AFKPS} and \cite{CYC}. All the MSW states below have zero D6 charge. They are \emph{rank-zero DT} states, including the state of a single wrapped D4-brane. We use \emph{rank} on its own for the magnetic charge $r>0$. An irreducible surface in the class $rH$ can carry one abelian gauge field and still have rank $r$ in this convention.

We work over $\CC$ with smooth hypersurfaces $X$ in the smooth locus of the ambient projective space with its given weights, polarized by $H=\oo_X(1)$ with $\operatorname{Pic}(X)=\ZZ H$. We write $\kappa=H^3$, $c_2=c_2(X)\cdot H$ and $e_X=\chi_{\rm top}(X)$. A surface $\cD_r$ of class $rH$ has two useful Euler characteristics. For $r>0$,
\begin{equation}
 \chi(\cD_r)=c_L(r)=\kappa r^3+c_2 r,\qquad
 \chi_{\cD_r}=m_r=\frac{\kappa r^3}{6}+\frac{c_2 r}{12}.
 \label{eq:chi}
\end{equation}
The first is topological for a smooth representative. The second is holomorphic and counts the independent degree-$r$ equations, $h^0(X,\oo_X(rH))$. We set $m_0=1$ for the constant equation. A support $P\in|rH|$ is specified by one such equation up to scale.

In the charge basis of \cite{AFKPS} we write $\gamma=(p^0,p^1,q_1,q_0)=(0,r,q_1,q_0)$. The object $F$ records the D4 worldvolume gauge and defect data. Its Chern character on $X$ is $(0,rH,\ch_2,\ch_3)$. Including the curvature contribution to the D0 charge gives
\begin{align}
 q_1&=-H\cdot\ch_2=\tfrac12\kappa r^2-d,&
 q_0&=\int_X\ch_3+\tfrac1{24}c_2r,&
 \hat q_0&=q_0-\frac{q_1^2}{2\kappa r},\nonumber\\
 \mu&=q_1-\tfrac12\kappa r^2=-d\pmod{\kappa r},&
 E&=\frac{c_L(r)}{24}-\hat q_0,&
 \delta_d&=\left\{\frac{d^2}{2\kappa r}-\frac{rd}{2}\right\}.
 \label{eq:charges}
\end{align}
Under an integral flux shift by $H$ the charges change by $(\Delta q_1,\Delta q_0)=(-\kappa r,-q_1+\kappa r/2)$. The combination $\hat q_0$ is invariant. Thus $d$ measures displacement from the reference brane $\oo_P$, whereas $\mu$ is a residue. The notation $\{x\}=x-\lfloor x\rfloor$ fixes the fractional part of $E$. Charge conjugation identifies $\mu$ with $-\mu$, so $0\le d\le\lfloor\kappa r/2\rfloor$ suffices. Our main example is the decantic $X_{10}$, a degree-ten hypersurface in $\PP(1,1,1,2,5)$. It has $(\kappa,c_2,e_X)=(1,34,-288)$. The residue group is trivial for $r=1$ and has order $r$ in general. At $r=4$ the three independent choices $d=0,1,2$ give $q_1=8,7,6$.

\newsub{The Fourier coefficients and their charges}
We count the protected index at the large-volume attractor point, with $B$-field $-q_1H/(\kappa r)$ and K\"ahler class sent to infinity along $H$. We write $\Om_{r,\mu}(\hat q_0)=\Om_\infty(\gamma)=\Om_H(\gamma)$ as in \cite{AFKPS}. With $q=e^{2\pi i\tau}$ the generating series is
\begin{equation}
 \begin{aligned}
 h_{r,\mu}(\tau)&=\sum_{\hat q_0\le \chi(\cD_r)/24}
             \Om_{r,\mu}(\hat q_0)\,q^{-\hat q_0},\\
 h_{r,-d}(\tau)&=q^{-c_L(r)/24+\delta_d}\sum_{j\ge0}\Om_{r,-d}[j]\,q^j,
 & \Om_{r,-d}[j]&=\Om_{r,-d}\big(c_L(r)/24-\delta_d-j\big).
 \end{aligned}
 \label{eq:level}
\end{equation}
Brackets only abbreviate the argument in tables and level-by-level formulae. In the integer convention of \cite{AFKPS}, $n=E-\mu^2/(2\kappa r)-r\mu/2$. For the lift $\mu=-d$ one has $E=\delta_d+j$ and $\chi(F)=m_r-n$. The polar terms have $\hat q_0>0$. A D0 defect at fixed flux lowers $\hat q_0$ by one, so it increases $j$ by one. The index $j$ starts at the first \emph{allowed} Fourier power. The first nonvanishing Fourier grade is $j_*$. A zero records a vanishing coefficient. An empty cell gives no value.

\paragraph{Three measures of excitation}
The current algebra fixes the fractional shift $\delta_d$. The geometry determines the first energy $E_0$ of the configurations in the specified sector. In a sector where their net index is non-zero at $E_0$ the conversion is
\[
 \begin{array}{lll}
 \text{Energy above the reference vacuum} & E=\delta_d+j,\\
 \text{First non-zero Fourier grade} & j_*=\lfloor E_0\rfloor,\quad E_0=\delta_d+j_*,\\
 \text{Excitation above the flux ground state} & i=E-E_0=j-j_* .
 \end{array}
\]
For example, at $(r,d)=(6,2)$ on $X_{10}$, $E_0=10/3$ and $\delta_2=1/3$. The term at $j=3$ is the ground state of that sector, with $i=0$. States of opposite sign can cancel in the index.

\newsub{Main results at arbitrary D4 charge}\label{sec:early}
The cost of introducing a second flux curve grows with the D4 charge. The following two results concern a fixed decantic in the open family $\mathcal U_{10}$ specified in Sect.~\ref{sec:proj}. They describe individual branes on that threefold. Equality of numerical indices under deformation alone would give less information.

\paragraph{Neutral sector \textup{(Theorem~\ref{thm:neutral})}}
For every $r\ge3$ the first $r-2$ neutral coefficients are integral and obey
\begin{equation}
 \boxed{\displaystyle
 \Om_{r,0}[j]=\Omega_{r,0}[j]
 =(-1)^{m_r-1}(m_r-j)\,[t^j]\prod_{\ell\ge1}(1-t^\ell)^{288\ell},
 \qquad 0\le j<r-2 .}
 \label{eq:neutralpreview}
\end{equation}
The product counts point defects, including coincident ones. In this range the defects impose $j$ independent conditions on the $m_r$ coefficients of the surface equation. Dividing by overall scale gives Euler number $m_r-j$. At rank ten, for example, this determines grades zero through seven. At $j=r-2$ two degree-one curves can compete with the points for $r\ge4$. Proposition~\ref{prop:twolevels} treats the first two corrections.

\paragraph{Fixed positive flux \textup{(Theorem~\ref{thm:fixedflux})}}
For $d>0$ we measure the excitation $i$ above the least flux energy,
\[
 E_0(r,d)=\frac{(r-1)d(r-d)}{2r},\qquad i=E-E_0(r,d).
\]
If $r\ge3d+11$ and $0\le i<r-d-2$, every contributing configuration is stable and has a unique description by a degree-$d$ curve $C$ on the D4 surface and $p$ point defects. The energy budget is
\[
 i=\underbrace{1+\tfrac12 d(d+1)-g(C)}_{\text{loss of genus}}
       +\underbrace{p}_{\text{point charge}} .
\]
At fixed $i$ there are at most $i+1$ ways to divide this budget, independently of $r$ (Corollary~\ref{cor:fixeddepth}). The upper endpoint of the single-curve range is sharp. At $i=r-d-2$ there are also configurations with two curves of degrees $1$ and $d+1$.

\Needspace{14\baselineskip}
\paragraph{From energy to multiplicity}
The MSW trace specifies the charge sector and the energy to be counted. We compute its coefficient at large volume. Theorems~\ref{thm:neutral} and~\ref{thm:fixedflux} use stability and the geometry of the support. At ranks four through nine on $X_{10}$ some exclusions use finite computer-assisted tests (Appendices~\ref{app:profiles} and~\ref{app:static}). Lean checks deductions from stated inputs. The geometric bounds and finite enumerations are supplied separately, as detailed in the \leanlink{}. The dashed arrow leads to modular reconstruction and the PT/GV conversion.
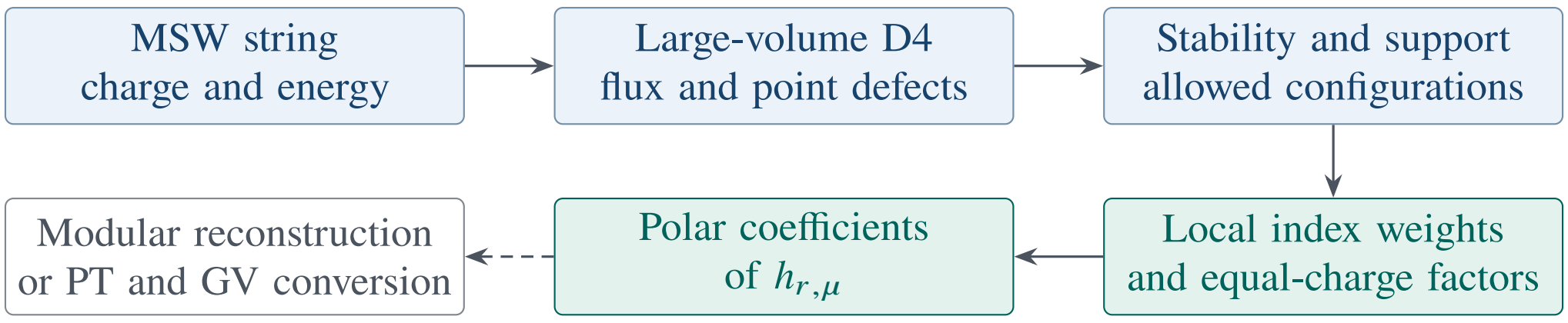
\begin{center}
\begin{tikzpicture}[x=1cm,y=1cm,>=Stealth,
 stage/.style={rounded corners=2pt,draw=mswblue!60,fill=mswpale,text=mswblue,
   align=center,minimum height=10mm,inner sep=3pt,font=\small},
 arr/.style={->,line width=.6pt,mswgray}]
 \node[stage,text width=3.73cm] (s) at (0,0) {MSW string\\charge and energy};
 \node[stage,text width=3.73cm] (g) at (4.72,0) {Large-volume D4\\flux and point defects};
 \node[stage,text width=3.73cm] (c) at (9.44,0) {Stability and support\\allowed configurations};
 \node[stage,text width=3.73cm,draw=mswteal,fill=mswwash,text=mswteal] (w) at (9.44,-1.64) {Local index weights\\and equal-charge factors};
 \node[stage,text width=3.73cm,draw=mswteal,fill=mswwash,text=mswteal] (m) at (4.72,-1.64) {Polar coefficients\\of $h_{r,\mu}$};
 \node[stage,text width=3.73cm,draw=mswgray!70,fill=white,text=mswgray] (a) at (0,-1.64) {Modular reconstruction\\or PT and GV conversion};
 \draw[arr](s)--(g); \draw[arr](g)--(c); \draw[arr](c)--(w); \draw[arr](w)--(m); \draw[arr,densely dashed](m)--(a);
\end{tikzpicture}
\end{center}

\newsub{Low-lying coefficients through rank ten}\label{sec:earlydata}
Table~\ref{tab:dec} lists the leading coefficients of each independent series through rank ten. For small ranks the calculations in Sects.~\ref{sec:bound}--\ref{sec:higher} identify the contributing configurations directly.

\begin{table}[!tp]
\centering\small\renewcommand{\arraystretch}{1.025}
\caption{Leading polar indices of $X_{10}$ for one to ten D4-branes. Each row gives up to three consecutive values of $\Om_{r,-d}$, beginning at $j_*$. Grades $0\le j<j_*$ vanish. Blank cells carry no prediction. Appendix~\ref{app:highdata} gives the full ranges for these ranks. Unmarked values are direct counts. Superscript \tagg{S} denotes a connected matrix count after division by the gauge group, \tagg{L} marks the local model of Sect.~\ref{sec:local} (the first neutral excess is also computed intrinsically in Proposition~\ref{prop:twolevels}), and \tagg{A} also assumes the collision weights for a pair of points in Sect.~\ref{sec:two}.}\label{tab:dec}
\begin{tabular*}{\linewidth}{@{\extracolsep{\fill}}rrrrrrr@{}}
\toprule
$r$&$d$&$\delta_d$&$j_*$&$\Om[j_*]$&$\Om[j_*+1]$&$\Om[j_*+2]$\\
\midrule
1&0&$0$&0&$3$&$-575$&\\
\addlinespace[2.2pt]
2&0&$0$&0&$7$&$-1728$&\\
&1&$1/4$&0&$(-21/4)^{\mathrm{S}}$&$1430$&\\
\addlinespace[2.2pt]
3&0&$0$&0&$13$&$(-10\,313/3)^{\mathrm{L}}$&\\
&1&$2/3$&0&$33$&$-11\,500$&\\
\addlinespace[2.2pt]
4&0&$0$&0&$-22$&$6048$&$(-3\,261\,233/4)^{\mathrm{L}}$\\
&1&$1/8$&1&$57$&$-20\,505^{\mathrm{L}}$&\\
&2&$1/2$&1&$-204$&$(1\,324\,971/16)^{\mathrm{L}}$&\\
\addlinespace[2.2pt]
5&0&$0$&0&$35$&$-9792$&$1\,344\,816$\\
&1&$3/5$&1&$93$&$-34\,500$&$12\,640\,330^{\mathrm{A}}$\\
&2&$2/5$&2&$336$&$-139\,562^{\mathrm{L}}$&\\
\addlinespace[2.2pt]
6&0&$0$&0&$53$&$-14\,976$&$2\,078\,352$\\
&1&$1/12$&2&$-144$&$54\,050$&$-20\,048\,042^{\mathrm{A}}$\\
&2&$1/3$&3&$528$&$-222\,783$&\\
&3&$3/4$&3&$-738$&$321\,320^{\mathrm{L}}$&\\
\addlinespace[2.2pt]
7&0&$0$&0&$77$&$-21\,888$&$3\,056\,400$\\
&1&$4/7$&2&$213$&$-80\,500$&$30\,072\,063^{\mathrm{A}}$\\
&2&$2/7$&4&$792$&$-336\,765$&\\
&3&$1/7$&5&$1116$&$-490\,806^{\mathrm{L}}$&\\
\addlinespace[2.2pt]
8&0&$0$&0&$-108$&$30\,816$&$-4\,319\,712$\\
&1&$1/16$&3&$303$&$-115\,000$&$43\,146\,873^{\mathrm{A}}$\\
&2&$1/4$&5&$-1140$&$487\,014$&\\
&3&$9/16$&6&$1620$&$-716\,094^{\mathrm{L}}$&\\
&4&$0$&7&$-2322$&$1\,051\,960$&\\
\addlinespace[2.2pt]
9&0&$0$&0&$147$&$-42\,048$&$5\,909\,040$\\
&1&$5/9$&3&$417$&$-158\,700$&$59\,708\,299^{\mathrm{A}}$\\
&2&$2/9$&6&$1584$&$-678\,711$&\\
&3&$0$&8&$2268$&$-1\,005\,750^{\mathrm{L}}$&\\
&4&$8/9$&8&$3267$&$-1\,485\,120$&\\
\addlinespace[2.2pt]
10&0&$0$&0&$195$&$-55\,872$&$7\,865\,136$\\
&1&$1/20$&4&$-558$&$212\,750$&$-80\,192\,168^{\mathrm{A}}$\\
&2&$1/5$&7&$2136$&$-917\,037$&\\
&3&$9/20$&9&$-3078$&$1\,367\,820^{\mathrm{L}}$&\\
&4&$4/5$&10&$4455$&$-2\,029\,664$&\\
&5&$1/4$&11&$-6240$&$2\,882\,988$&\\
\bottomrule
\end{tabular*}
\end{table}

For example, the $r=6$, $d=2$ row of Table~\ref{tab:dec} gives
\[
 h_{6,-2}=q^{-35/2+1/3}\big(528\,q^3-222783\,q^4+O(q^5)\big).
\]
The first three allowed coefficients vanish. Appendix~\ref{app:highdata} gives $222$ polar coefficients in $35$ independent series through rank ten. The \mswcoverage{} for \mswdata{X10} separates zeros from missing grades. Of the $24\,261$ non-zero entries at ranks 11--50, $2\,300$ follow from direct formulae, $5\,050$ use proposed deformations and $16\,911$ assume intersection weights. The last group includes $4\,546$ entries with an additional rank-two boundary assumption. In these rows \texttt{cell=S} ($376$ entries) and \texttt{T7}--\texttt{T50} ($4\,170$) identify this assumption. For example, \texttt{cell=S} at $(r,d,j)=(11,3,16)$ flags the boundary assumption. At $(2,1,0)$ it has the meaning of the printed superscript in $(-21/4)^{\mathrm S}$, a connected matrix count (Table~\ref{tab:dec}).

\paragraph{Modular reconstruction}
Once the lower-rank series and modular anomaly are fixed, two solutions differ by a weakly holomorphic vector-valued modular form of weight $-3/2$ \cite{AGMP}. For $X_{10}$ at rank four, Appendix~\ref{app:highdata} gives four direct counts and two vanishing coefficients that reduce the dimension from $25$ to $19$. Including the four inputs marked by local models reduces it to $15$. The later \fixedlink{FOLD.md}{fixed-geometry calculation} uses the first non-polar coefficient of the middle sector as in Sect.~\ref{sec:responses}. At rank two on $X_6$ and $X_8$ the electronic coefficients already give uniqueness if the modular solution exists. The \href{\repositoryURL/blob/655c6a81824651bcbade6729302c93e69dc9ab02/README.md\#modular-ambiguity-at-fixed-anomaly}{repository README} explains the count.

\newsub{Rational indices and multicovers}\label{sec:fractions}
A rational Fourier coefficient and an integral one-particle index have different normalizations. In the shifted lattice the precise multicover statement is \cite{JS,MPS,ABMP}
\begin{equation}
 \Om(\gamma)=\sum_{k\mid g(\gamma)}\frac{\Omega(\gamma/k)}{k^2},\qquad
 g(\gamma)=\gcd\!\left(r,q_1-\frac{\kappa r}{2},\chi(F)\right).
 \label{eq:multicover}
\end{equation}
For $k$ identical constituents, $r/k$, $\kappa(r/k)^2/2-q_1/k$ and $\chi(F)/k$ must all be integral. In the second test, replacing the quadratic shift by the linear one of \eqref{eq:multicover} changes the result by $\kappa(r/k)(r/k-1)/2\in\ZZ$. The lower-charge level is
\begin{equation}
 E'=\frac{E}{k}-\frac{\kappa r^3}{24k}(1-k^{-2}).
 \label{eq:threshold}
\end{equation}
A non-zero multicover correction therefore needs both $E\ge\kappa r^3(1-k^{-2})/24$ and an occupied state at the lower charge.

At four branes the two fractional entries have $(d,j)=(0,2)$ and $(2,2)$, with $(q_1,\chi(F))=(8,20)$ and $(6,16)$, respectively. Using the integral constituents in each case gives
\begin{align}
 \Om_{4,0}[2]&=-815310+\frac{7}{4}=-\frac{3261233}{4},\\
 \Om_{4,-2}[2]&=82812+\frac{-6}{4}+\frac{3}{16}=\frac{1324971}{16}.
\end{align}
In the second line the double constituent has $d=1$ at rank two. Its rational index $-21/4$ already includes the double cover of a primitive brane. Using it in place of $-6$ would count the last summand twice.

In the connected spin trace a cycle of $k$ identical particles contributes a symmetry factor $1/k$. The unrefined limit of $(y-y^{-1})/(y^k-y^{-k})$, with $y$ the spin fugacity, gives a further $1/k$. Their product explains the weight $1/k^2$ in \eqref{eq:multicover}. Modular covariance constrains the generating series as a whole. Integrality after multicover inversion tests the assignment of the charge lattice.

\newsec{From the MSW string to a counting prescription}\label{sec:method}
\newsub{The BPS states in the MSW index}
Sections~3.1--3.3 review the protected trace, the primitive construction of \cite{Count} and its conversion to curve counts using \cite{AFKPS}. We then study relative fluxes and a modular constraint at higher charge.\par
An M5-brane wrapped on a four-dimensional smooth surface $P$ of class $rH$ gives a string, which we compactify on a circle. Its position in the three non-compact spatial directions is a free field. Its position \emph{inside} $X$ is dynamical too. Since the normal line of $P$ is its canonical bundle $K_P$, small displacements are holomorphic two-forms on $P$. There are $n_r=m_r-1$ complex displacements. The modes of the self-dual two-form on the M5 supply their partners and carry quantized flux \cite{MSW,MMT}. These two roles of the tensor field account for both the moduli counted below and the charge grading of the answer.

Writing $h_r=H|_P$, the self-dual directions are $h_r$ and the real and imaginary parts of the $n_r$ holomorphic two-forms. They give $1+2n_r$ right-moving bosons. The other $c_L(r)-3-2n_r$ two-form modes move to the left. Including the three translations and the twisted fermions gives the following local split in the order (left bosons, right bosons, real right fermions),
\begin{equation}
 (3,4,4)_{\rm cm}+n_r(4,4,4)_{\rm hyp}+
 \ell_r(1,0,0)_{\rm ch},\qquad \ell_r=8n_r+9-\kappa r^3 .
 \label{eq:localsplit}
\end{equation}
Thus $c_R(r)=6m_r=\kappa r^3+c_2r/2$. This split counts harmonic fields. Quantization also requires their allowed momenta to fit together in one integral lattice \cite[Sect.~2]{Count}. Flux along $h_r$ belongs to a current of level $h_r^2=\kappa r$. The characteristic class $rh_r$ gives the half-integral shift in \eqref{eq:charges}. The flux orthogonal to this current changes the energy of the internal state.

In this convention $E$ is the left-moving level $L_0$ after separating the diagonal current, so that $L_0-c_L/24=-\hat q_0$. An index projects onto the right-moving ground states and sums the left-moving excitations with their fermion signs. The ordinary Ramond supertrace vanishes because of the four universal fermion zero modes. The modified genus saturates these zero modes with a quadratic helicity insertion \cite{GSY}. After removing the translation volume, its decomposition has the form
\begin{equation}
 Z_r(\tau,\bar\tau,u)
   =\sum_{\mu\bmod\kappa r}\widehat h_{r,\mu}(\tau,\bar\tau)\,
       \Theta^{\rm amb}_{r,\mu}(\tau,\bar\tau,u).
 \label{eq:genusdecomp}
\end{equation}
Here $\Theta^{\rm amb}$ sums the shifted diagonal fluxes $q_1\in\mu+\kappa r^2/2+\kappa r\ZZ$, including the right-moving Gaussian and the charge fugacity $e^{2\pi iuq_1}$. The hat allows for the modular completion when strings can split. The holomorphic part is normalized as in \eqref{eq:level}. For one brane, with $\bar{q}=e^{-2\pi i\bar\tau}$, the physical charge sum includes the spin phase \cite{GSY,GY,Count},
\[
 \Theta^{\rm amb}_{1,\mu}
 =\sum_{Q\in\mu+\kappa/2+\kappa\ZZ}
 e^{\pi i Q}\bar{q}^{\,Q^2/(2\kappa)}e^{2\pi iu Q}.
\]
This is a right-moving sum. For $Q=\mu+\kappa/2+\kappa k$ the phase is $e^{\pi i\kappa/2}(-1)^{\mu+\kappa k}$. The internal trace is
\begin{equation}
 J_\mu(\tau)=\Str_{\mathcal K_\mu,\,\bar L_0=c_R^{\rm int}/24}
      q^{L_0-(c_L(1)-3)/24}=\eta^3 h_{1,\mu}(\tau).
 \label{eq:internal}
\end{equation}
The three free left oscillators restore the factor $\eta^{-3}$. Thus the worldsheet specifies the supersymmetric trace, the charge to hold fixed and the vacuum shift before one counts any surfaces. It also distinguishes a change in D2 flux from a unit of oscillator momentum.

\newsub{The primitive decantic at rank zero in DT theory}\label{sec:primitive}
At $r=1$ the residue is unique and the internal central charges are $(32,12)$. Two hypermultiplets account for the moving surface. The other 24 left bosons admit a concrete current interpretation. On a special hyperplane with coordinates $(s,t,y,z)$ of weights $(1,1,2,5)$ one may take
\[
 z^2=y^5+[st(s-t)]^3(s+t).
\]
Near each of the three triple zeros the equation is locally $z^2=y^5+w^3$. Resolving it gives eight shrinking two-spheres with the $E_8$ intersection matrix up to sign. A transverse term linear in the omitted coordinate keeps the threefold smooth there. After reversal of the intersection sign the three root lattices are orthogonal, and their roots have squared length two. For vanishing right momenta each root gives a chiral vertex operator of weight one. Together with the eight Cartan currents per lattice these operators generate three level-one $E_8$ algebras \cite{Count,Wrapped}. This enhancement occurs at a special surface. As the surface moves, the cycle dual to a flux $v$ orthogonal to $h_1$ sweeps out a three-chain $\Xi_v$. We write $\delta P\in H^0(P,N_{P/X})$ for an infinitesimal normal displacement of the surface and $\Omega_X$ for the holomorphic three-form on $X$. The flux superpotential and its variation are \cite{MMT,DM,Count}
\[
 W_v=\int_{\Xi_v}\Omega_X,\qquad
 \mathrm dW_v(\delta P)=\int_P v\wedge(\iota_{\delta P}\Omega_X)|_P .
\]
Here $\iota_{\delta P}\Omega_X$ contracts the three-form with a vector field lifting the displacement. Its restriction to $P$ is a two-form independent of the lift, since a three-form of type $(3,0)$ vanishes on three vectors tangent to a complex surface. The right-moving energy of this momentum is proportional to the squared norm of $\mathrm dW_v$. A supersymmetric state therefore requires $v$ to remain of type $(1,1)$. This condition couples the choice of flux to the position of the D4-brane.

\paragraph{The compact trace}
We calculate the trace in a compact $(0,4)$ model that realizes the two hypermultiplets on a pair of four-tori and the 24 chiral bosons on the three current lattices \cite{Count,Wrapped}. On a flat hyperk\"ahler four-torus $T^4$ we choose $k\ne0$ with $2k=0$. We quotient $(T^4)^2$ by the simultaneous translation $R(x,y)=(x+k,y+k)$. Inversion $a:(x,y)\mapsto(-x,y)$ and exchange $b:(x,y)\mapsto(y,x)$ generate a dihedral group of order eight. Their action on the right fermions preserves four supercharges. On the left currents we choose
\[
 \widehat a=(1,B,C),\qquad \widehat b=P_{12}D,\qquad
 C=e_1e_2e_3e_4,\qquad D=e_1e_5e_6e_7 .
\]
Here $B$ shifts by $(1,1,1,1,0,0,0,0)/2$, $P_{12}$ exchanges the first two factors and $e_i^2=-1$ in the Clifford realization of the third. The spinor states distinguish $CD$ from $DC=-CD$. The two reflection classes and the order-four subgroup have current anomaly residues $(1,1,2)$, equal to those of the right fermions. We use the phases $\epsilon((ab)^2,a)=\epsilon((ab)^2,b)=-1$ and trivial mixed torsion with $R$. Translation acts trivially on the currents, but its twisted sectors must be summed.

For a given spatial twist the projection averages the commuting temporal twists. Fermion zero modes kill the identity pair. Inversion on $T^4$ fixes the $2^4=16$ solutions of $2x=0$. The commuting pairs lie in $\langle a,(ab)^2\rangle$, generate $\langle ab\rangle$, or belong to the remaining pairs in $\langle b,(ab)^2\rangle$. The common centre is counted in the first group. With $\chi_{E_8}=E_4/\eta^8$, the compact trace of \cite{Count} decomposes as
\begin{equation}
 \begin{array}{lr}
 \text{inversion subgroup} &2\chi_{E_8}^4-2560\chi_{E_8}\\
 \text{primitive order-four pairs}&\chi_{E_8}^4-992\chi_{E_8}\\
 \text{remaining exchange pairs}&-8\chi_{E_8} .
 \end{array}
 \label{eq:orbits10}
\end{equation}
The leading term $3$ comes from the first two orbits. At the next level $\chi_{E_8}=q^{-1/3}(1+248q+\cdots)$ gives $3\cdot4\cdot248-3560=-584$ in the compact trace. Restoring the translations adds $3\cdot3=9$. Hence
\begin{equation}
 \begin{aligned}
 \eta^3h_{1,0}&=3\chi_{E_8}^4-3560\chi_{E_8},\qquad
 \eta^{35}h_{1,0}=3E_4^4-3560E_4\Delta
       =\frac{203E_4^4+445E_4E_6^2}{216},\\
 h_{1,0}&=q^{-35/24}
       (3-575\,q+271955\,q^2+206406410\,q^3+\cdots).
 \end{aligned}
 \label{eq:decJ}
\end{equation}
Here $\Delta=\eta^{24}=(E_4^3-E_6^2)/1728$. The weight-sixteen forms $E_4^4$ and $E_4\Delta$ start with $1$ and $q$, respectively. The first two levels therefore fix the whole series, explaining the effect of one extra state in the introduction. The projected trace reproduces the primitive answer of \cite{AFKPS}.

\paragraph{Selection of the compact theory}
The central charges, supersymmetry and cancellation of the finite anomaly constrain the orbifold action. For all four hypersurfaces, known polar data guided the choice of quotient, current lift and discrete phases \cite[Sect.~12]{Count}. With these choices fixed, the trace reproduces $-575$ on the decantic. Section~\ref{sec:bound} derives this coefficient independently at large volume.

\paragraph{The first excited level}
The twist decomposition of \cite[App.~C]{Count} makes the one-unit correction particularly transparent. The untwisted internal trace begins with $3-64q$ after removing its vacuum power. The two reflections have eight and two fixed surfaces in the translation quotient, with current multiplicities $32$ and $2$. The normal fermions give a minus sign and the two even cohomology groups give a factor of two. Restoring the three free oscillators gives
\[
 -64-2(8\cdot32+2\cdot2)+3\cdot3=-575 .
\]
This separates the internal contribution from the momentum oscillators in \eqref{eq:decJ}.

\newsub{Reading higher genus from the string}
The direction of the calculation can now be reversed. We write $\PT(Q,m)$ for a stable-pair invariant of curve degree $Q$ and Euler characteristic $m$, and $\GV_Q^{(g)}$ for the genus-$g$ multiplicity. On the decantic we set $L=Q(Q+1)/2$, $K=L-Q+3$ and $H_j=\Om_{1,0}[j]$. Under the hypotheses of the primitive wall formula and the PT/GV correspondence in \cite[Sects.~3 and 4.2]{AFKPS}, for $Q\ge3$ and
\begin{equation}
 0\le j<\min\{Q(Q-1)/6,\ Q-2\}
 \label{eq:strip}
\end{equation}
one obtains the triangular system
\begin{equation}
 \begin{aligned}
 \PT(Q,-L+j)&=(-1)^{K+1+j}(K-j)H_j,\\
 \PT(Q,-L+j)&=\sum_{a=0}^j
 \binom{2(L-a)}{j-a}\GV_Q^{(L+1-a)} .
 \end{aligned}
 \label{eq:ptgv}
\end{equation}
The factor $K-j$ is the absolute charge pairing with the D6 constituent. It is important to keep it separate from the string multiplicity $H_j$.

To see the range directly, the first inequality on $j$ places $\alpha=-3m/(2Q)$ above $Q/2+1$. The degree $e$ left on the PT side then satisfies $e<(Q-1)/2$. The support bounds on the two constituents require $j\ge e(Q-1-e)$ for $e>0$. This costs at least $Q-2$, leaving only the empty pair. A proper splitting of $Q$, including a repeated cover, loses at least $Q-1$ in the maximal power of the genus expansion because $\sum_{i<k} Q_iQ_k\ge Q-1$. The only remaining contribution of genus $g$ is the coefficient of $t^m$ in $t^{1-g}(1+t)^{2g-2}$. These steps give \eqref{eq:ptgv}.

For $Q=5$ we have $L=15$, $K=13$. From the first three coefficients in \eqref{eq:decJ} the stable-pair counts are $39,6900,2991505$. Successive subtraction gives
\begin{equation}
 \begin{aligned}
 \GV_5^{(16)}&=39,\\
 \GV_5^{(15)}&=6900-30\cdot39=5730,\\
 \GV_5^{(14)}&=2991505-\tbinom{30}{2}39-28\cdot5730=2814100 .
 \end{aligned}
 \label{eq:gv5}
\end{equation}
The third line uses a \emph{non-polar} term of the primitive genus. For $Q=10$ the same procedure reaches, for example, $\GV_{10}^{(51)}=193210634123311$ at $j=5$. All 63 entries of \cite[Table~4]{AFKPS} with $3\le Q\le15$ in the range \eqref{eq:strip} agree with this calculation, as recorded in \supplink{data/GV\%26PT/worldsheet/high_genus.csv}{\file{high_genus.csv}}. This comparison tests the wall formula and the PT/GV conversion for a single D4-brane. For any fixed $j$, increasing $Q$ eventually brings that grade into \eqref{eq:strip}. The primitive trace thus supplies boundary data at arbitrarily high genus. For compact elliptically fibred Calabi--Yau threefolds, a complementary approach uses Wilson loop expectation values in local gauge theories to compute the refined BPS multiplicities of wrapped M2-branes \cite{HKKW}.

\newsub{Relative modes of several M5-branes}\label{sec:m5}
At higher D4 charge the first sign of an interaction is the excess of the central charges over those of $r$ separate strings. Near $r$ copies of a primitive surface $P$, the relative theory has type $A_{r-1}$ \cite{HMM,OSTY}. The $j$th coefficient in the degree-$r$ equation for the sheets is a section of $K_P^j$. Restricting degree-$j$ equations to $P$ gives
\begin{equation}
 \sum_{j=1}^r h^0(K_P^j)=\sum_{j=1}^r(m_j-m_{j-1})=rm_1-1+d_r,\qquad
 d_r=\frac{\kappa(r^3-r)}6 .
\end{equation}
The same cubic excess appears in both chiralities \cite{MSW,HMM,OSTY},
\begin{equation}
 (c_L(r),c_R(r))-r(c_L(1),c_R(1))=(6d_r,6d_r).
 \label{eq:cubic}
\end{equation}

\paragraph{The physical excitation of a split charge}
For a split $r=a+b$ the two components have D2 charges $Q_a,Q_b$ with $Q_a+Q_b=q_1$. Removing the diagonal current isolates a relative current of level $D=D_{a,b}=\kappa abr$ \cite[Sect.~10]{Count},
\begin{equation}
 \frac{Q_a^2}{2\kappa a}+\frac{Q_b^2}{2\kappa b}
   =\frac{q_1^2}{2\kappa r}+\frac{L^2}{2D},
 \qquad L=bQ_a-aQ_b .
 \label{eq:relativecharge}
\end{equation}
The D0 charges are additive in a decay or an extension, $q_0=q_{0,a}+q_{0,b}$. By \eqref{eq:charges}, the change of vacuum energy is $\kappa(r^3-a^3-b^3)/24=D/8$. The subtraction of the diagonal current in the bound state differs from the two separate subtractions by the last term of \eqref{eq:relativecharge}. Consequently the physical grade changes by
\[
 \boxed{\displaystyle E_r-E_a-E_b=\frac D8-\frac{L^2}{2D}.}
\]
Here $E_a,E_b$ are the energies at the actual constituent charges. Equal D2 slopes $Q_a/a=Q_b/b$ set $L=0$. This is the case relevant to the square matrices of linear forms and to identical constituents in a multiple cover.

\paragraph{Flux matching at the intersection}
Two smooth transverse components $P_a,P_b$ meet on a curve $C$. Adjunction gives $K_C=\oo_C(rH)$, of degree $D$. Locally the smoothing is $uv=t\,s$ with $s|_C$ a canonical differential. A simple zero of this section gives a node in the total space. For $D$ simple zeros we choose the resolution which blows up $P_a$ at those points. With $h_a,h_b$ the restrictions of $H$ and $e_\alpha$ the exceptional curves, the two classes of the double curve are
\[
 C_a=b h_a-\sum_{\alpha=1}^D e_\alpha,\qquad C_b=a h_b,\qquad
 h_a e_\alpha=0,\quad e_\alpha e_\beta=-\delta_{\alpha\beta}.
\]
In this lattice description we use integral classes $f$ with the sign of the D2 charge, so $f=-v$ in the flux convention of Sect.~\ref{sec:bound}. For an integer lift $\mu$ the classes are $f'_a=f_a-\sum_\alpha z_\alpha e_\alpha$ and $f_b$, where $h_a f_a=m$ and $h_b f_b=\mu-m$. Equality of degrees along the common curve requires
\[
 b m-\sum_\alpha z_\alpha=f'_a C_a=f_b C_b=a(\mu-m).
\]
This is a necessary lattice condition. Gluing actual bundles also requires an isomorphism of their restrictions. In the charge sequence with quotient on $P_a$ the kernel on $P_b$ is twisted by $-C_b$. Thus $Q_a=m+\kappa a^2/2$ and $Q_b=\mu-m+\kappa ab+\kappa b^2/2$. The sum is $q_1=\mu+\kappa r^2/2$. Twisting the gluing classes by $(C_a,-C_b)$ changes the lift. Together these observations give
\begin{equation}
 \sum_{i=1}^{D} z_i=rm-a\mu=S_{\rm flux},\qquad L=S_{\rm flux}-D/2,\qquad
 (m,z)\sim(m+\kappa ab,z+{\bf1}_D).
 \label{eq:exjoin}
\end{equation}
The equivalence records a flux coset. Under one such change $S_{\rm flux}\mapsto S_{\rm flux}+D$ and $L\mapsto L+D$. The traceless vector $z-(S_{\rm flux}/D){\bf1}_D$ is invariant, whereas the current norm changes by
\[
 \frac{(L+D)^2-L^2}{2D}=L+D/2=S_{\rm flux} .
\]
Only the fractional grade is invariant under this identification of relative lattice vectors. At fixed total charge the total MSW energy is fixed, and the constituent energies in the additive formula must be evaluated in their specified lifts.

For $0\le S_{\rm flux}<D$ the minimum of $\tfrac12\sum_\alpha(z_\alpha-S_{\rm flux}/D)^2$ is attained at $S_{\rm flux}$ ones and $D-S_{\rm flux}$ zeros, since any two entries differing by two or more can be brought closer together. Adding the relative current gives the minimum lattice norm in this representative,
\[
 \frac{(S_{\rm flux}-D/2)^2}{2D}+\frac{S_{\rm flux}(D-S_{\rm flux})}{2D}=\frac D8 .
\]
The first term is the energy of the relative current. The second gives the change in MSW grade for these lifts.

For example, on $X_{10}$ two transverse hyperplanes give
\[
 0\longrightarrow\oo_P(-H)\longrightarrow\oo_{P+P'}
          \longrightarrow\oo_{P'}\longrightarrow0 .
\]
The two spectral-flow vacua have D2 charges $3/2$ and $1/2$. They give $D=2$ and $|L|=1$. The union is the neutral rank-two vacuum, with $E_2-E_1-E_1=1/4-1/4=0$. The lattice norm $1/4$ is entirely in the relative current.

\paragraph{Equal slopes}
An equal-slope channel has $L=0$. Equation~\eqref{eq:exjoin} therefore gives a selection rule at fixed total charge,
\[
                   a\mu+D/2\equiv0\pmod r .
\]
For $X_{10}$ the $1+2$ channel at rank three requires $\mu=0\bmod 3$. At rank four the $1+3$ channel requires $\mu=2\bmod 4$, while $2+2$ requires even $\mu$. Thus two states with the same D4 charge can admit different decay channels. This restriction follows equally from quantization of the constituent D2 charges. Since $3abr=r^3-a^3-b^3$, successive joins at an allowed common slope cost
\begin{equation}
 \sum_{\rm joins}\frac{D}{8}=\frac{\kappa(r^3-r)}{24}=\frac{d_r}{4}.
 \label{eq:treeweight}
\end{equation}

On $X_{10}$ three primitive sheets can each carry D2 charge $3/2$. The first join costs $1/4$ and gives the middle residue at rank two ($D=2$, $q_1=3$). The next costs $3/4$ and gives the neutral residue at rank three ($D=6$, $q_1=9/2$). The total cost equals that of a single point defect. This explains why a matrix of linear fields competes with a point in $\Om_{3,0}[1]$. The same test admits the antisymmetric matrix. Its exclusion in Sect.~\ref{sec:quiver} requires the bulk pairing condition. For $k$ identical integral clusters of size $r/k$, the cost to join the clusters is $\kappa r^3(1-k^{-2})/24$, the multicover threshold in \eqref{eq:threshold}. Together with the lower-charge indices, this explains the two fractional entries of Sect.~\ref{sec:fractions} at energies $2$ and $5/2$. Equation~\eqref{eq:square} recovers this grading from the open-string charges.

\paragraph{The flux threshold for successive splittings}
Consider the decantic and choose $\mu=d$ by charge conjugation. Split the string successively into primitive strings, keeping the lattice marking at each step. For a splitting tree $T$ let $e_T(d)$ be the least grade carried by the relative fluxes alone, with the primitive strings in their flowed vacua. At a join $T=(A,B)$ of charges $a,b$, write $[s]_D$ for the least nonnegative residue and put $H_D(s)= [s]_D(D-[s]_D)/(2D)$. The preceding minimum and \eqref{eq:exjoin} give
\[
 e_1=0,\qquad
 e_T(d)=\min_{m\bmod ab}\{e_A(m)+e_B(d-m)+H_{abr}(rm-ad)\}.
\]
Each child uses its own residue. Maximizing these separate minima over the splitting trees gives
\[
 \max_T e_T(d)=f(r,d):=\frac{(r-1)d(r-d)}{2r},\qquad 0\le d\le r .
\]
Indeed, write $d=x+y$ with $0\le x\le a$ and $0\le y\le b$. Taking $m=x$ and using induction bounds $e_T$ above by
\[
 f(a,x)+f(b,y)+H_{abr}(bx-ay)=f(r,d)-\min\{x(b-y),y(a-x)\}.
\]
Successively splitting off one sheet attains equality. For $a=1$, $b=r-1$ and $1\le d\le b$, subtract $f(r,d)$ from the expression being minimized. At $m=0$ it vanishes. For $1\le m\le d$ it is $(m-1)(d-m)$, and for $d\le m<b$ it is $(b-m)(m-d)$. The vacuum gives the endpoints.

At $(r,d)=(4,2)$ the $2+2$ splitting allows $E=1/2$, whereas $1+3$ first allows $3/2$. The latter agrees with the zero at $j=0$ and the onset at $j=1$ in Table~\ref{tab:dec}. Through rank ten, $\lfloor f(r,d)\rfloor$ reproduces the $111$ initial zeros in $35$ sectors. The maximization compares different degenerations of the brane. A flux on an irreducible surface need not extend to every degeneration. Establishing the same lower bound for all stable configurations, including coincident sheets, requires the large-volume argument of Sects.~\ref{sec:bound}--\ref{sec:uniform}.

\newsub{How modularity constrains the multiplicities}\label{sec:responses}
On the local patches $\CC^2/(\ZZ/m)$, $m=2,3$, the invariants $uv,u^m,v^m$ obey $(uv)^m=u^mv^m$. Including the half-canonical shift gives the zero-mode characters \cite{CL,Count}
\begin{equation}
 \chi_m(t)=\frac{t(1-t^{2m})}{(1-t^2)(1-t^m)^2},\qquad
 \chi_2(t)\chi_3(t)\sim\frac1{6(1-t)^4}\qquad(t\to1).
 \label{eq:zerocharacter}
\end{equation}
The four complex zero modes give a fourth-order pole. The compact trace is finite. The two polar data $3,-575$ fix the numerator in $M_{16}$. The next coefficient $271955$ in \eqref{eq:decJ} is tested by point pairs and flux graphs in Sect.~\ref{sec:two}.

\paragraph{A constraint across three charge sectors}
At rank four on $X_{10}$, two solutions with the same lower ranks and MSW anomaly differ by a weakly holomorphic vector of weight $-3/2$ \cite{AGMP,AP,ABanomaly,ABmock}. Suppose they agree through grade seven. Since $c_L(4)/24=25/3$, the exponents at grade eight are $-1/3,-5/24,1/6$. The first two are polar and the last is the first non-polar term of the middle sector. Set
\begin{equation}
 \theta_d=\sum_{n\equiv d\; (4)}q^{n^2/8},\qquad
 \mathcal D_{1/2}=q\frac{d}{dq}-\frac{E_2}{24},\qquad d=0,1,2.
 \label{eq:rankfourtheta}
\end{equation}
Multiplication by $\eta^8=q^{1/3}(1+O(q))$ removes the poles of the difference. To see why only one direction remains, take the columns $\theta,\mathcal D\theta,\mathcal D^2\theta$, raising the weight by two at each step with $\mathcal D_k=q\partial_q-kE_2/12$ \cite{AGMP}. Their determinant has weight $15/2$ and leading power $q^{5/8}$ with non-zero coefficient, twice the Vandermonde in $0,1/8,1/2$. Dividing by $\eta^{15}$ gives a bounded weight-zero form with trivial character, hence a non-zero constant. Cramer's rule now gives holomorphic scalar coefficients of weights $2,0,-2$ for the pole-free vector. At the cusp each row has at least the leading power of the corresponding theta component. Only the weight-zero coefficient survives. From the leading terms $1,q^{1/8},2q^{1/2}$ of $\theta$, the vector $-24\eta^{-8}\mathcal D_{1/2}\theta$ gives
\begin{equation}
 \big(\delta\Om_{4,0}[8],\,\delta\Om_{4,-1}[8],\,\delta\Om_{4,-2}[8]\big)
                =\lambda(1,-2,-22).
 \label{eq:lastdirection}
\end{equation}
Let $(a,b,c)$ be the three grade-eight coefficients of any reference solution with these lower grades. If the middle-sector count gives $C$ in the same normalization, then $\lambda=(c-C)/22$. The two remaining polar coefficients are
\[
        \Om_{4,0}[8]=a+\frac{c-C}{22},\qquad
        \Om_{4,-1}[8]=b-\frac{c-C}{11}.
\]
Thus a single non-polar input fixes both polar entries. As a check, $\eta^{-8}=q^{-1/3}(1+8q+\cdots)$ and $E_2=1-24q+\cdots$ give the next changes $\lambda(-16,-66,-224)$ at grade nine. Proper covers are fixed by the lower ranks, so the changes are identical for the integral indices.

\newsec{From the MSW trace to the D4 index}\label{sec:bound}
\newsub{Flux and point contributions to the left-moving energy}\label{sec:bridge}
The spatial circle of the MSW string serves as the M-theory circle. The wrapped M5 becomes a D4 on the same surface $P$. The component of the M5 two-form with one leg on the circle becomes the D4 gauge field, and momentum along the circle becomes D0 charge \cite{MSW,MMT,GSY}. The normal modes counted in \eqref{eq:localsplit} still move $P$ inside $X$. They are among the collective coordinates we must quantize. The worldsheet construction is reviewed in \cite{Count}.

We fix a D4 charge $r$, a lift $\mu=-d$ and a level $E=\delta_d+j$. In the one-parameter geometries considered here we use the large-volume attractor identification of \cite[Sect.~2.6]{AFKPS}. With the $B$-field of Sect.~\ref{sec:observable} the quantity to compute is
\begin{equation}
 \big[q^{\,E-c_L(r)/24}\big]h_{r,-d}
 =\Om_{r,-d}[j]=\Om_H(0,r,q_1,q_0).
 \label{eq:oneindex}
\end{equation}
The left side uses the holomorphic part of the trace in \eqref{eq:genusdecomp}. At $r=1$ we restore the three free oscillators by $h_{1,\mu}=\eta^{-3}J_\mu$. On the right, the generalized DT index counts semistable sheaves. For a smooth brane the two descriptions can be compared mode by mode. For singular supports we use the right-hand side of \eqref{eq:oneindex} as the large-volume prescription. A left-moving flux contributes to the level and gives a mass to some of these modes through the right-moving ground state condition.

\paragraph{Flux and point defects}
We begin with an abelian gauge field on a smooth surface $P$ of class $rH$. Its integral flux relative to the reference brane $\oo_P$ is $v$. The point defects form a collection $Z$ of total multiplicity $p$. The surface, its flux and the defects can be recorded together in one sheaf
\[
 F=\iota_*(\mathcal L\otimes\I_{Z/P}),\qquad
 \iota:P\hookrightarrow X,\qquad c_1(\mathcal L)=v .
\]
Here $\mathcal L$ is the gauge line bundle. The factor $\I_{Z/P}$ imposes vanishing at the defects, and $\iota_*$ extends these data by zero off $P$. In particular $F$ has rank zero on $X$ for every $r$. Products of fluxes denote intersections on $P$. With $h_r=H|_P$ we have $h_r^2=\kappa r$ and $d=v\cdot h_r$. Including the reference flux shift and curvature in \eqref{eq:charges} gives
\[
 q_1=-h_r\cdot\big(v-\tfrac r2 h_r\big),\qquad
 q_0=\frac{c_L(r)}{24}+\frac12\big(v-\tfrac r2 h_r\big)^2-p .
\]
The term $q_1^2/(2\kappa r)$ is precisely half the square of the component along $h_r$. Removing it from $q_0$ implements the same separation as the ambient theta function in \eqref{eq:genusdecomp}. The entire reference shift lies in that direction. What remains is
\begin{equation}
 \boxed{\displaystyle E=\delta_d+j=p-\tfrac12 v_\perp^2,\qquad
 v_\perp=v-\frac{d}{\kappa r}h_r .}
 \label{eq:fluxbudget}
\end{equation}
The right-moving ground state condition $\mathrm dW_{v_\perp}=0$ of Sect.~\ref{sec:primitive} requires $v_\perp$ to stay of type $(1,1)$ as $P$ moves. Orthogonality to the K\"ahler class then makes its harmonic representative anti-self-dual. Its energy $-v_\perp^2/2$ is nonnegative. Each bound point lowers $q_0$ by one at fixed $q_1$, and so costs one unit of left-moving energy.

\paragraph{Massless surface modes in a flux background}
Consider a smooth flux curve $C\subset P$. A displacement $u\in H^0(K_P)$ of the wrapped brane restricts to $\rho u\in H^0(K_P|_C)$. The curve can follow it precisely when $\partial\rho u=0$, where $\partial$ is the connecting map of
\[
 0\longrightarrow N_{C/P}\longrightarrow N_{C/X}\longrightarrow K_P|_C\longrightarrow0 .
\]
At a supersymmetric configuration the quadratic coupling in the worldsheet superpotential is, up to orientation,
\[
  {\rm Hess}\,W_{[C]}(u,w)=\langle\partial\rho u,\rho w\rangle_C .
\]
Indeed, lift $\rho u$ locally to motions of $C$ in $X$. Their differences give the cocycle $\partial\rho u$. Dividing the local normal displacements by a local equation of $C$ gives the simple poles in $\oo_P(C)$. The boundary map of $0\to\oo_P\to\oo_P(C)\to N_{C/P}\to0$ sends this cocycle to the first variation of $[C]^{0,2}$ \cite{Bloch}. By adjunction and Serre duality this map is $\rho^\vee$. Differentiating $\mathrm dW$ in Sect.~\ref{sec:primitive} gives the pairing. Thus when $\rho$ is onto, the surviving surface modes are exactly the displacements that carry the curve along.

On $X_{10}$ take $C$ cut out by two linear forms and $r\ge3$. The Koszul sequence gives surjectivity of $\rho$. Here $K_C=\oo_C(2)$ and $N_{C/P}=\oo_C(2-r)$ has no sections. Of the $h^0(\oo_C(r))=r-1$ restrictions, $h^0(N_{C/X})=2h^0(\oo_C(1))=2$ are absorbed by motions of $C$. The flux therefore lifts $r-3$ complex modes. At rank four this leaves $20$ of $21$ modes, two for the curve and $18$ for its supporting surface. They parametrize the $\PP^{18}$ bundle over $\PP^2$ of Sect.~\ref{sec:geometry}. Quantizing this compact family gives the spin trace $3\cdot19=57$.

\paragraph{From collective coordinates to an index}
For a general D4 configuration $F$ the charge identity
\begin{equation}
 E=m_r-\chi(F)-\frac{rd}{2}+\frac{d^2}{2\kappa r}
 \label{eq:intrinsicE}
\end{equation}
follows from Sect.~\ref{sec:observable} and remains valid on singular or coincident sheets. Here $\chi(F)$ is the holomorphic Euler characteristic of the gauge and defect data. It fixes the charge of \emph{one} configuration. To obtain the index we must count the \emph{space} of configurations at that charge.

We first treat the case in which every semistable configuration is stable and the moduli space $\cM_\gamma$ of gauge-inequivalent solutions is smooth and compact of complex dimension $D$. After removing the universal spacetime multiplet, the ground states of the supersymmetric quantum mechanics on $\cM_\gamma$ are harmonic forms. A form of degree $k$ has $2J_3=k-D$ under the spatial spin action \cite[Eq.~(4.22)]{QQ}. If $b_k$ counts these forms, the spin trace gives
\[
 \Om_H(\gamma)=\sum_k(-1)^{k-D}b_k(\cM_\gamma)
              =(-1)^D e(\cM_\gamma).
\]
For example, the unfluxed hyperplanes on the decantic move in $\PP^2$. Its three harmonic forms have degrees $0,2,4$. All three enter with a plus sign, accounting for the vacuum coefficient of \eqref{eq:decJ}.

On a singular moduli space of stable configurations one uses the weighted Euler number $\int_{\cM_\gamma}\nu_{\cM_\gamma}\,de$ \cite{Behrend,JS}. This sums the Euler numbers of regions with constant local weight, multiplied by that weight. At a singular point the light fields and their superpotential determine $\nu_{\cM_\gamma}$, as in Sect.~\ref{sec:local}. When strictly semistable configurations occur, the connected rational count also includes the multicover weights of Sect.~\ref{sec:fractions}.

\newsub{Stability at large volume}
Stability tests the possible constituents of $F$. The \emph{purity} condition requires each non-zero sub-configuration to carry D4 charge. This excludes independent components supported entirely on curves or points. A possible sub-configuration $A$ of D4 charge $s$ must obey the large-volume test
\begin{equation}
 \big(\lambda(A),\,\chi(A)/s\big)
 \ \le_{\rm lex}\ \big(\lambda(F),\,\chi(F)/r\big),
 \qquad
 \lambda(F)=-\frac{q_1}{\kappa r}=-\frac r2+\frac{d}{\kappa r}.
 \label{eq:stability}
\end{equation}
\looseness=-1 The slopes determine the ordering unless they agree. At equal slope the second number decides the comparison. The two numbers are the charge-dependent terms in $\chi(F(t))/r=\kappa t^2/2+\kappa\lambda(F)t+\chi(F)/r$. This is Gieseker semistability. Stability requires strict inequality for every proper non-zero sub-configuration. Equality of both entries is where identical or mutually aligned constituents can enter the rational count.

We can read the slope difference directly from the string. For a split with $a=s$ and $b=r-a>0$ we write $Q_a=q_1(A)$ and $Q_b=q_1-Q_a$. The relative charge $L$ in \eqref{eq:relativecharge} gives
\[
 \lambda(A)-\lambda(F)
 =-\frac{bQ_a-aQ_b}{\kappa ar}=-\frac{L}{\kappa ar}.
\]
The current energy $L^2/(2D)$ is insensitive to the sign of $L$. Stability sees the sign because it matters which constituent is the sub-configuration. At $L=0$ the slopes agree. Since $\chi(F)=q_0+c_2r/24$, the second comparison then tests the D0 charge per unit of D4 charge. Equal slopes still allow a finite cost for recombining the wrapped M5-branes. In the first join of Sect.~\ref{sec:m5}, $Q_a=Q_b=3/2$ gives $L=0$, and the entire $1/4$ comes from flux in the complementary lattice.

\paragraph{Removing the point charge}
In the smooth example of \eqref{eq:fluxbudget}, forgetting $Z$ leaves the line bundle $\mathcal L$. The same operation on a general $F$ gives its minimal completion $F^{**}$, the Cohen--Macaulay (CM) hull. This completion changes the gauge data only at a finite set of points. Writing $\oo(t)=\oo_X(tH)$ and $F^\vee_r=\shExt^1_X(F,\oo(-r))$, it is obtained by applying this dual twice. The quotient $F^{**}/F$ records the missing point data. Its length $p$ includes multiplicities at collisions. Since $\chi(F)=\chi(F^{**})-p$, equation \eqref{eq:intrinsicE} gives
\[
  (r,d,E)_F=(r,d,E_{\rm hull}+p).
\]
The slope test is unchanged, since one can intersect any sub-configuration of the hull with $F$. The constant term can change, which is why we impose the full test again after adding the points. Below we write $F$ for the CM configuration when bounding the hull. Its normalized dual $G=F^\vee_r$ has the same energy and opposite $d$. Duality reverses the order of the possible constituents and preserves slope semistability.

\paragraph{The first test for a surface}
A non-zero section of $F$ is a map from the trivial brane $\oo_X$. Its image is the unfluxed brane $\oo_{P_s}$ on some surface of class $sH$. Purity ensures that the image is cut out locally by one equation. Comparing its slope $-s/2$ with \eqref{eq:stability} gives
\begin{equation}
 s\ge r-\frac{2d}{\kappa r}.
 \label{eq:section}
\end{equation}
For $0\le d<\kappa r/2$ the section must fill the entire surface. At $d=0$ a section in either orientation fixes the hull to be $\oo_P$. A leftover quotient could only be a point excitation, already removed in the completion. For $d>0$ the dual has no section. At the middle residue a section on $P_{r-1}$ ties in slope, so we must also compare the constant terms.

\newsub{Two projections of the wrapped surface}\label{sec:proj}
We now classify the possible hulls at energy at most $E$. To follow the flux as sheets meet, we project them onto a common base and retain the open strings that mix them. Each position suppressed by the projection appears again as a matrix field on the base.

We use the following presentation of the decantic,
\begin{equation}
 X_{10}=\{z^2=f_{10}(x_0,x_1,x_2,y)\}
       \subset\PP(1,1,1,2,5).
 \label{eq:decantic}
\end{equation}
We normalize the coefficient of $y^5$ to one. The three linear coordinates vanish together at a single point $p_*$ and give local coordinates there after trivializing $H$. We can shift $y$ by a general quadratic. On the double octic the same projection uses degrees $(b_0,w)=(1,4)$ for $(y,z)$ instead of $(2,5)$. In both cases $b_0=2/\kappa$.

\paragraph{Choice of complex structure}
We state the decantic results on the following open family $\mathcal U_{10}$ of smooth members. Over $\PP^2_x$ the monic quintic in $y$ meets the strata of prescribed root multiplicities transversely. Thus the extra collisions in codimension two are a triple root or two double roots. We also require the eleven equations for the rational graphs of Sect.~\ref{sec:graph} to have independent differentials at their finite solutions. These are general conditions since varying the coefficients gives arbitrary values of the five lower coefficients at a fixed $x$, and varying the pure degree-ten part gives every binary decic on a fixed line. Generic smoothness applied to the two incidence problems gives the stated open conditions. They are used in the graph count. By contrast, a pencil curve over any direction is integral already because a monic quintic in $y$ cannot be a square. Throughout Sect.~\ref{sec:uniform} and Appendices~\ref{app:profiles} and~\ref{app:static} we fix $X$ in $\mathcal U_{10}$. General choices of projection and hyperplane are made on that fixed $X$.

The first projection forgets $z$ and retains the sheet label. The second drops a general linear coordinate $x_2$. The two maps are
\[
 X\xrightarrow{\ \pi\ }W=\PP(1,1,1,b_0)\dashrightarrow B=\PP(1,1,b_0).
\]
The dashed arrow forgets $x_2$. We choose its centre $[0:0:1:0]$ off the projected support so that the composite is finite there. We use the smooth weighted projective stacks (Deligne--Mumford stacks) for $W,B$. In physical terms a field on an orbifold chart includes the action of its stabilizer. In particular $\oo_B(-5)$ is a line bundle with odd character at $o=[0:0:1]$ for $b_0=2$. Length at $o$ is the length on the local cover divided by two.

Push the CM hull forward to $B$ and call the result $U$. After base change to a smooth chart of $B$, the two local parameters cut out a finite fibre. On the hull they form a regular sequence by the CM condition. Thus $U$ has depth two over the regular local ring of the chart and is free there. Its rank is $2r$, the generic fibre length with brane multiplicities. At $o$ the two choices of $y^{1/2}$ pair the lifts even above $p_*$, where $z=\pm1$ on $y=1$. The involution exchanges the local modules in each pair since $X$ has trivial stabilizers. Its trace on $U_o$ is zero, including for a thickened support. We therefore take slope filtrations and saturations equivariantly on these charts.

The two suppressed positions become commuting matrices of degrees $1,w$ obeying $z^2=f_{2w}$. Their eigenvalues locate separated sheets. At coincidence, off-diagonal fields can bind the sheets, so a constituent must be invariant under both matrices.

A single brane with equation $x_2=L(x_0,x_1)$ on the decantic illustrates the construction. In the basis $1,z$ we have
\[
 U=\oo_B\oplus\oo_B(-5),\qquad
 x_2=L\,{\bf1}_2,\qquad
 z=\begin{pmatrix}0&f_{10}(x_0,x_1,L,y)\\1&0\end{pmatrix}.
\]
The first summand has the higher slope. The field $x_2$ preserves it, while $z$ maps it into the second summand. The two fields together therefore rule it out as a destabilizing constituent.

For a block of $n$ fields of total degree $p$ on the plane, the slope is $p/n$. The mean slope of $U$ and its transformation under the normalized dual are
\begin{equation}
 m=-\frac{r+w-1}{2}+\frac d{\kappa r},\qquad
 U(G)=U(F)^*(-r-w+1).
\end{equation}
The shift from the threefold slope is common to all invariant sub-configurations. The duality formula follows from $K_B=\oo_B(1-w)$.

\paragraph{Energy as a variance}
We first select the largest block of maximal slope preserved by $x_2$. Repeating this step on the quotient gives blocks of sizes $N_j$ in order of decreasing slope $\beta_j$. Within each block we repeat the construction without requiring invariance under $x_2$. This separates the individual slope components of fields that can mix under $x_2$. The finer blocks have sizes $n_i$, slopes $\alpha_i$ and discriminants $\Delta_i=c_1^2-2n_i\ch_2$ in units of $H_B^2$. The left-moving energy takes a simple form in these variables,
\begin{equation}
 \boxed{\displaystyle
 \frac4\kappa E=2V(r)+\frac{w^2r}{2}
    -\sum_i n_i(\alpha_i-m)^2+\sum_i\frac{\Delta_i}{n_i}},
 \qquad V(a)=\frac{a^3-a}{12}.
 \label{eq:variance}
\end{equation}
For the unfluxed divisor the degree shifts are $\ell$ and $\ell+w$ for $0\le\ell<r$. Their sum of squared deviations gives the first two terms. At fixed flux the total degree changes by $b_0d$. Inserting the projected ranks and degrees into the index formula for $\chi(F)$ and completing the square gives \eqref{eq:variance}. The orbifold trace vanishes for both configurations, so it cancels in the subtraction.

Each $\Delta_i$ is nonnegative by the slope discriminant bound. On $B=\PP(1,1,2)$ this follows by pulling back to $\PP^2$ along $[u:v:t]\mapsto[u:v:t^2]$. The first destabilizing block would be preserved by the sheet exchange and would descend after saturation. At equality the pullback splits into equal line bundles. After twisting, the action is trivial on the fixed line $t=0$, so the splitting descends. Extensions of the resulting lines split since $H^1(\oo_B(j))=0$. To interpret the minus sign in front of the variance, recall that the $\alpha_i$ measure degrees per field on the auxiliary plane. For example, the unfluxed hyperplane has two fields of degrees $0,-5$ mixed by $z$ into a single brane. Their variance cancels the constant term exactly. Physical orthogonal flux on a smooth sheet costs $-v_\perp^2/2$ as in \eqref{eq:fluxbudget}. Since curvature within each block raises or preserves $E$, a low level requires a large spread of degrees. The two position fields bound this spread from above.

\newsub{Bounds on the projected slopes}
For a block $A$ preserved by $x_2$, the subspace $A^-$ consists of vectors in $A$ that $z$ sends back into $A$ with the appropriate twist. The larger space is $A^+=A+zA(-w)$. Since $z^2=f_{2w}$ and the operators commute, both $A^\pm$ are preserved by both operators. They are genuine D4 sub-configurations. With $D(A)=\deg_B A-m\rank_B A$ one has
\[
 D(A^+)=2D(A)-D(A^-)-w\rank_B(A/A^-).
\]
Stability gives $D(A^\pm)\le0$, hence $2D(A)\le w\rank_B(A/A^-)\le w\rank_B A$. Applying this relation first to the highest block and then to the dual gives
\begin{equation}
 m-\frac w2\le\beta_j\le m+\frac w2 .
 \label{eq:wslopes}
\end{equation}
A gap greater than $w$ would prevent $z$ from connecting the two sides. Within a block a gap greater than one similarly prevents $x_2$ from connecting them. In either case the upper states would form a forbidden invariant sub-configuration. Thus the variance within a block of size $N$ is at most $V(N)$, attained by consecutive unit steps. This follows by writing the variance as a sum of squared pairwise differences with each slope repeated according to its multiplicity.

If two blocks of size $r$ differ in slope by exactly $w$, equality forces $A^-=0$. The map $A\oplus A(-w)\to U$ given by $1,z$ is generically invertible with determinant of degree zero on the plane. The saturated first block is a bundle, hence the map is an isomorphism. The second list is just the first shifted by $-w$, and $F$ is pulled back from $W$.

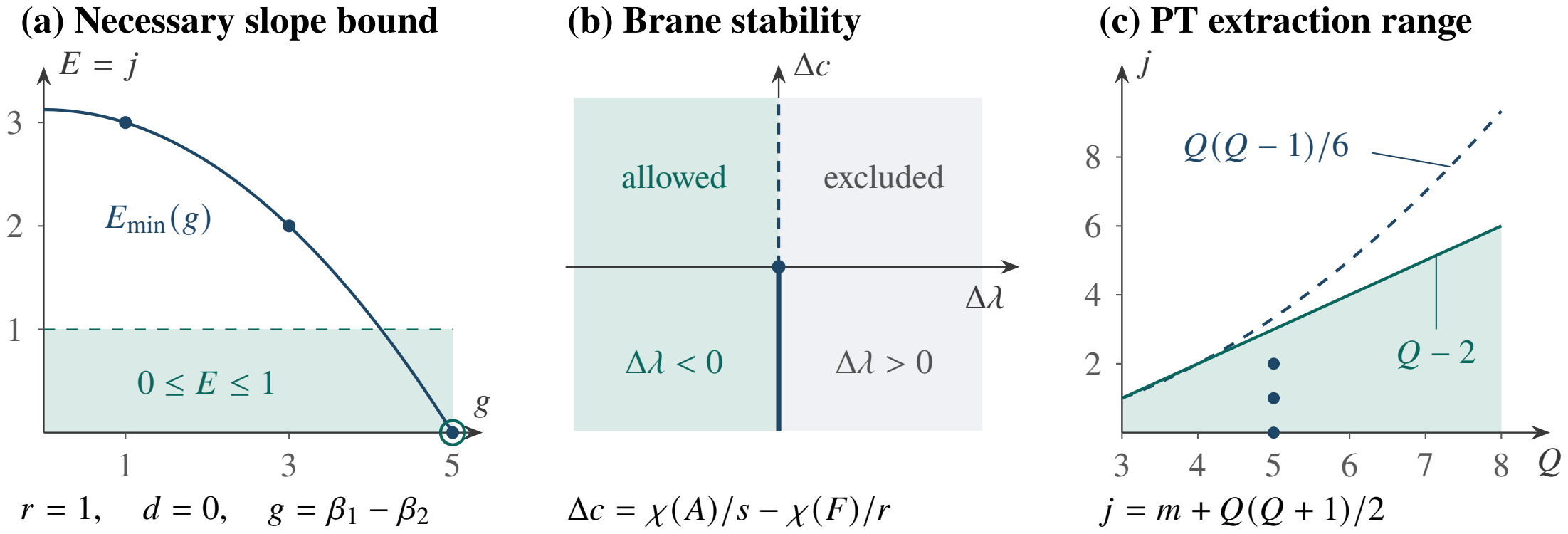
\begin{figure}[!htbp]
\centering
\begingroup
\definecolor{inkblue}{RGB}{30,70,102}
\definecolor{inkgreen}{RGB}{11,103,94}
\definecolor{pale}{RGB}{218,235,231}
\definecolor{palegray}{RGB}{239,241,244}
\begin{tikzpicture}[x=1cm,y=1cm,>=Stealth,font=\footnotesize,
   axis/.style={->,black!78,line width=.45pt},
   limit/.style={inkblue,thick},band/.style={inkgreen,thick},
   tick/.style={black!65,thin}]
\begin{scope}
 \node[anchor=west,font=\small\bfseries] at (-.35,3.8) {(a) Necessary slope bound};
 \fill[pale] (0,0) rectangle (3.8,.96);
 \draw[axis] (0,0)--(4.08,0) node[above] {$g$};
 \draw[axis] (0,0)--(0,3.4) node[right] {$E=j$};
 \draw[inkgreen,dashed] (0,.96)--(3.8,.96);
 \draw[limit,domain=0:5,samples=42,variable=\u] plot ({.76*\u},{.12*(25-\u*\u)});
 \foreach \i in {1,3,5}{
   \draw[tick] ({.76*\i},0)--++(0,-.055) node[below] {$\i$};
   \fill[inkblue] ({.76*\i},{.12*(25-\i*\i)}) circle (1.7pt);}
 \foreach \i in {1,2,3}\draw[tick] (0,{.96*\i})--++(-.055,0) node[left] {$\i$};
 \node[inkblue] at (1.07,1.98) {$E_{\min}(g)$};
 \node[inkgreen] at (1.52,.46) {$0\le E\le1$};
 \draw[inkgreen,thick] (3.8,0) circle (3.2pt);
 \node[anchor=west] at (-.35,-.73) {$r=1,\quad d=0,\quad g=\beta_1-\beta_2$};
\end{scope}
\begin{scope}[xshift=5.08cm]
 \node[anchor=west,font=\small\bfseries] at (-.35,3.8) {(b) Brane stability};
 \fill[pale] (-.15,.02) rectangle (1.75,3.11);
 \fill[palegray] (1.75,.02) rectangle (3.64,3.11);
 \draw[axis] (-.23,1.54)--(3.99,1.54) node[below left,yshift=-1pt] {$\Delta\lambda$};
 \draw[axis] (1.75,3.11)--(1.75,3.42) node[right] {$\Delta c$};
 \draw[inkblue,line width=1.35pt] (1.75,.015)--(1.75,1.54);
 \draw[inkblue,densely dashed,thick] (1.75,1.54)--(1.75,3.11);
 \node[inkgreen] at (.78,2.38) {allowed};
 \node[black!68] at (2.73,2.38) {excluded};
 \fill[inkblue] (1.75,1.54) circle (1.8pt);
 \node[inkgreen] at (.78,.66) {$\Delta\lambda<0$};
 \node[black!68] at (2.73,.66) {$\Delta\lambda>0$};
 \node[anchor=west] at (-.35,-.73) {$\Delta c=\chi(A)/s-\chi(F)/r$};
\end{scope}
\begin{scope}[xshift=10.02cm]
 \node[anchor=west,font=\small\bfseries] at (-.35,3.8) {(c) PT extraction range};
 \fill[pale] (0,0)--(0,.32)
    -- plot[domain=3:4,samples=14,variable=\u] ({.705*(\u-3)},{.32*\u*(\u-1)/6})
    --(3.525,1.92)--(3.525,0)--cycle;
 \draw[axis] (0,0)--(3.98,0) node[below] {$Q$};
 \draw[axis] (0,0)--(0,3.42) node[right] {$j$};
 \foreach \i in {3,4,...,8}\draw[tick] ({.705*(\i-3)},0)--++(0,-.055) node[below] {$\i$};
 \foreach \i in {2,4,6,8}\draw[tick] (0,{.32*\i})--++(-.055,0) node[left] {$\i$};
 \draw[limit,dashed,domain=3:8,samples=42,variable=\u] plot ({.705*(\u-3)},{.32*\u*(\u-1)/6});
 \draw[band] (0,.32)--(3.525,1.92);
 \node[inkblue] at (1.34,2.65) {$Q(Q-1)/6$};
 \draw[inkblue,thin] (2.32,2.60)--(3.05,2.47);
 \node[inkgreen] at (2.92,.72) {$Q-2$};
 \draw[inkgreen,thin] (2.92,.96)--(2.92,1.64);
 \foreach \j in {0,1,2}\fill[inkblue] (1.41,{.32*\j}) circle (1.6pt);
 \node[anchor=west] at (-.35,-.73) {$j=m+Q(Q+1)/2$};
\end{scope}
\end{tikzpicture}
\endgroup
\caption{Three restrictions on the decantic. Panels (a) and (b) constrain the brane. Panel (c) constrains the extraction of its index from curve data. \textbf{(a)} For a neutral rank-one brane the grade is $j=E$. The allowed slope gaps $g=1,3,5$ have minimum energies $3,2,0$, respectively. Only $g=5$ leaves room for the vacuum and its one-point excitation in the shaded polar range. \textbf{(b)} At any rank, $\Delta\lambda=\lambda(A)-\lambda(F)$ and $\Delta c$ compare a sub-configuration $A$ of charge $s$ with the whole brane $F$. The shaded left half-plane, the solid vertical segment and the origin pass the semistability test. The origin is excluded for stability. \textbf{(c)} The same grade $j$ as in (a) labels the MSW coefficient entering $\PT(Q,m)$, where $Q$ is the curve degree and $m$ the Euler characteristic of the pair. The shaded region lies strictly below both bounds in \eqref{eq:strip} \cite{AFKPS}. The dots at $Q=5$ give $j=0,1,2$ in \eqref{eq:gv5}.}\label{fig:tests}
\end{figure}

\paragraph{A finite calculation}
For a fixed energy ceiling $E_*$ we enumerate decreasing rational slopes with integral degrees, total rank $2r$ and total degree $2rm$. At the first step the variance is bounded above by $\sum_j[V(N_j)+N_j(\beta_j-m)^2]$. At the second step we evaluate \eqref{eq:variance} on each refined list with all $\Delta_i$ set to zero. Only lists whose resulting lower bound satisfies $E_{\min}\le E_*$ survive. At most $4(E_*-E_{\min})/\kappa$ is available for $\sum_i\Delta_i/n_i$. The surviving lists must still admit the two commuting actions and satisfy \eqref{eq:stability}. Figure~\ref{fig:tests} separates these tests from the charge restriction used in \eqref{eq:ptgv}. In the data, $a^j$ denotes $j$ copies of slope $-a$, and a vertical bar separates the first-stage blocks.

\paragraph{Comparing the three restrictions}
At fixed charge, Gieseker semistability in Fig.~\ref{fig:tests}(b) implies the bounds on projected slopes used in (a). To test semistability for a given list we examine the common invariant subspaces of both matrices. Panel~(c) specifies when the wall-crossing calculation isolates a single MSW coefficient in \eqref{eq:ptgv}. For integral $Q\ge3$ the two upper bounds on $j$ differ by
\[
 \frac{Q(Q-1)}6-(Q-2)=\frac{(Q-3)(Q-4)}6\ge0 .
\]
Thus $j<Q-2$ is the tighter condition for $Q\ge5$, with equality of the bounds at $Q=3,4$. This condition depends on the curve degree used to extract the index. For instance, the same rank-one coefficient at $j=1$ lies outside the range for $Q=3$ and inside it for $Q=5$.

\Needspace{9\baselineskip}
\manualhead{Rank 1 calculation}
On $X_{10}$ the choice $r=1$, $d=0$ gives $m=-5/2$. We need only $E=0,1$, since $c_L/24=35/24$. A single block of size two has variance at most $1/2$, and \eqref{eq:variance} would give $E\ge3$. Two blocks of size one have integral slopes summing to $-5$, with odd separation $g\le5$. Their minimal energy is $(25-g^2)/8$. Only $g=5$ survives below or at one. The two slopes are $0,-5$. This is precisely the pair mixed by $z$ in the example above. The equality case forces the hull to be the unfluxed hyperplane. This rules out the postulated flux of square $-2$ in Sect.~\ref{sec:bridge}, as well as any alternative hull on a singular hyperplane.

The vacuum family is therefore precisely the $\PP^2$ of linear equations up to scale. At the next grade the point must move with the hyperplane. A smooth hyperplane has Euler number $35$. To include singular hyperplanes as well, we fix the point in $X$ and vary the hyperplanes through it. An ordinary point leaves a $\PP^1$ of choices. At $p_*$ the condition vanishes and the full $\PP^2$ remains. The incidence is smooth of complex dimension four, since the non-zero linear combination still has non-zero differential at $p_*$. Thus
\begin{equation}
 \Om_{1,0}[0]=3,\qquad
 \Om_{1,0}[1]=2(e_X-1)+3=2e_X+1=-575.
 \label{eq:onebrane}
\end{equation}
We can now compare the two calculations of the coefficient of $q^{-11/24}$ in $h_{1,0}$,
\[
 \underbrace{-584+3\cdot3}_{\text{internal trace and oscillators}}
 \;=\;-575\;=\;
 \underbrace{2(-288)+1}_{\text{moving surface with a point}} .
\]
The $+9$ comes from exciting one of three oscillators above three ground states. The $+1$ comes from the extra choice of surface at $p_*$. These two decompositions of the same index show how the geometric count already includes the translation modes. We next turn to a non-zero D2 residue and compute the energy of its lightest flux.

\newsec{Flux and the charged ground state}\label{sec:geometry}
The worldsheet condition $\mathrm dW_{v_\perp}=0$ ties the position of the surface to its flux. On a smooth $P$ with flux $v$ represented by a holomorphic curve $C\subset P$, this coupling has a direct geometric realization. Moving the curve and the brane together so that $C$ stays on $P$ keeps the flux of type $(1,1)$. We therefore count pairs $(C,P)$ with this constraint on their zero modes.

The D2 charge fixes the degree $d=C\cdot h_r$. The energy depends also on the self-intersection of $C$ on $P$. In \eqref{eq:fluxbudget} we set $p=0$ and $v_\perp=C_\perp=C-dh_r/(\kappa r)$. Then
\begin{equation}
 E(C)=-\frac12 C_\perp^2=1-g(C)+\frac{rd}{2}+\frac{d^2}{2\kappa r}.
 \label{eq:genus}
\end{equation}
Indeed $C^2+rd=2g(C)-2$ by adjunction. At fixed degree, the largest possible genus therefore gives the lightest flux. Lowering the genus by one costs exactly as much energy as binding a point.

Our first charged example on $X_{10}$ has $r=3$, $d=1$. A genus-two curve of degree one on a smooth $P\in|3H|$ has $C^2=2-3=-1$ and $C_\perp^2=-1-1/3$. Its energy is $2/3$. This is precisely the fractional shift $\delta_1$ in this sector. A configuration with these charges contributes at $j=0$ even though it carries non-zero left-moving energy.

\paragraph{Flux on a singular surface}
The gauge data determine the energy on smooth and singular surfaces alike. A section filling the surface, as in \eqref{eq:section}, describes a reference brane together with extra charge on $C$. Its normalized dual consists of functions on $P$ that vanish along $C$. We denote these by $\I_{C/P}$ and write $D_C=\shHom_{\oo_P}(\I_{C/P},\oo_P)$ for the original orientation. On a smooth surface with a locally principal curve this is just $\oo_P(C)$. The CM condition separates defects localized at points from the flux carried by the curve. Using $g(C)=1-\chi(\oo_C)$, the charge relation $\chi(D_C)=m_r-rd-1+g(C)$ gives \eqref{eq:genus} even for a singular support. Here $g(C)$ is an arithmetic genus. It is distinct from the spin label $g$ of $\GV_Q^{(g)}$.

\newsub{The minimum flux energy}
On the decantic a maximal-genus degree-one flux curve is the common zero set of two independent linear equations. It has genus two. More generally the intersection of one linear and one degree-$d$ equation has genus $1+d(d+1)/2$. The upper bound and its equality case, proved in Proposition~\ref{prop:genusall}, imply
\begin{equation}
 E_0(r,d)=\frac{(r-1)d(r-d)}{2r},\qquad
 E-E_0(r,d)=\underbrace{1+\tfrac12d(d+1)-g(C)}_{\epsilon_C}
                   +\underbrace{p}_{\text{point charge}} .
 \label{eq:groundcost}
\end{equation}
The second equality applies to a single flux curve with $p$ point defects. It is a useful diagnostic. One step above a maximum-genus curve can come from one point or from the loss of one unit of genus. A different matrix of open strings can also carry the same charge. The tests of Sect.~\ref{sec:bound} and Appendix~\ref{app:profiles} distinguish these possibilities at low rank. The uniform range is given in Sect.~\ref{sec:uniform}.

\paragraph{The genus bound through degree four}
The following count explains the bound through degree four. It uses the two sheets of the cover in exactly the way that led to the allowed slope spread in Sect.~\ref{sec:bound}. We keep a general weight-one coordinate $x_0$ and the weight-two coordinate $y$, shifted by a general quadratic. The curve then projects finitely onto $\PP(1,2)$. There are $2d$ sheets over a generic point. The bundle of functions on these sheets has total degree $2(1-g)-3d$. The two remaining linear coordinates alone generate $n$ independent functions on these sheets. Multiplication by $z$ generates the rest. Since $z^2=f_{10}$, $d\le n\le2d$. The first list needs at most the successive degrees $0,1,\ldots,n-1$. Otherwise multiplication by either remaining linear coordinate would already close on a smaller list. The second list starts at five. Taking the determinant of these independent states bounds the total degree,
\begin{align}
 2(g-1)+3d &\le \binom n2+\binom{2d-n}{2}+5(2d-n)\nonumber\\
            &= d(d+4)+(n-d)(n-d-5).
 \label{eq:curve}
\end{align}
For $d\le4$ the maximum is possible only at $n=d$. Both sheets then occur and the second list is the first translated by five. Equality in the first list requires a linear equation. After imposing it, the last linear coordinate satisfies a degree-$d$ equation. The argument counts multiplicities if sheets coincide.

\newsub{A loss of one unit of genus}\label{sec:curveclose}
The first excited level is especially selective. A genus loss of one relative to the maximum is possible only in degree three. For $d\le4$ the deficit in \eqref{eq:curve} already forces $n=d$. If a curve with $n\ge3$ has two independent linear generators in addition to the constant, their list starts $0,1,1,2,\ldots,n-2$. This saves $n-2$ degrees on each sheet. If the second generator is instead $x_2=f x_1+g_1$ over the projected line, constant $f$ gives a global linear equation by taking the trace. For nonconstant $f$ the two bases of powers have determinant ratio $f^{\binom n2}$. Its poles cost at least $\binom n2$ degrees. Degree four therefore cannot lose just one unit of genus. Degree one has its unique rank-one list. In degree two a deficit would require shifts $0,0$ on the first sheet. Both linear generators would reach the second state only through multiples of $x_0$, and would fail to generate it at $x_0=0$.

At $d=3$ the exceptional list is $0,1,1$. There are three quadratic constraints on these generators and two linear relations among the constraints. The quadratics are the three $2\times2$ minors of a $3\times2$ matrix of linear forms. With no common factor these minors specify a noncollinear triple in $\PP^2$, including coincident points with their tangent directions. Its parameter space has Euler number
\begin{equation}
 e\big(\Hilb^3(\PP^2)\big)-e(\PP^{2*})\,e(\PP^3)=22-12=10 .
 \label{eq:ten}
\end{equation}
Here $\Hilb^3$ includes the positions and collision data of three points. The subtracted triples lie on a unique line, with a $\PP^3$ of choices on that line. This family will contribute at $r=6$, $d=3$.

\newsub{Counting the curve and the moving surface}
We write $a=d$ with $1\le a\le r/2$, $r\ge3$. The count of single-curve ground states runs first over the curves carrying the D2 charge and then over the surfaces through each curve,
\begin{equation}
 E=E_0(r,a),\qquad C=H\cap aH,\qquad
 C\subset P\in |rH|,\qquad F=D_C .
 \label{eq:flags}
\end{equation}
The same bound state can be built from space-filling D6-branes and anti-D6-branes. The symbol $\oo(i)$ denotes a D6 with $i$ units of hyperplane flux. A field from $\oo(i)$ to $\oo(j)$ has degree $j-i$. The fields assemble into a position-dependent mass matrix $T$ from the anti-D6 space to the D6 space. The commuting matrices in Sect.~\ref{sec:proj} recorded positions on the D4. Here $T$ pairs bulk modes. Away from $\det T=0$ all of them become massive. On the surface the unpaired target modes carry $F$. For $C=(L,A_a)$ this gives
\begin{equation}
 0\longrightarrow\oo(1-r)\oplus\oo(a-r)
 \xrightarrow{\left(\begin{smallmatrix} A_a& L\\ B_{r-1}&D_{r-a}\end{smallmatrix}\right)}
 \oo(1+a-r)\oplus\oo\longrightarrow F\longrightarrow0 .
 \label{eq:flagres}
\end{equation}
A subscript gives the degree of the field. The determinant $A_aD_{r-a}-LB_{r-1}$ cuts out $P$ and vanishes on $C$. A single section survives in $F$. It persists under small variations since $H^1(F)=0$, and varying the entries gives the infinitesimal deformations since $H^1$ and $H^2$ vanish for the ambient line bundles. Thus the count of nested pairs also gives the smooth moduli space of the brane.

\paragraph{Choosing the flux orientation}
Inside the unfluxed brane $\oo_P$, a piece of degree $k<r$ must vanish on the complementary sheet. Its slope is at most $-r/2-(r-k)/2$. The flux curve can increase that slope by at most $d/(\kappa k)$, so after subtracting the total slope the difference is bounded by
\[
 -(r-k)\left(\frac12-\frac{d}{\kappa rk}\right).
\]
This is negative except at $k=1$, $d=\kappa r/2$. In that case the complementary quotient contains $\oo_{P_{r-1}}$ at equal slope. At $E_0$ its reduced constant exceeds that of $F$ by $\kappa(r-2)/24$. Hence the sub-configuration has the smaller constant and passes \eqref{eq:stability}. Reversing the orientation puts the larger constant in the sub-configuration and destabilizes it. This is a concrete use of the second test in Fig.~\ref{fig:tests}.

\paragraph{The sign and the multiplicity}
For $a=1$ the two linear forms span a two-plane in a three-dimensional space. Their common curve is parametrized by $\gr(2,3)\simeq\PP^2$. For $a>1$ we choose a linear form up to scale and then a degree-$a$ equation modulo multiples of that form. The second choice ranges over $\PP^{b_a-1}$ with $b_a=m_a-m_{a-1}$. We use $b_1=1$. The surface through the curve has $M=M_{r,a}$ independent coefficients. The two sets of multiples of $L$ and $A_a$ overlap in the multiples of $LA_a$, giving
\begin{equation}
 \begin{gathered}
 B_a=3b_a,\qquad M=m_{r-1}+m_{r-a}-m_{r-a-1},\\
 D=b_a+M,\qquad \Om_{r,-a}[\lfloor E_0\rfloor]=(-1)^D B_a M .
 \end{gathered}
 \label{eq:lead}
\end{equation}
Here $B_a$ is the Euler number of the curve family and $D$ the total complex dimension including the $\PP^{M-1}$ of surfaces. For example $r=3$, $a=1$ gives $M=2m_2-m_1=11$ and $D=12$. For the flux at energy $2/3$ found above, the curve moves in $\PP^2$ and the cubic through it in $\PP^{10}$. Thus the first charged coefficient is $3\cdot11=33$. At rank four the same calculation gives $M=19$ and $D=20$, in accord with the massless modes of Sect.~\ref{sec:bridge}.

\newsec{One unit above the charged ground state}\label{sec:one}

For $r=3$, $d=1$, raising $E$ from $2/3$ to $5/3$ takes us from $j=0$ to $j=1$. The first possible genus drop for a degree-one curve costs two units by Sect.~\ref{sec:curveclose}. The single unit at $j=1$ therefore comes from a point bound to the ground state. At other charges we will also find new matrices with the same energy. The index sums over all allowed ways of carrying the momentum.

\newsub{Binding a point to the flux background}
With a single defect we use $p\in X$ for its position. We must also choose which Chan--Paton mode couples to it. We represent this coupling by a non-zero row $\lambda$ on the two target modes in \eqref{eq:flagres}. It must vanish on modes paired by the mass matrix, and its overall normalization is a gauge choice. Thus
\[
 \lambda T(p)=0,\qquad \lambda\sim c\lambda\quad(c\in\CC^\times).
\]
An invertible matrix admits no non-zero row. A matrix of rank one leaves a unique row up to scale, and a zero matrix leaves a $\PP^1$ of choices. In sheaf language the row selects a one-dimensional quotient of the fibre of $D_C$ at $p$. The kernel of $D_C\to\oo_p$ is the excited brane. This is the inverse of the operation that removed the point in Sect.~\ref{sec:bound}.

At a regular point of the surface the additional collective coordinates are the two complex coordinates of $p$ on $P$. The increase in dimension is even, so the smooth sign is unchanged. To count the possible positions, it is easier to fix $p$ first and then vary the surface. For fixed $C$ and $p\notin C$, the determinant imposes one equation on the $\PP^{M-1}$ of surfaces. The Euler number is $M-1$. For $p\in C$ the determinant already vanishes. The space of surfaces has Euler number $M$. When the two remaining entries can vanish independently, their common zero locus has Euler number $M-2$. There the unpaired space jumps to dimension two, adding one choice per surface to the index. Thus a point on the flux curve contributes twice the ordinary weight.

The Euler number $U_a$ counts pairs $(C,p)$ with $p\in C$. For the first three degrees
\begin{equation}
 U_1=e_X+2,\qquad U_2=3(2e_X+1),\qquad U_3=10(e_X-1)+18 .
 \label{eq:universalcurve}
\end{equation}
For $a=1$ the linear equations through an ordinary point determine one curve. All curves in the $\PP^2$ pass through $p_*$. For $a=2,3$ the linear equation through an ordinary point varies in $\PP^1$ and the other equation loses one free coefficient. At $p_*$ the quadratic still takes arbitrary values but every cubic vanishes. Integrating over the point gives
\begin{equation}
 \Om_{\rm pt}=(-1)^D\left[(M-1)(B_a e_X+U_a)+J_{r,a}\right].
 \label{eq:point}
\end{equation}
For $(r,a)=(3,1)$ both bottom entries are quadrics and $J_{3,1}=0$. Using $M=11$, $B_1=3$ and $D=12$ gives $10[3e_X+(e_X+2)]=-11500$. With $c_L(3)=129$ we have now obtained two consecutive terms of the same worldsheet series,
\[
 h_{3,-1}=q^{-129/24+2/3}\big(33-11500\,q+O(q^2)\big).
\]
The coefficient $33$ counts the ground states with a flux curve $C\subset P$. Binding one point to this configuration gives the coefficient $-11500$ of the next power of $q$.
In general $J_{r,a}$ counts the excess from dependent conditions in the bottom row at $p_*$. For $3\le r\le6$ its non-zero values are
\begin{center}\small
\begin{tabular}{@{}ccl@{}}
\toprule
$(r,a)$&$J_{r,a}$&Origin\\
\midrule
$(4,1)$&$6$&Both cubic entries vanish on every degree-one curve at $p_*$.\\
$(4,2)$&$9$&The remaining quadratic acts only on curves through $p_*$.\\
$(5,2)$&$12$&Every curve in the family gains one choice.\\
$(6,3)$&$18$&Only the quintic has a free value at $p_*$.\\
\bottomrule
\end{tabular}
\end{center}
For example, at $(r,a)=(4,1)$ the bottom row consists of cubics. Every one of them vanishes at $p_*$. The exceptional fibre has Euler number $M$ in place of $M-2$. The family of degree-one curves has Euler number three. This gives the $6$ in the first row.

For $(5,2)$ the top degrees are $(2,1)$ and the bottom degrees are $(4,3)$. This gives the extra choice both on and off the locus of curves passing through $p_*$. At $(4,2)$ the two diagonal quadrics can be non-zero. A curve through $p_*$ gains one additional choice. The local sign at these degenerations is specified in Sect.~\ref{sec:local}. Equal reduced polynomials at $(4,2)$ require the separate count in Sect.~\ref{sec:equal}.

\newsub{An extra channel with three open-string fields}\label{sec:rect}
The point construction starts from the ground state matrix and imposes one extra row condition. The projected degrees of Sect.~\ref{sec:proj} also detect configurations that carry the full excitation in the flux background. When $r-a=3$ they allow three generators of degree one with two linear relations. The remaining column completes the matrix,
\begin{equation}
 0\longrightarrow\oo(-2)^2\oplus\oo(1-r)
 \xrightarrow{\ (T\,\,P)\ }\oo(-1)^3\longrightarrow F\longrightarrow0 .
 \label{eq:rect}
\end{equation}
Here $T$ has two linear columns and $P$ has degree $r-2$. Every non-zero combination of the columns of $T$ must span at least two rows, and together they must span all three. A column in a single row would leave a forbidden hyperplane component. Two rows supporting both relations would leave a piece of degree two with slope at least $-3/2$, or a piece of smaller degree generated in twist one. Both violate stability.

If the minors of $T$ are coprime the number of choices is ten by \eqref{eq:ten}. Otherwise changes of basis bring $T$ to
\begin{equation}
 \begin{pmatrix} l&0\\0&l\\b'&c'\end{pmatrix},
 \qquad l,b',c'\ \text{independent}.
 \label{eq:gcd}
\end{equation}
On $l=0$ every linear combination has rank at most one. A common kernel would fail the column test, so there is a common image. The only parameter left is $l$ up to scale, adding three to the Euler characteristic. The parameter space of the first two columns after dividing by basis changes is smooth of dimension six.

For $n=r-2$, the number $V=3m_n-2m_{n-1}$ counts the independent coefficients of the last column after subtracting multiples of the other two. For coprime minors every non-zero class of that column gives a non-zero determinant polynomial. For \eqref{eq:gcd} the image is $l(x_0,x_1,x_2)_{r-1}$. The determinant vanishes identically on a subspace of dimension $k=2,4,6$ at $r=4,5,6$, respectively. We denote the contribution of the $3\times2$ block $T$ to the first excited index by $\Delta\Om_{r,-a}^{(3\times2)}$. Excluding that subspace and using the dimension $V+5$ gives
\begin{equation}
 \Delta\Om_{r,-a}^{(3\times2)}=(-1)^{V+5}\big[13V-3k+\boldsymbol 1_{r=6}\,10V\big].
 \label{eq:rectresult}
\end{equation}
At $(6,3)$ the genus-six curve gives the opposite orientation of the coprime matrix, accounting for the last term. The opposite orientation of \eqref{eq:gcd} has a destabilizing section on $P_5$.

For coprime minors the resulting configuration is $\I_{C/P}(1)$. The absence of a hyperplane through $C$ gives a strict slope loss at degree $r-1$. In the common-factor case the configuration binds $\oo_H(-2)$ to $\I_{p_*/P_{r-1}}$. A lift of the latter away from finitely many points would extend to a section by the CM condition. The other proper pieces pass the slope test. At $r=6$ the reduced constant on the hyperplane is $6<40/6$. As a numerical example, at $(4,1)$ the point contribution is $-20694$ and the new matrix contributes $189$. Their sum is $-20505$.

\newsub{Rank 2 and rank 3 calculation}\label{sec:quiver}
For two D4-branes the neutral surface has $m_2=7$ independent equations. It moves in $\PP^6$. Quadrics have no common zero, so a marked point leaves a $\PP^5$ above each point of $X$. The first two indices are $7$ and $6e_X=-1728$. At rank three the neutral vacuum similarly gives $m_3=13$. We have just computed the two charged coefficients $33$ and $-11500$.

The two remaining cases are linked by the successive joins in Sect.~\ref{sec:m5}. Two primitive sheets at equal slope cost $1/4$ in the middle residue at rank two. A third sheet raises the cost to $1/4+3/4=1$ in the neutral residue at rank three. This time the relative flux carries as much momentum as a single point on an unfluxed cubic. The degrees of the open-string fields identify the matrix configurations at this energy.

\paragraph{Quiver semistability}
When all entries of the mass matrix in Sect.~\ref{sec:geometry} are linear, a basis $x_i$, $0\le i<s=m_1$, for the linear fields gives $T(x)=\sum_i x_iT_i$ with $T_i$ constant $N\times N$ matrices. The two sets of Chan--Paton indices admit independent changes of basis. The balanced quiver condition is
\begin{equation}
 \dim \sum_i T_i U\ \ge\ \dim U
 \quad\text{for every source subspace }U .
 \label{eq:subspace}
\end{equation}
The D4 sector additionally requires that $\det T$ be a non-zero polynomial. For such a map $\oo(-b'-1)^N\to\oo(-b')^N$ the difference of the two Chern characters gives, in the chosen charge window,
\begin{equation}
 r=N,\quad b'=\lfloor(N-1)/2\rfloor,\quad
 d=\begin{cases}0&N\text{ odd},\\ \kappa N/2&N\text{ even},\end{cases}
 \qquad E_{\rm sq}=\frac{\kappa(N^3-N)}{24}.
 \label{eq:square}
\end{equation}
Both the energy $E_{\rm sq}=d_N/4$ and the D2 residue thus agree with the equal-slope joins in \eqref{eq:treeweight}. The multiplicity requires a separate calculation. The stability test has a simple form in the projected variables for a linear direction in which $T$ is invertible. On the first sheet the fields then have equal degree $-b'$, so an invariant subspace of equal slope is constant after twisting. The second sheet is shifted by $-w$. The $z$ action includes the part in the first sheet in the projection to the second after undoing the twist. Equal slope requires equal sizes and equal slopes in both sheets, giving \eqref{eq:subspace}. Their Hilbert polynomials are proportional. The same argument uses three successive sheets on $X_6$.

We write $\Kbar_{s,N}$ for the rational index after imposing \eqref{eq:subspace} and dividing by changes of basis, before imposing the determinant condition. On the decantic the values needed here are
\[
 \Kbar_{3,2}=-\frac{21}{4},\qquad \Kbar_{3,3}=\frac{55}{3}.
\]
The next two cases show how the determinant condition affects the physical index.

\paragraph{Two branes}
A linear family of singular $2\times2$ matrices has a common kernel or a common image line and fails \eqref{eq:subspace}. Hence $\Om_{2,-1}[0]=-21/4=-6+3/4$. The next level marks a point. The marked row must contain two independent linear forms, since a dependent row leaves a hyperplane constituent. Their common curve through the point gives $e_X+2$ choices by \eqref{eq:universalcurve}. The other row ranges over $\PP^4$ after dividing by additions and scaling. The total dimension is seven, giving $\Om_{2,-1}[1]=-5(e_X+2)=1430$. A competing CM configuration would require a degree-one genus-one curve, which Sect.~\ref{sec:curveclose} excludes.

\paragraph{Three branes}
The distinction between quiver stability and D4 support is visible in the mass matrix
\begin{equation}
 T(x)=\begin{pmatrix}0&x_2&-x_1\\-x_2&0&x_0\\x_1&-x_0&0\end{pmatrix},
 \qquad T(x)\begin{pmatrix}x_0\\x_1\\x_2\end{pmatrix}=0 .
 \label{eq:skew}
\end{equation}
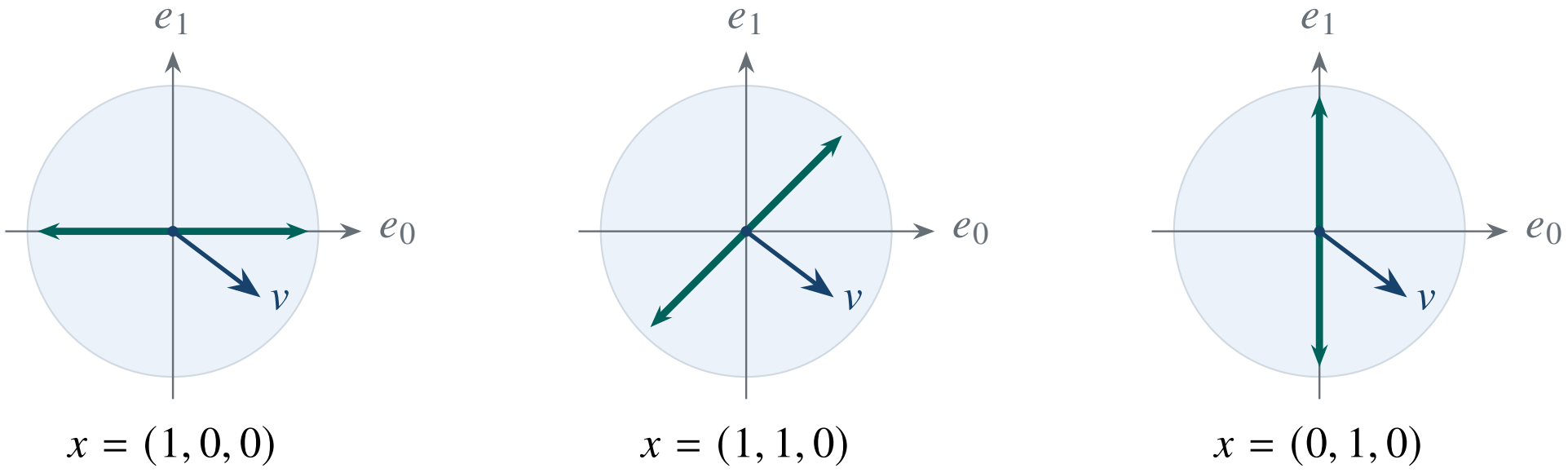
\begin{figure}[H]
\centering
\begin{tikzpicture}[x=1cm,y=1cm,>=Stealth,
 ax/.style={line width=.45pt,mswgray!85,->},
 ker/.style={line width=1.65pt,mswteal,{Stealth[length=1.8mm]}-{Stealth[length=1.8mm]}},
 vec/.style={line width=1pt,mswblue,->},every node/.style={font=\small}]
\foreach \xx/\aa/\lab in {0/0/{(1,0,0)},4.65/45/{(1,1,0)},9.30/90/{(0,1,0)}}{
\begin{scope}[xshift=\xx cm]
 \draw[fill=mswpale,draw=mswblue!20] (0,0) circle[radius=1.18cm];
 \draw[ax] (-1.36,0)--(1.53,0) node[right] {$e_0$};
 \draw[ax] (0,-1.36)--(0,1.46) node[above] {$e_1$};
 \draw[ker] (\aa:-1.1)--(\aa:1.1);
 \fill[mswblue] (0,0) circle[radius=1.25pt];
 \draw[vec] (0,0)--(-37:.89);
 \node[mswblue,anchor=west,inner sep=1pt] at (-37:.93) {$v$};
 \node at (0,-1.74) {$x=\lab$};
\end{scope}}
\end{tikzpicture}
\caption{The position-dependent kernel of \eqref{eq:skew}. The diagrams show the same source plane $x_2=0$ at three points of the ambient space. The green line is $\ker T(x)=\mathbb C x$. The blue vector $v$ is held fixed as $x$ varies. It is outside all three illustrated kernels. Quiver stability tests fixed subspaces, while the support condition tests the rank at a generic point.}\label{fig:rotating}
\end{figure}
For a fixed non-zero vector the three images span a plane. A fixed source plane generates the entire target. Thus even the strict subspace test succeeds. The kernel in \eqref{eq:skew} instead follows the local vector $(x_0,x_1,x_2)$, as in Fig.~\ref{fig:rotating}. At a generic point one D6 and one anti-D6 mode remain unpaired. The pair has zero net D6 charge and propagates in the bulk. The D4 support condition therefore removes this orbit. To see its uniqueness, consider a stable family with identically vanishing determinant. A family of matrices of rank at most one has a common image line or kernel plane and fails \eqref{eq:subspace}. The adjugate thus has generic rank one and degree two. Unique factorization and the absence of constant kernels on either side force it to be the product of two linear kernel vectors. Their entries span three independent forms, since a relation on either side would force a plane into a line for $T$ or its transpose. In bases where both vectors equal $x$, the identities $Tx=0$ and $x^{\rm T}T=0$ make the coefficient tensor alternating. Its removal changes the matrix contribution to $55/3-1$. Meanwhile all cubics vanish at $p_*$, so the point contribution is $12e_X+1$. The reverse extension computed in Proposition~\ref{prop:twolevels} gives the sign of this excess. Hence
\begin{equation}
 \Om_{3,0}[1]=\underbrace{12e_X+1}_{\text{point on the surface}}
              +\underbrace{\frac{55}{3}-1}_{\text{allowed matrices}}
              =-\frac{10313}{3}=-3438+\frac{3}{9}.
 \label{eq:rankthree}
\end{equation}
At rank three the extra point incidence and the excluded matrix orbit cancel. The comparison with $-3438=12e_X+18$ in Table~\ref{tab:known} tests their sum with the integrated incidence sign. Each unit correction has its own geometric argument. The two terms have different continuations to higher rank. The first counts the extra freedom of a surface through specified points. The second propagates to every extension containing the excluded orbit.

The independent wall calculation in \cite[Sect.~6.4]{CYC} uses a rank-two DT invariant equal to one. Its representative is the cokernel of the column $\oo_X(-H)\to\oo_X^{\oplus3}$ with entries $x_0,x_1,x_2$. This is the stable dimension vector $(1,3)$, whereas \eqref{eq:skew} has dimension vector $(3,3)$. The link is the Koszul complex. The column, twisted by $-2H$, gives the kernel map $\oo_X(-3H)\to\oo_X(-2H)^3$ of $T:\oo_X(-2H)^3\to\oo_X(-H)^3$ in the lift of \eqref{eq:square}. Indeed the $x_i$ form a regular sequence at their common zero. After removing the multicover term $3/9$, both calculations give $-3438$.

\paragraph{A comparison before taking Euler characteristics}
The ordinary classes distinguish the two corrections. At the common point $p_*$ the projective space of cubics jumps from $\PP^{11}$ to $\PP^{12}$. With $\mathbb L$ the class of the affine line, the difference is $\mathbb L^{12}$. The deleted stable orbit contributes one point to the coarse quotient, so the net change of these ordinary classes is $\mathbb L^{12}-1$. Taking the Euler characteristic sends $\mathbb L$ to one and recovers the cancellation in the unrefined index.

\paragraph{Dividing by changes of basis}\label{sec:static}
The number $N_s(n;\mathfrak q)$ of semistable balanced tuples over a field of order $\mathfrak q$ computes the quiver contribution. This step concerns matrices with no potential. The sheaf weights at intersections of branches are treated separately in Sect.~\ref{sec:local}. Division by the two gauge groups weights each orbit by its inverse stabilizer order. With the dimension and sign factors the connected index is
\begin{align}
 D_n&=(-\sqrt{\mathfrak q})^{(2-s)n^2},&
 S_s(x)&=1+\sum_{n\ge1}D_n\frac{N_s(n;\mathfrak q)}{|\GL_n(\mathfrak q)|^2}x^n,\nonumber\\
 \Kbar_{s,n}&=-\lim_{\mathfrak q\to1}(\mathfrak q-1)[x^n]\log S_s(x).
 \label{eq:kbar}
\end{align}
The logarithm removes products of independent constituents at the same slope. The last factor $\mathfrak q-1$ removes the overall scalar. For one arrow one obtains $1/n^2$, which calibrates the multicover convention.

We count forbidden subspaces by inclusion and exclusion over flags. At step $i$ the source dimension grows from $a_{i-1}$ to $a_i$, and the image dimension from $b_{i-1}$ to $b_i<a_i$. For fixed flags the new vectors admit
\begin{equation}
 \mathfrak q^{s(a_i-a_{i-1})b_{i-1}}\!
 \prod_{j=0}^{b_i-b_{i-1}-1}(\mathfrak q^{s(a_i-a_{i-1})}-\mathfrak q^j)
 \label{eq:flagcount}
\end{equation}
maps, with the product imposing surjectivity on the new image. We sum over the two flags with sign $(-1)^\ell$ for a flag of length $\ell$, including the empty flag and allowing arbitrary maps on the remaining source vectors.

\Needspace{11\baselineskip}
\paragraph{Propagation of the exclusion to higher ranks}\label{sec:delete}
\begin{proposition}[Exclusion of singular stable factors]\label{prop:delete}
The following statement concerns the balanced quiver, independently of the hypersurface. The determinant of a block triangular matrix factors. Hence a singular stable factor excludes every extension containing it. We write $\mathsf b_i$ for the Euler number of stable size-$i$ factors with identically zero determinant. In \eqref{eq:kbar}, whenever the unrestricted logarithm has at most a simple pole through the given order, the result after exclusion is $P(1,x)$ with
\begin{align}
 P(0,x)&=\sum_{n\ge1}\Kbar_{s,n}x^n,\qquad
 \mathsf B_k=\sum_{d\mid k}\frac{\mathsf b_{k/d}}{d^2},\nonumber\\
 \partial_uP(u,x)&=\sum_{k\ge1}(-1)^{(2-s)k} \mathsf B_k x^k
     \exp\!\big((2-s)k\,x\partial_x P(u,x)\big).
 \label{eq:delete}
\end{align}
For three independent linear forms the stable singular loci have Euler numbers
$(\mathsf b_1,\ldots,\mathsf b_6)=(0,0,1,0,0,2)$. Their exclusion changes the rational matrix index by $\Delta\Kbar_{3,r}=[x^r](P(1,x)-P(0,x))$, with

\begin{equation}
 \Delta\Kbar_{3,r}=-1,\quad 9,\quad -72,\quad \frac{2271}{4}
 \qquad(r=3,4,5,6).
 \label{eq:sequence}
\end{equation}
\end{proposition}
\begin{proof}
\emph{The connected count.} Write $Z_i$ for the stable singular locus. Its equations set every coefficient of $\det T(x)$ to zero, over any field. The inverse for the Hall product, which sums over extensions at fixed slope, is supported on direct sums of stable factors \cite[Lemma~3.4 and Prop.~4.4]{HallInverse}. Over a finite field a closed point of $Z_i$ of degree $e$ gives one simple over the ground field, of size $ei$ and endomorphism field of order $Q=\mathfrak q^e$. Its $e$ conjugates occur together by descent, since finite fields have trivial Brauer group. Before inserting $D_n$, the inverse for its multiplicities is
\[
 \sum_{h\ge0}\frac{(-1)^h Q^{\binom h2}z^h}{|\GL_h(Q)|}
 =\exp\!\left(-\sum_{a\ge1}\frac{z^a}{a(Q^a-1)}\right),\qquad z=x^{ei}.
\]
Deleting these factors thus multiplies the inverse by $\exp(u\sum_k C_k x^k)$ at $u=1$, where
$C_k=\sum_{d\mid k}\#Z_{k/d}(\mathbb F_{\mathfrak q^d})/[d(\mathfrak q^d-1)]$.
Indeed a degree-$e$ point supplies $e$ terms when $d=ea$.

We justify the Euler specialization for $Z_i$ without assuming polynomial point counts. Apply the identities over all extensions of a good reduction and clear denominators degree by degree. By the compactly supported trace formula these are identities of sums of powers of Frobenius eigenvalues. Distinct exponential sequences are independent, so we may replace each eigenvalue of weight $w$ by $t^w$, with $\mathfrak q=t^2$. Extension degree $d$ replaces $t$ by $t^d$. At $t=1$ the alternating sum is the complex Euler number by comparison and generic base change. Hence $(\mathfrak q-1)C_k\to\mathsf B_k$.

Restoring $D_n$ gives a series $I_u$ with $I_0=1/S_s$, since $D_{n+k}/(D_nD_k)=\mathfrak q^{(2-s)nk}$ cancels the extension factor. Here $u$ temporarily tracks the omitted factors. The same ratio gives
\[
 \partial_u\log I_u=\sum_{k\ge1}D_k C_k x^k
 \frac{I_u(\mathfrak q^{(2-s)k}x)}{I_u(x)} .
\]
In the logarithm of the ratio each coefficient of degree $n$ acquires the factor $\mathfrak q^{(2-s)kn}-1$. This cancels a simple pole. Induction in degree thus preserves the pole bound and gives \eqref{eq:delete} for $P=\lim(\mathfrak q-1)\log I_u$.

\emph{The fixed matrices.} Independent rescalings of three arrows preserve $Z_i$. The Euler characteristic of an invariant constructible set equals that of its fixed locus, since the moving orbits have Euler characteristic zero. By \cite[Thms.~3.8--3.9]{Qloc} fixed representations have source and target weights on the two parts of the honeycomb lattice, up to translation. Each arrow adds one of three unit vectors, so the neighbours of a source are the three targets in these directions. Stability can be tested on graded subspaces since any nonempty projective variety of violating subspaces contains a torus fixed point. At size one $Z_1$ is empty. Otherwise strict expansion and its dual imply that at each vertex the maps to all but any one neighbour are jointly injective, using transposes at targets. Otherwise a line maps into at most a line. Thus there are no leaves.

The connected support has at most twelve vertices. A bridge would separate two cycles. These must be unit hexagons, and the six vertices on the target side violate strict expansion. With valency at most three its outer boundary is therefore a simple cycle. It encloses at most four cells since its area is at most $12^2/(4\pi)$ and one hexagon has area $3\sqrt3/2$. Four would require six shared edges, impossible on the triangular dual lattice. Thus the possibilities up to translation are one hexagon, two sharing an edge (three orientations), or three around one vertex (two orientations). In the last case all twelve vertices lie on the boundary. Only the two-cell case permits an optional internal edge. Filled vertices below are sources, open vertices are targets. The dashed edge can be omitted.
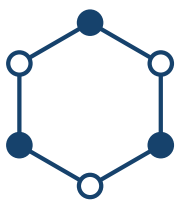
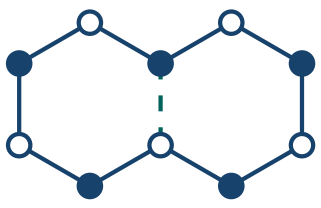
\begin{center}
\begin{tikzpicture}[x=5.4mm,y=5.4mm,draw=mswblue,thick,
 source/.style={circle,inner sep=0pt,minimum size=4.2pt,draw=mswblue,fill=mswblue},
 sink/.style={source,fill=white},every node/.style={font=\footnotesize}]
\begin{scope}[shift={(-7,0)}]
 \draw (0,1) -- (.866,.5) -- (.866,-.5) -- (0,-1) -- (-.866,-.5) -- (-.866,.5) -- cycle;
 \foreach \p in {(0,1),(.866,-.5),(-.866,-.5)} \node[source] at \p {};
 \foreach \p in {(0,-1),(.866,.5),(-.866,.5)} \node[sink] at \p {};
 \node at (0,-2.35) {Six-cycle};
\end{scope}
\draw (0,.5) -- (-.866,1) -- (-1.732,.5) -- (-1.732,-.5) -- (-.866,-1) -- (0,-.5) -- (.866,-1) -- (1.732,-.5) -- (1.732,.5) -- (.866,1) -- cycle;
\draw[mswteal,dashed] (0,.5) -- (0,-.5);
\foreach \p in {(0,.5),(-1.732,.5),(-.866,-1),(.866,-1),(1.732,.5)} \node[source] at \p {};
\foreach \p in {(0,-.5),(-1.732,-.5),(-.866,1),(.866,1),(1.732,-.5)} \node[sink] at \p {};
\node at (0,-2.35) {Ten-cycle with optional edge};
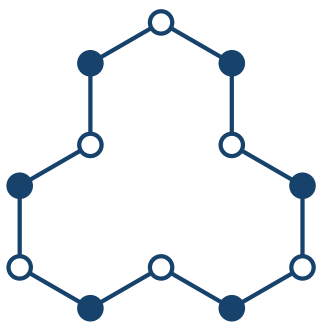
\begin{scope}[shift={(7,-.75)}]
 \draw (-.866,2) -- (-.866,1) -- (-1.732,.5) -- (-1.732,-.5) -- (-.866,-1) -- (0,-.5) -- (.866,-1) -- (1.732,-.5) -- (1.732,.5) -- (.866,1) -- (.866,2) -- (0,2.5) -- cycle;
 \foreach \p in {(-.866,2),(-1.732,.5),(-.866,-1),(.866,-1),(1.732,.5),(.866,2)} \node[source] at \p {};
 \foreach \p in {(-.866,1),(-1.732,-.5),(0,-.5),(1.732,-.5),(.866,1),(0,2.5)} \node[sink] at \p {};
 \node at (0,-1.6) {Twelve-cycle};
\end{scope}
\end{tikzpicture}
\end{center}

On a cycle all dimensions are equal by injectivity in both directions. A doubled hexagon has a monodromy eigenline and fails stability. Unit dimensions give strict expansion along paths. The two perfect matchings have identical arrow monomials since both matchings give the same sum of target weights minus source weights, so after normalizing a spanning tree the determinant vanishes at one value of the remaining parameter. Adding the internal edge gives three matchings and the equation $1+x+y=0$ in $(\mathbb C^*)^2$, of Euler number $-1$.

With the shared edge present only its ends can double, since the four internal dimensions on each outer path are equal and at most two extra units are available. Equal total dimensions then force both ends to double together at size six. The two outer paths fix independent covectors and vectors at these ends by injectivity. Normalize the paths to unit entries. Stability requires both off-diagonal entries of the central matrix to be non-zero, since otherwise one path closes on itself. For the converse take a subspace $U$ at the common source. On each path mark the three source positions by bits indicating active projection of $U$ and inclusion of the two inner sources. Each $1\to0$ drop adds one to the image excess. The remaining excess is $\dim(MU+\langle e_j:\text{last bit on path }j=1\rangle)-\dim U$ for central matrix $M$. For $U=0$ a nonempty path produces a drop or a final vector. A line meeting both projections gives a drop or a final vector on each path. A coordinate line gains the other direction from $M$. For $\dim U=2$ any missing position gives a drop, and if both final vectors are missing, $M$ still has positive rank. Thus all proper non-zero choices expand. Modulo rescaling the parameters are the diagonal entries $a,d$ and the product $h\ne0$ of the off-diagonals. Eliminating the two paths gives $h=(1-a)(1-d)$ up to signs absorbed in the parameters. This locus is parametrized by $a,d\ne1$ and has Euler number zero. Hence the size-five contributions $3-3$ cancel and only the two twelve-cycles contribute at size six. Substitution gives \eqref{eq:sequence}, with $570+(2+1/4)-9/2=2271/4$ at size six.
\end{proof}

\begin{table}[!htbp]
\centering\small
\caption{Known results on the decantic. The ten rational coefficients taken from Table~\ref{tab:dec} agree term by term with Klemm et al.~\cite{AFKPS}, the rank-two calculation \cite{AFKP} and CYCLOPS \cite{CYC}. Both normalizations are displayed. The marks refer to the present derivation.}\label{tab:known}
\begin{tabular*}{\linewidth}{@{\extracolsep{\fill}}rrrrrrl@{}}
\toprule
$r$&$d$&$-\hat q_0^{\,*}$&$\Om[0]$&$\Om[1]$&$(\Omega[0],\Omega[1])$&Comparison\\
\midrule
1&0&$-35/24$&$3$&$-575$&$(3,-575)$&\cite[Eq.~(5.11)]{AFKPS}\\
2&0&$-19/6$&$7$&$-1728$&$(7,-1728)$&\cite[Eq.~(4.2)]{AFKP}\\
&1&$-35/12$&$(-21/4)^{\mathrm{S}}$&$1430$&$(-6,1430)$&\cite[Eq.~(4.2)]{AFKP}\\
3&0&$-43/8$&$13$&$(-10\,313/3)^{\mathrm{L}}$&$(13,-3438)$&\cite[Eq.~(6.4)]{CYC}\\
&1&$-113/24$&$33$&$-11\,500$&$(33,-11\,500)$&\cite[Eq.~(6.4)]{CYC}\\
\bottomrule
\end{tabular*}
\par\smallskip
\parbox{\linewidth}{\footnotesize The third column is the exponent at $j=0$. Each second coefficient multiplies the next power of $q$. Charge conjugation identifies $d=1$ with $\mu=1$ at rank three.}
\end{table}

\newsec{Three effects at higher D4 charge}\label{sec:higher}
The two corrections in \eqref{eq:rankthree} recur at higher charge. Flux configurations and point defects can carry the same momentum. Where their families meet, additional massless fields can change the local sign. We first identify the competing configurations and then specify the local weights used to count them.

\newsub{Points and matrices at the same energy}\label{sec:neutral}
For neutral charge $j=E$. When the hull is unfluxed, this is the number of points counted with multiplicity. We set $n=r-2$. The Euler number $p_j=e(\Hilb^j X)$ includes the directions of coincident points. The local plane-partition count integrated over $X$ gives \cite{BF}
\begin{equation}
 \sum_{j\ge0}p_j t^j=\prod_{k\ge1}(1-t^k)^{-k e_X}.
 \label{eq:hilb}
\end{equation}
For $r\ge3$ and $j<n$ the unfluxed brane is indeed the only neutral hull. Each point removes one independent coefficient of its equation, leaving $\PP^{m_r-j-1}$. The fibre sign $(-1)^{m_r-j-1}$ combines with the factor $(-1)^j$ from the weighted point count to give the constant sign $(-1)^{m_r-1}$. Thus
\begin{equation}
 \Om_{r,0}[j]=(-1)^{m_r-1}(m_r-j)p_j .
 \label{eq:neutralregular}
\end{equation}
Theorem~\ref{thm:neutral} proves this for all $r\ge3$. At $r=7$, for example, $j=2$ leaves a family of surfaces with Euler number $77-2=75$. Multiplying by $p_2=40752$ gives $3056400$, the third neutral entry in Table~\ref{tab:dec}. The separate low-rank check also gives \eqref{eq:neutralregular} at $r=2$, $j=1$.

\paragraph{An extra parameter in the surface equation}
At $j=n$ there is exactly one redundant condition on the following configurations of points,
\begin{equation}
 C=(L_1,L_2),\qquad Z=(L_1,L_2,T_n),\qquad Z\in|\oo_C(n)| .
 \label{eq:Z}
\end{equation}
Here $C$ is the genus-two curve cut out by two independent linear equations. The third equation selects $n$ points on it, counted with their collision data. For $n=1$ the exceptional configuration is $p_*$. For $n\ge2$ the curve is determined by $Z$. The two parameter spaces have Euler numbers three for $C$ and $h=m_n-2m_{n-1}+m_{n-2}$ for the section on it. At $n=2,3,4$ this gives $h=2,2,3$. Thus the extra surface parameter contributes $3h$ before signs. Lemma~\ref{lem:separate} proves that this list is complete.

\paragraph{Two flux curves}
At $j=r-2$ a second family carries the full excitation in its flux. We compute its energy using a square mass matrix with source bundles $\oo(-b_i)$ and target bundles $\oo(-a_i)$. For the examples below, $n_\ell=\#\{a_i\le\ell\}-\#\{b_i\le\ell\}$ is nonnegative and $\sum_\ell n_\ell=r$. Subtracting the source charges from the target charges is equivalent to summing $n_\ell$ copies of the charge of $\oo_H(-\ell)$. Additivity of the induced charges makes this identity valid for a bound brane as well. With $\bar\ell=\sum_\ell\ell n_\ell/r$, equation \eqref{eq:charges} gives
\[
 d=\kappa\left(\frac{r(r-1)}2-\sum_\ell \ell n_\ell\right),\qquad
 E=\kappa\left(\frac{r^3-r}{24}-\frac12\sum_\ell n_\ell(\ell-\bar\ell)^2\right).
\]
Concentrating the list at a single twist gives the linear matrix energy. Consecutive twists $0,\ldots,r-1$ give the unfluxed surface. At four branes, for instance, the twists $1,1,2,2$ give $d=0$ and $E=5/2-1/2=2$, exactly the energy of two bound points. For $r\ge4$ the family that realizes $E=r-2$ has the presentation
\begin{equation}
 \oo(-2)\oplus\oo(1-r)^2
 \xrightarrow{\left(\begin{smallmatrix}
 L_1&A&B\\L_2&C'&D'\\0&M_1&M_2
 \end{smallmatrix}\right)}
 \oo(-1)^2\oplus\oo(2-r).
 \label{eq:two}
\end{equation}
The first column and last row select two degree-one curves. Each pair of linear forms must be independent by the section test on the brane and its dual. A piece of degree $k<r$ has slope at most $-r/2-(r-k)/2+1/k$, strictly below $-r/2$ for $r\ge4$.

The four middle entries have degree $n$. After row and column additions, including their common redundancy, there are $V=V_{r,0}=4m_n-4m_{n-1}+m_{n-2}$ independent coefficients. Projection modulo the common scale gives a $\PP^{V-1}$ before the determinant test. The family of ordered pairs of curves has Euler number nine. When they differ, every non-zero class of entries gives a non-zero determinant polynomial. When they coincide, $h$ directions give zero determinant. They are the restrictions of degree-$n$ forms to the common curve. The coincidence locus has Euler number three. This leaves $9V-3h$ in the CM count, so the determinant exclusion cancels precisely the $3h$ from the point count. This is the higher-rank version of the cancellation in \eqref{eq:rankthree}.

\paragraph{The exceptional quadratic matrix}
At four branes the two projected blocks of size two can also be linked by a map of full rank. This allows a $2\times2$ matrix of quadrics. It has seven independent arrows because $m_2=7$. A singular stable matrix factors into a column and a row of independent linear forms. A constant factor would fail \eqref{eq:subspace}. Each pair of forms specifies a two-plane, so the Euler number is $3\cdot3=9$. Their smooth sign is negative, so deletion adds nine. This correction belongs to the neutral quadratic matrix. The $+9$ in \eqref{eq:sequence} belongs to the \emph{charged} linear matrix.

We set $A_r=(-1)^{m_r-1}(m_r-n)p_n$. Combining the channels with the integrated point contribution of Proposition~\ref{prop:twolevels} gives
\begin{equation}
 \Om_{r,0}[r-2]=
 \begin{cases}
  A_3+\Kbar_{3,3},& r=3,\\
  A_4-9V+9+\Kbar_{7,2},&r=4,\\
  A_r+9V,&r=5,6 .
 \end{cases}
 \label{eq:neutralcollision}
\end{equation}
For $r=4$, $p_2=40752$, $V=17$ and $\Kbar_{7,2}=-497/4$. Thus $-815040-153+9-497/4=-3261233/4$. At five and six branes the two corrections are $243$ and $387$. Proposition~\ref{prop:twolevels} gives the law beyond these examples.

\newsub{Local index assumptions}\label{sec:local}
The extra solutions and exclusions in Sect.~\ref{sec:neutral} give ordinary Euler numbers. At an intersection of families, the protected index weights each configuration by the intrinsic Behrend function $\nu_{\cM}$ of the full moduli space. In a critical chart with $N$ complex fields it equals $(-1)^N(1-e(\mathcal F))$, where $\mathcal F$ is the local Milnor fibre, a nearby non-zero level of the superpotential in a small ball \cite{Behrend}.

\paragraph{A local superpotential}
After solving all independent constraints, we denote the remaining equations for the brane and its marked points by $f(x)=0$. For a neutral surface they are evaluations of its equation at the points. With flux they require a row of the unpaired Chan--Paton space to annihilate the matrix \eqref{eq:flagres}. In the open-string deformation complex the reverse string $t$ pairs with the obstruction to solving these equations. After removing massive pairs and fixing the overall scalar, the local model used for the \tagg{L} entries is
\begin{equation}
 W=t^{\rm T}f(x)+O(t^2).
 \label{eq:local}
\end{equation}
In a cyclic interaction involving a marked map, one reverse arrow closes the path. Terms with exactly one such arrow give the deformed map equation $f$. The general critical-chart results \cite{Darboux,cyclic} leave the higher interactions to be determined. We state the weights used at the intersections as local hypotheses. For the split pair below we first remove disconnected configurations in the Hall algebra \cite{JS}.

\paragraph{Inputs to the signed counts}
The three hypotheses below concern the full local weight. We suppress non-degenerate quadratic pairs in the potentials and include the dimensions of smooth spectator fields in the signs.

\begin{enumerate}[label=\textup{\arabic*.},leftmargin=1.8em]
 \item \textbf{Hypothesis \tagg{L} (failed evaluations).}
 At the first exceptional point incidence \eqref{eq:Z} and the exceptional one-point rows of \eqref{eq:point}, the transverse chart has the weight of $W=t\sum u_i v_i$ for one missing equation, or of $W=t^{\rm T}Au$ for two, with the matrix variables specified below. This pointwise model gives the incidence sign $s_r=(-1)^{m_r-1}$ for the neutral excess and $(-1)^D$ for a marked flux curve, with $D$ as in \eqref{eq:lead}. For the two distinct constituents in Sect.~\ref{sec:equal} this input concerns only the exceptional rows of the marked non-split family. The analogous exceptional pairs on $X_8$ are described in Sect.~\ref{app:octpairs}.

 \item \textbf{Hypothesis \tagg{A} (coincident defects).}
 For the degree-one flux curve with two defects and two independent quotient rows, the residual potential has the weight of $\operatorname{tr} X[Y,Z]$ after eliminating four row equations. At the exceptional rank-five pair we also use $t^{\rm T}Au$ with four columns. The two-point contribution in \eqref{eq:twoQ} and its excess then carry $(-1)^{M+1}$. For the neutral triple at rank four we use $t\,u\cdot v$ at corank one and $t^{\rm T}(Au+cv)$ at the tangent plane, with three columns in $A$. The resulting excesses in Appendix~\ref{app:triple} carry the incidence sign $-1$.

 \item \textbf{Hypothesis \tagg{T} (the next neutral level).}
 At $j=r-1$ the failed point evaluations and marked matrices, including their intersections, retain the incidence weight $s_r$ on the excess terms. For the new pair of curves the assumed residual interaction is $W_{\rm pair}=\lambda^{\rm T}B'\lambda+u\,a^{\rm T}\lambda$ of Sect.~\ref{sec:weights}. On the diagonal $C=U$ we assume that the weighted Euler integral over the non-zero residue locus vanishes. For $r\ge6$ the off-diagonal contribution is $6s_r$. The rank-five exception is given in Appendix~\ref{app:next}.
\end{enumerate}
The regular incidence uses the Hilbert-scheme weight. The superscript \tagg{S} refers to the matrix calculation of Sect.~\ref{sec:quiver}.

\paragraph{Weights within the model}
The Milnor fibres of the proposed transverse potentials admit a common check. At the origin of the transverse chart the circle rotating $t$ and $u$ with opposite phases preserves the first two potentials in \tagg{L} and has no fixed point on a nearby non-zero level. For $t^{\rm T}(Au+cv)$ one rotates $v$ like $u$. For $\operatorname{tr}X[Y,Z]$ the three traceless parts form a $3\times3$ matrix whose determinant is proportional to the potential. Multiplication on the left by $\operatorname{diag}(\zeta,\zeta^{-1},1)$, $|\zeta|=1$, fixes only matrices of determinant zero. For the remaining term $\beta v^2$ in \tagg{T}, the weights $(-2,1)$ give the same conclusion. The actions preserve a small ball for an invariant norm. Localization of Euler characteristic therefore gives $e(\mathcal F)=0$ in each of these transverse models. Under the local weight hypotheses above, this calculation fixes the sign from the parity of the number of fields.

\paragraph{A single dependent equation}
A neighbouring CM branch can constrain the higher interactions in \eqref{eq:local}. In a chart divisible by $t$ with non-degenerate transverse quadratic form $\sum_{i=1}^{k}u_i v_i$ in $W/t$, the Morse lemma with parameters gives $W=t(u\cdot v+h(t,w))$, where $w$ denotes the spectator fields. On a neighbouring CM branch with $t\ne0$ the critical equations set $u=v=0$. If this branch projects onto an open subset of the $(t,w)$ space and its closure contains the original point, constancy of $W$ there forces $h=0$ by analytic continuation.

For \eqref{eq:Z} one has $k=3n-\dim\mathcal B$, with $\mathcal B$ the family of exceptional point configurations. The ranks for $r=3,4,5,6$ are $3,3,6,8$. The dimension of the point configuration together with its support is $m_r+2n-1$. The neighbouring CM dimensions $10,21,30,46$ are smaller by $2k-2$, as required. Lemma~\ref{lem:smoothing} gives an explicit deformation between the descriptions. For two remaining equations the local model is $f=Au$ with $A$ a freely varying $2\times\ell$ matrix. The corresponding drop is $2(\ell-2)$, with $\ell=3$ for $(4,1)$ and $\ell=4$ for the special pair at $(5,1)$. The count of fields tests the proposed interactions. Proposition~\ref{prop:twolevels} computes the integrated first neutral correction directly. The exceptional charged rows use \tagg{L} and coincident defects use \tagg{A}.

\paragraph{The effect of the base point}
Away from $p_*$ the row equations for one point vary independently. At $p_*$ a cubic is $y$ times a linear form plus a cubic in the local coordinates $x_i$, so its gradient is free even when its value is fixed. With quotient row $\lambda$, the exceptional cases in \eqref{eq:point} have the following residual equations. Here $d_{p_*}$ denotes differentiation at $p_*$.
\begin{center}\small
\begin{tabular}{@{}cclc@{}}
\toprule
$(r,a)$&$\lambda$&Condition for a loss of rank&CM dimension\\
\midrule
$(4,1)$&$(l,1)$&The two shifted cubic gradients have rank $<2$.&20\\
$(4,2)$&$(0,1)$&$A_2(p_*)=D_2(p_*)=0$, $d_{p_*}B_3=0$.&17\\
$(5,2)$&$(l,1)$&$B_4(p_*)=0$, $d_{p_*}D_3+l\,d_{p_*}L=0$.&30\\
$(6,3)$&$(l,1)$&$B_5(p_*)=0$, $d_{p_*}D_3+l\,d_{p_*}L=0$.&45\\
$(6,3)$&$(1,0)$&$B_5(p_*)=0$, $d_{p_*}A_3$ proportional to $d_{p_*}L$.&45\\
\bottomrule
\end{tabular}
\end{center}
For $(4,2)$ the remaining equation pairs the three positions with the gradient and the quotient displacement with $A_2(p_*)$, giving $k=4$. The last three cases give $k=3$. When the differential is surjective there is no reverse variable left in \eqref{eq:local}. The one-point family has dimension $D+2$, hence the sign of the ground state.

\paragraph{Four branes in the middle residue}\label{sec:equal}
For $(r,d,E)=(4,2,5/2)$ the constant term $\chi(F)/r$ is four. The allowed $4\times4$ linear matrices give $-1365/16+9=-1221/16$. One can see the nine directly. The excluded split configuration consists of \eqref{eq:skew} and a size-one factor in $\PP^2$. The two stable factors are nonisomorphic and have no morphisms in either direction. The quiver Euler form between them is $(2-3)3\cdot1=-3$. Higher extensions vanish, so there are three extension modes in each direction. Counting their union once at the split point and subtracting the disconnected product gives the excluded contribution
\[
 -3\lim_{\mathfrak q\to1}\frac{\mathfrak q^{-3}(2\mathfrak q^3-1)-1}{\mathfrak q-1}=-9 .
\]
The calculation also gives a check before Euler specialization. The size-one factor varies in $\PP^2$, with polynomial $1+\mathfrak q+\mathfrak q^2$. The two extension spaces have $2\mathfrak q^3-1$ points in their union. The stabilizer at the split pair has order $(\mathfrak q-1)^2$, and the two contributions to the logarithm carry $D_4=\mathfrak q^{-8}$ and $D_3D_1=\mathfrak q^{-5}$. Removing that locus therefore changes the regulated connected answer by
\[
 \frac{1+\mathfrak q+\mathfrak q^2}{\mathfrak q-1}
 \left[\mathfrak q^{-8}(2\mathfrak q^3-1)-\mathfrak q^{-5}\right]
 =\mathfrak q^{-8}(1+\mathfrak q+\mathfrak q^2)^2 .
\]
At $\mathfrak q=1$ this quiver calculation recovers the correction $+9$ in \eqref{eq:sequence}.

\paragraph{A point on the flux background} Here the two orders of binding are counted by the Hall logarithm of the sheaf stack with its intrinsic weight. The stable constituents $A=\oo_S(-1)$ and $B=\I_{p/Y}$ have the same reduced polynomial, with $S\in|H|$, $Y\in|3H|$ and $p\in Y$. They have no maps in either direction and $\chi(A,B)=0$ by Riemann--Roch. Resolving $A$ gives
\[
 \dim\ext^1(A,B)=h^0(B(2))-h^0(B(1))+h^1(B(1))=4 .
\]
Indeed $H^1(B(2))=0$, and $h^0(B(2))=6$, $h^0(B(1))-h^1(B(1))=2$ even at $p_*$. Duality gives the same dimension in reverse.

At fixed factors the quadratic term of the Hall logarithm subtracts half the stack of two-step filtrations \cite{JS}. The split object has two such flags, each with the full stabilizer $(\CC^\times)^2$, so it cancels before weighting. Each non-split object has a unique flag and only the common scalar automorphism. After removing this scalar the contribution is $\tfrac12(J_{AB}+J_{BA})$, with $J_{AB}$ the Euler integral of the resulting weight over $\PP\ext^1(A,B)$. The common scalar changes both signs in the same way. The extension identity \cite[Thm.~5.11]{JS} gives $J_{AB}=J_{BA}$ since the pairing vanishes. Thus a single extension order suffices, even if individual weights vary.

The order containing $A$ as a subsheaf is the marked family. Pullback from $\oo_Y$ induces $\ext^1(\oo_Y,A)=H^0(\oo_S(2))\simeq\ext^1(B,A)$ since $\ext^1(k_p,A)=0$ by depth and both sides have dimension four. This gives the $\PP^3$ already included in \eqref{eq:point}, with \tagg{L} used at the exceptional rows. The total is $82887-1221/16=1324971/16$. Inverting the multicover sum gives $82812$.

\newsub{Two units of excitation in the first charged sector}\label{sec:two}
We return to degree one at energy $E_0+2$. In \eqref{eq:groundcost} we can take $(g(C),p)=(2,2)$ or $(0,0)$. The first possibility puts the momentum into two points and the second puts it entirely into flux. The mixed choice $(1,1)$ is excluded by Sect.~\ref{sec:curveclose}. Either allowed pair gives the same D2 and D0 charges. At five branes extra matrix configurations enter as well.

\paragraph{Two points on a flux background}
The degree-one curves form a family over $\PP^2$. Each is a double cover of a line branched at the roots of a quintic and at infinity. The discriminant of the quintic has degree $40$. Its normalization is cut out by $f=f_y=0$ of degrees $10,8$ in $\PP(1,1,1,2)$ and has Euler number $-520$. A triple root gives a cusp and two double roots give a node. Their numbers are $10\cdot8\cdot6/2=240$ and $[-520-(2-39\cdot38)]/2-240=240$. Integrating over the smooth and singular curves therefore gives
\begin{equation}
 \int e(C)=-286,\qquad \int e(C)^2=1812,\qquad
 \int e(\Hilb^2 C)=\frac{1812+286}{2}-286-520=243 .
 \label{eq:fibres}
\end{equation}
The last count includes tangent directions at a double point. The extra directions at a singularity are parametrized by the normalization of the discriminant.

The number of surface coefficients is $M=2m_{r-1}-m_{r-2}$. When degree $r-1$ separates both point conditions, the Euler number before the index sign is
\begin{equation}
 (M-2)\left[3p_2+e_X\int e(C)+\int e(\Hilb^2 C)\right]
    =(M-2)\,204867 .
 \label{eq:twoQ}
\end{equation}
For distinct points each point on the flux curve gives a factor of two. At coincidence a single row can remember a tangent direction, or two independent rows can survive at the same point. In the first case we write the row as $[u:v]$ over $\CC[\epsilon]/(\epsilon^2)$. The numbers of choices in the two charts are
\begin{center}\small
\begin{tabular}{@{}lrr@{}}
\toprule
Position and direction&$v$ invertible&$v$ noninvertible\\
\midrule
$p\notin C$&$M-2$&0\\
$p\in C$, transverse to $C$&$M-3$&1\\
$p\in C$, tangent to $C$&$M-4$&$M$\\
\bottomrule
\end{tabular}
\end{center}
In the last column $u=1$ and $v=\lambda\epsilon$. For a transverse direction the equation fixes a non-zero $\lambda$ on a punctured line of bottom-row values. For a tangent direction $\lambda=0$ always works. Two independent rows require the whole matrix to vanish and add $M-2$ for each $p\in C$. These are the collision contributions in \eqref{eq:twoQ}.

At $r=5$ quartics fail to separate the special pairs \eqref{eq:Z}, a locus of Euler number six. The gain is one for a different degree-one curve and two for the same curve, giving $6(3+1)=24$. At $r\ge6$ the degree suffices to separate a pair. For two independent rows we use the determinant weight in hypothesis \tagg{A}, and for special pairs we use its two-equation model. The first such charged coefficient is $\Om_{5,-1}[3]=12\,640\,330$ in Table~\ref{tab:dec}.

\paragraph{A different way to carry the same charge}\label{sec:graph}
A degree-one genus-zero curve projects isomorphically to a line in $\PP^2$. If the three linear coordinates were all proportional on it, it would instead be a genus-two fibre. The remaining fields on the line are a quadratic $y$ and a quintic $z$. Requiring $z^2=f_{10}(x,y)$ sets eleven coefficients to zero. A line has two parameters and the two fields have three and six coefficients, so a generic equation leaves isolated graphs.

We can count these isolated configurations by integrating over the zero modes of the two polynomial fields. A compactification of the coefficient space also creates solutions at infinity. We must subtract their contribution before interpreting the answer as a count of physical curves. The bundle $R$ has as its fibre over each line the two-dimensional space of linear forms on that line. We homogenize with a variable $t$ and use the weighted coordinates $t,y,z$ in $\oo[1]\oplus\Sym^2R[2]\oplus\Sym^5R[5]$. Integrating the eleven equations for $z^2-f_{10}(tx,y)$ over this compact space gives
\[
 I_{\rm full}=\frac{10^{11}}{2^3 5^6}\int_{\PP^{2*}}
 \left[\frac{c(\Sym^{10}R/10)}
 {c(\Sym^2R/2)c(\Sym^5R/5)}\right]_2=80000 .
\]
The slash denotes division of each Chern root by the indicated weight, and $[\,]_j$ selects complex degree $j$. At $t=0$ the equations have the spurious solutions $y=l^2$, $z=l^5$. They specify a line with a marked point. We set $h=c_1(\oo_{\PP(R)}(1))$ and $u=c_1(R)+h$. Expanding normal to this family, the transverse variables $t$, the remaining quadratic coefficient and the six quintic coefficients have weights $1,2,1,1,2,3,4,5$. The eleven equations start at orders $\max(1,i)$ for $0\le i\le10$. Cancelling the common normal factors gives the excess contribution \cite{weighted}
\begin{equation}
 I_{\rm flag}=\frac{6\cdot7\cdot8\cdot9\cdot10}{2}
    \int_{\PP(R)}\left[\frac{(1+h+u)^4}{1+h}\right]_3=-151200 .
 \label{eq:excess}
\end{equation}
Indeed $h^2+c_1(R)h+c_1(R)^2=0$ and $\int h c_1(R)^2=1$, giving $-10$ for the integral. The residual equation requires the quintic in $\xi^2+v$ to be a square in $\xi$. Generically its root multiplicities must be $(2,2,1)$, with $v$ the simple root. Each of the 240 nodes then leaves the lines through one point. The two double roots fix the motion of that point, and the surviving excess line has degree one since $u$ restricts to zero and $h$ to degree $-1$. The physical graph count is
\begin{equation}
 I_{\rm graph}= I_{\rm full}-I_{\rm flag}-240=230960 .
 \label{eq:graphanswer}
\end{equation}
At higher rank the family of surfaces supporting each graph has Euler number $m_r-r-1=M-2$, precisely the factor in \eqref{eq:twoQ}.

\paragraph{The first non-polar term of the primitive genus}
The graphs also explain how a single brane can carry momentum through flux at zero net degree. Its projected line fixes a unique hyperplane $P$. The associated D4 configuration on $P$ is $F=\I_{C/P}(1)$. The hyperplane flux and the degree of $C$ cancel in $d$. On a smooth $P$, adjunction gives $C^2=-3$. Thus $v=h_1-C$ has $v^2=1-2-3=-4$, so \eqref{eq:fluxbudget} gives $E=2$ with no points. Equivalently, $\chi(F)=\chi(\oo_P(1))-\chi(\oo_C(1))=3-2=1$, which gives the same level by \eqref{eq:intrinsicE} even on a singular support. 

For two point defects the generic pair determines a unique hyperplane. The pairs that impose only one condition leave a $\PP^1$ of hyperplanes and thus increase the Euler characteristic by one each. They lie on the common curve of two independent linear forms, so their Euler number is $243$ by \eqref{eq:fibres}. The point contribution is therefore $p_2+243=40752+243=40995$. Adding the flux graphs of \eqref{eq:graphanswer} gives
\[
 [q^{13/24}]h_{1,0}=40995+230960=271955 .
\]
Thus the first coefficient beyond the two inputs of \eqref{eq:decJ} tests the onset of a new flux excitation.

\Needspace{18\baselineskip}
\paragraph{The extra matrices at five branes}
The shifts $1,1,2,2,3$ give two further families. A quadratic column and a cubic column give $\binom72(2m_3-m_1)-9(m_2-m_1)=447$. The subtraction excludes a common linear factor. The other matrix has the form
\[
 \begin{pmatrix}
 L_1&A_2&B_3\\L_2&P_2&Q_3\\0&H_1&D_2
 \end{pmatrix}.
\]
It specifies curves $C=(L_1,L_2)$ and $T=(H_1,D_2)$. The linear forms in the first column are independent and $H_1$ cannot divide $D_2$ by stability. The choices have Euler number $3\cdot12$, and $25$ coefficients remain free modulo changes of basis. On the locus $C\subset T$, of Euler number twelve, the determinant has a two-dimensional kernel. This gives $36\cdot25-12\cdot2=876$. The constant corner can deform, so both families have even ambient dimension $32$.

For $d=1$ the ground energies at ranks five and six are $8/5$ and $25/12$. Adding two units of momentum therefore gives Fourier grades $3$ and $4$, respectively. With the stated point signs the two computations read
\[
 \begin{aligned}
 \Om_{5,-1}[3]&=29(204867+230960)+24+447+876=12640330,\\
 \Om_{6,-1}[4]&=-46(204867+230960)=-20048042 .
 \end{aligned}
\]
The two grades describe the same excitation $i=2$. In both cases it can be carried by two point defects on a brane carrying a genus-two flux curve or by a rational flux curve. The extra matrices at rank five account for the additional channels at this energy. Equation~\eqref{eq:doublehigher} gives the continuation at higher rank.

\paragraph{The exceptional second grades at low rank}
The \fixedlink{RESULTS.md}{additional incidence calculation} extends the comparison in Table~\ref{tab:known} to all seven rank-two and eleven rank-three polar positions in \cite[Sect.~4.1]{AFKP} and \cite[Eq.~(6.4)]{CYC}, with the local weights of that model. At rank two the neutral grade two is $5p_2+6+12=203778$. The six extra incidences arise when a pair fails to impose two conditions on quadrics, including tangent directions at $p_*$. The remaining twelve come from additional CM configurations. At rank three the same grade gives
\[
 \begin{aligned}
 \Om_{3,0}[2]&=11p_2-283-6559+6=441436,\\
 \Om_{3,-1}[2]&=9(204867+230960)+24+12+60=3922539 .
 \end{aligned}
\]
In the first line the corrections count the excess for two points, a marked linear matrix and two distinct pencil curves. In the second, the extra terms come from special pairs and from CM presentations with and without a constant pivot. They account for the $96$ missed by extrapolating \eqref{eq:doublehigher} below its range.

\paragraph{The weight-five coordinate at rank ten}
At $r=10$ the last independent residue is $d=5$. The endpoints $n=5,10$ in \eqref{eq:curve} now tie, and the equation of the flux curve can contain $z$. Cutting by a general hyperplane removes the ambiguity. Proposition~\ref{prop:genusall} gives $g_{\max}=16$, excludes a loss of one and requires degrees $(1,5)$ at the maximum. We must therefore include $z$ in the full space of quintics. It has a non-zero value at $p_*$. With $b_5=13$, $B_5=39$, $M=160$ and $U_5=12(2e_X+1)$, equations \eqref{eq:lead} and \eqref{eq:point} give $\Om_{10,-5}[11]=-6240$ and $\Om_{10,-5}[12]=2882988$. The same hyperplane argument applies above degree five and permits the full weighted coordinate ring at higher ranks. Appendix~\ref{app:highdata} gives both sectors through rank ten. The tables in \mswdata{X10} extend to rank~50, with ranges and assumptions in the \mswcoverage{}.

In these examples the number of surface equations grows with the D4 charge. The cost of introducing a second flux curve grows as well. This is the origin of the simplification at fixed excitation. Section~\ref{sec:uniform} determines the threshold at which the second curve enters and proves the counting rules below it.
\Needspace{12\baselineskip}

\newsec{Polar coefficients at arbitrary charge}\label{sec:uniform}

\begin{table}[H]
\centering\small\renewcommand{\arraystretch}{1.107}
\pdfbookmark[2]{Dictionary for the proofs}{dictionary}\caption*{\textbf{Dictionary for the proofs.} The large-volume object $F$ has rank zero on $X$. Its D4 multiplicity is $r$, even when the generic rank on its own support is one.}
\begin{tabularx}{\linewidth}{@{}>{\raggedright\arraybackslash}p{.334\linewidth}>{\raggedright\arraybackslash}X@{}}
\toprule
Geometric description&Physical meaning in this calculation\\
\midrule
Pure two-dimensional sheaf $F$&
D4 data with no separate curve or point component.\\
Determinant support $P\in|rH|$&
The wrapped surface with its multiplicities, given by $\det T=0$ for a square matrix.\\
CM sheaf and CM hull $F^{**}$&
The hull removes point defects. The quotient $F^{**}/F$ measures their D0 charge.\\
Section of $F$&
An open string from the trivial brane to $F$. Its image locates the unfluxed part.\\
Twisted dual $F^\vee_r$&
Reversal of flux, $d\mapsto-d$ at fixed $E$.\\
Ideal $\I_{C/P}$ and dual $D_C$&
The two flux orientations, $\oo_P(-C)$ and $\oo_P(C)$ for a Cartier curve on a smooth sheet.\\
Pencil and pencil curve&
A one-parameter family of hyperplanes. Their common curve on $X_{10}$ carries a unit of flux.\\
Linear matrix pencil&
The mass matrix $T(x)=\sum x_iT_i$ of bulk modes.\\
Length-$j$ scheme $Z$, $\Hilb^j X$&
Point defects and their parameter space, including directions and multiplicities at collisions.\\
Quot scheme of $D_C$&
Point excitations and their gauge quotient on a brane carrying flux.\\
Incidence space of flags $C\subset P$&
A moving surface and a flux curve constrained to lie on it.\\
Gieseker semistability&
At equal slope, $\chi(F)/r$ bounds the reduced constant of each sub-configuration in \eqref{eq:stability}.\\
Moduli stack and its logarithm&
The quotient retains unbroken gauge symmetries. The logarithm gives the connected rational count.\\
Behrend function $\nu_{\cM}$&
The local index weight, equal to $(-1)^{\dim\cM}$ at a smooth point.\\
\bottomrule
\end{tabularx}
\end{table}

\paragraph{Inputs to the two calculations}
The proof of the product formula \cite[Thm.~1.1(ii)]{Feyz} and the argument of Klemm et al.~\cite[App.~A.6, Thm.~4]{AFKPS} classify the rank $+1$ and $-1$ factors at a wall and sum their contributions to the index. For fixed curve and point data and sufficiently large divisor degree, \cite[Thms.~1--2 and Rem.~6.1]{FT} already gives a projective incidence description with its sign and discusses the transition to two curves.

The proofs of Theorems~\ref{thm:neutral} and~\ref{thm:fixedflux} use no MSW worldsheet input. We start from a semistable sheaf at large volume. A stability estimate forces a map from an ideal. Its two curve degrees bound the energy by \eqref{eq:twoidealenergy}, using the genus bound of Proposition~\ref{prop:genusall}. This argument treats irreducible, reducible and non-reduced supports. It gives the neutral range $j<r-2$ and, for $r\ge3d+11$, recovers the charged curve and point quotient uniquely. The sectionless example at $i=r-d-2$ makes the latter range sharp. The MSW interpretation identifies the resulting index with a Fourier coefficient through \eqref{eq:oneindex}. Theorem~\ref{thm:product} below gives a separate check of the totals by wall crossing.

\paragraph{Overlap with the DT--PT product formula}
For $H^3=1$ the quantity in \cite[Thm.~1.1(ii)]{Feyz} is $Q_H(v)=12E/r$. The theorem assumes the undeformed tilt-stability bound on the third Chern character (the BMT inequality \cite{BMT}) and requires $E<F_r$. The stronger result \cite[App.~A.6, Thm.~4]{AFKPS} uses the same inequality and requires $E<K_r$. Its divisibility hypothesis is automatic for $H^3=1$. The cutoffs are
\[
 F_r=\frac{r^2-5r/2+2-2/r}{12},\qquad
 K_r=\frac r{12}\min\left\{\frac{r^2}2-\frac18,r-\frac12\right\}.
\]
These numerical ranges contain the full neutral interval $j\le r-1$ from $r=14$ and $r=12$, respectively. The comparison depends on charge and grade. For example, Theorem~\ref{thm:fixedflux} includes $(r,d,i)=(14,1,10)$, where $E=449/28>K_{14}$. At fixed $d,i$ both cutoffs eventually exceed $E$.

The original BMT hypothesis is stronger than the estimate used here. We prove a sufficient range for $X\in\mathcal U_{10}$ using only the corrected third-character estimate of Lemma~\ref{lem:static}. Integrality of the two determinant charges compensates for part of the correction.

\begin{auxresult}[A product range on the decantic]\label{thm:product}
On $X\in\mathcal U_{10}$ use the conjugate lift $\mu=d$, $0\le d\le r/2$. Put $i=E-E_0(r,d)$, $n=i-d(d+1)/2$ and $E_0(r,0)=0$. For $r\ge6$ define
\[
 B_{r,d}=\frac r6\left(r-4-d+\frac{2d}r-\frac{d^2}{r^2}\right).
\]
For $E<B_{r,d}$ the index is the sum over integers $x\ge0$ with $d+x<r/2$ of
\[
 \sum_{n_1+n_2=n-rx}(-1)^\gamma\gamma\,\PT(x,n_1)\DT(d+x,n_2),
 \qquad \gamma=r(d+x)+n-m_r .
\]
\end{auxresult}

\begin{proof}
In the centred coordinates of Appendix~\ref{app:bn} put
\[
 b=-r/2-d/r,\qquad R=r/2-1+d/r,\qquad
 \sigma_* =r^2/4-6E/r-3.
\]
The range is exactly $\sigma_*>R^2$. Since $C_3^b=r^3/24-E$, Lemma~\ref{lem:static} excludes semistability just below $\sigma_*$, still above $R^2>1/4$. The subtraction of three comes from $\Gamma\cdot H=1/2$. We use the weak tilt invariants of \cite[Sect.~2]{Feyz}. Their wall-crossing law follows under the Calabi--Yau hypotheses $K_X=\oo_X$, $H^1(\oo_X)=0$ by the openness and boundedness argument of \cite[Sect.~5, before Cor.~5.1]{Rekuski}. Thus $\Gamma$ locates the empty chamber. The ordering of states uses the first tilt alone, with slope $\nu_{b,\sigma}$ of Appendix~\ref{app:bn}.

At a wall each finite-slope factor of rank $k$ has $C_2^b=k\sigma/2$. The tilt discriminant gives $C_1^b\ge |k|\sqrt{\sigma}$. These positive degrees sum to $r$. Since $4R>r$, a change of stability requires exactly one pair of ranks $+1,-1$. For this pair the integral first Chern numbers satisfy
\[
 C_1^+\ge b+\sqrt{\sigma}>-1,\qquad
 C_1^-\ge -b+\sqrt{\sigma}>r-1+2d/r.
\]
Thus $C_1^+=0$, $C_1^-=r$, leaving no surface factor. At $2d=r$ even this pair is excluded. Any proper equal-slope surface factor has degree below $r$, so the same estimate precludes any wall for it on this path. A strictly slope-semistable splitting at large volume would therefore persist to the empty chamber. Thus the slope-semistable objects of this class at large volume are slope stable and hence Gieseker stable.

Let $s$ be the value of $\sigma$ at the crossing. Along the vertical through $b$ the three slopes are
\[
 \nu_{b,\sigma}(v_+)=\frac{s-\sigma}{-2b},\qquad
 \nu_{b,\sigma}(v)=0,\qquad
 \nu_{b,\sigma}(v_-)=\frac{\sigma-s}{2(r+b)} .
\]
The order reverses at $s$, independently of $C_3$ and $\Gamma$. To identify the constituents, follow the common slope line in $(b',w)$, with $2w=(b')^2+\sigma'$ and $\sigma'=s-(b'-b)^2$. We need only $1-r\le b'\le-1$. The difference $\sigma'-\{b'\}(1-\{b'\})$ is affine between consecutive integers and at each integer is at least $s-R^2>0$. Thus both paths and the upward verticals at their ends stay in the domain of Lemma~\ref{lem:static}.

For $v_+$ at $-1$ and $v_-$ at $1-r$, the twisted degree is one. A genuine wall there would split it into positive integers. For either constituent all its numerical wall lines pass through its projected Chern character, outside the open region $2w>(b')^2$ by the discriminant. A further wall could therefore only coincide with our line, contradicting degree one at the endpoint. Transport in either direction identifies the factors with an ideal and the twisted shifted dual of a stable pair \cite[Prop.~2.2 and Lem.~2.4]{Feyz}. Their classes are
\[
 v_+=(1,0,-d-x,-n_2),\qquad v_-=e^{-rH}(-1,0,x,-n_1).
\]
Addition gives $n_1+n_2=n-rx$, and Riemann--Roch gives $\chi(v_-,v_+)=\gamma$. In going from the empty chamber to large volume the two-factor jump has multiplier $(-1)^{\chi(v_+,v_-)-1}\chi(v_+,v_-)=(-1)^\gamma\gamma$ \cite[proof of Thm.~1.1]{Feyz}.

The degree $x$ of the negative-rank factor fixes $\sigma=(r/2-d/r)^2-2x$. Thus $\sigma>R^2$ forces $x<(r-1)(1-2d/r)/2$ and $d+x<r/2$. For the converse, Proposition~\ref{prop:genusall} gives $n_a\ge-a(a+1)/2$ for either factor of degree $a$ after allowing for extra points, so $i\ge x(r-d-1-x)$. It follows that
\[
 \frac{3E}r-\frac d2+\frac{d^2}{2r^2}-x
 \ \ge\ \frac{d(2r^2-3r-3rd+4d)}{2r^2}
      +x\left(2-\frac{3(1+d+x)}r\right)\ge0 .
\]
Hence every non-zero summand in the stated range has $\sigma\ge\sigma_*+3$. This also gives finiteness.
\end{proof}

\paragraph{Comparison with the fixed-stability thresholds}
For $d=0$, $B_{r,0}=r(r-4)/6$ contains the grade $j=r-2$ from $r=9$ and $j=r-1$ from $r=10$. For $r=3d+c$, $c\ge11$, the endpoint of Theorem~\ref{thm:fixedflux} is included since
\[
 6r(B_{r,d}-E_0-r+d+2)=(6c-61)d^2+(5c^2-49c+36)d+c(c^2-10c+12)>0 .
\]
The cost $x(r-d-1-x)$ increases on the allowed integers. Its first positive value is $r-d-2$, as in \eqref{eq:twoidealenergy}. Below it only $x=0$ contributes, giving $(-1)^{rd+n-m_r}(rd+n-m_r)\DT(d,n)$. In particular $\PT(0,0)=1$ and $\DT(0,j)=(-1)^jp_j$ recover \eqref{eq:neutralpreview}.

\paragraph{The two neutral corrections} We can compute the needed degree-one pair counts directly. By Proposition~\ref{prop:genusall} the curve is a genus-two pencil curve $C$ with zero or one marked point. These moduli are $\PP^2$ and the universal curve $\operatorname{Bl}_{p_*}X$. Indeed for the pair sheaf $G=\oo_C$ or $\I_{p/C}^*$, each defining linear form acts to first order on a deformation by a section of $\mathcal{E}nd(G)(1)$. This space is generated by the remaining linear coordinate. For $G$ invertible this follows from $h^0(\oo_C(1))=1$. At a singular mark, evaluation on the pair section embeds $\mathcal{E}nd(G)$ into $G$, and duality gives $h^0(G(1))=1+h^0(\I_{p/C}(1))=1$ since $p\ne p_*$. Subtracting an infinitesimal multiple of that coordinate lifts both equations to annihilate the deformation. On the moving Gorenstein curve duality recovers the length-one mark, so the indicated smooth families exhaust the tangent spaces. Hence $\PT(1,-1)=3$, $\PT(1,0)=-(e_X+2)=286$ and by \cite{Bridgeland}, $\DT(1,0)=286-3e_X=1150$.

As a numerical check, the \supplink{data/GV\%26PT/X10/GV_X10.csv}{degree-one GV numbers} $(231200,280,3)$ give $(\PT(1,n))_{n=-1}^1=(3,286,231203)$. Multiplying by the degree-zero DT series gives $(3,1150,435827)$. The corresponding D4 terms in Sects.~\ref{sec:one} and~\ref{sec:two} are $|B_1e_X+U_1|=1150$ and $204867+230960=435827$. In particular $I_{\rm full}-I_{\rm flag}=231200=\GV_1^{(0)}$ before removing the $240$ nodal contributions. In the neutral $x=1$ channel the first two convolutions are
\[
         3\cdot3=9,\qquad 1150\cdot3+3\cdot286=4308 .
\]
With $V=m_r-2r+2$ the pairings are $-V$ and $1-V$. The signed terms are exactly the corrections in \eqref{eq:cs1} and \eqref{eq:cs2}. The product fixes the first total for $r\ge9$ and the second for $r\ge10$, independently of \tagg{L} and \tagg{T}. The separate terms $3(r-3)$ and $9V-3(r-3)$ in Proposition~\ref{prop:twolevels} require the incidence analysis.

Of $222$ printed positions, $115$ satisfy $E<F_r$ and $31$ more satisfy $E<K_r$. All agree numerically. The corrected argument covers $95$ positions, four beyond both cutoffs. All $95$ agree, including $40$ non-zero terms.

\Needspace{10\baselineskip}
\subsection{Neutral sheaves below the first correction}

The following deformation statement will allow the point count to retain its intrinsic sign, even at a singular point of the Hilbert scheme.

\begin{incidencelemma}[Deformations of the neutral incidence]\label{lem:incidence}
For a length-$j$ subscheme $Z\subset P\in|rH|$ on $X\in\mathcal U_{10}$, we assume that $F=\I_{Z/P}$ is stable and $H^1(\I_Z(r))=H^2(\I_Z(r))=0$. The map from the incidence of $(Z,P)$ to the moduli of stable sheaves, sending a pair to $F$, identifies the deformation functors at this point after rigidifying the scalar automorphisms. The pullback of the intrinsic Behrend function of the sheaf moduli is $(-1)^{m_r-j-1}$ times that of $\Hilb^j X$ pulled back along the incidence projection.
\end{incidencelemma}
\begin{proof}
With $L=\oo_X(-r)$ the defining extension is
\[
 0\longrightarrow L\xrightarrow{s}\I_Z\longrightarrow F\longrightarrow0 .
\]
Serre duality on the Calabi--Yau threefold gives
\[
 \operatorname{Ext}^i_X(\I_Z,L)=H^{3-i}(\I_Z(r))^*=0\qquad(i=1,2).
\]
Also $\operatorname{Hom}(\I_Z,L)=H^0(L)=0$, since homomorphisms to a line bundle extend across the finite set. Applying $\operatorname{Hom}(-,L)$ and using $H^1(\oo_X)=0$ gives
\[
 \operatorname{Ext}^1_X(F,L)=\operatorname{End}(L)=\CC,\qquad
 \operatorname{Ext}^2_X(F,L)=0.
\]
The generator in degree one is the extension above.

We consider a small extension of local Artin $\CC$-algebras $A'\twoheadrightarrow A$ with kernel $J$ killed by the maximal ideal. Given a flat lift $F_{A'}$ of the quotient and a lifted sequence over $A$, the obstruction to lifting the extension class with left term $L_{A'}$ lies in $\operatorname{Ext}^2_X(F,L)\otimes J$. This follows by applying derived $\operatorname{Hom}(F_{A'},-)$ to the reduction sequence of $L_{A'}$ and using flat base change to the closed fibre for the kernel. The obstruction vanishes. The differences of lifts are in the image of $\operatorname{Ext}^1_X(F,L)\otimes J$. Multiplication of $L_{A'}$ by $1+\lambda$, $\lambda\in J$, changes the lift by the corresponding multiple of the generator. Thus the lifted sequence is unique up to this scalar, with no further ambiguity fixing the end terms since $\operatorname{Hom}(F,L)=0$.

The middle term $I_{A'}$ is flat over $A'$ as an extension of flat modules. It is a rank-one ideal in the required sense. The flat deformation of the ideal on the relative threefold has a local finite free resolution, obtained by lifting a resolution on the closed fibre. Its determinant is therefore defined and is trivial up to choice of trivialization, since $\det\I_Z=\oo_X$ and $H^1(\oo_X)=0$. Off the finite support, flatness and Nakayama's lemma identify $I_{A'}$ with a line bundle, hence with its determinant. This gives a map $I_{A'}\to\oo_{X_{A'}}$ by extension across the finite set. Indeed the structure sheaf has depth three there, also over an Artin base by a filtration with closed-fibre quotients. The map on the closed fibre is the ideal inclusion. The local criterion for flatness now gives injectivity and an $A'$-flat cokernel, a family of length $j$. Changing the determinant trivialization multiplies the map by a unit and leaves the ideal unchanged.

The lifted section $L_{A'}\to I_{A'}$ cuts out a flat Cartier divisor containing this family, since it cuts out a divisor on the closed fibre. Conversely a lifted incidence gives a flat quotient by the same criterion. These operations are inverse and commute with base change. Induction along small extensions gives the claimed equivalence, with the common scalar removed by stability. The incidence morphism is consequently formally \'{e}tale at the point and hence \'{e}tale there, since it is locally of finite presentation. The scalar rigidification can equally be made on an \'{e}tale chart of the stable moduli space.

Surjectivity of evaluation persists on an open neighbourhood of $Z$ in the Hilbert scheme. Its kernel is a vector bundle of rank $m_r-j$ by base change. The incidence is the associated projective bundle of relative dimension $m_r-j-1$. The \'{e}tale comparison and smooth pullback for the Behrend function \cite{Behrend} give the stated sign.
\end{proof}

\begin{theorem}\label{thm:neutral}
For $X\in\mathcal U_{10}$, for every $r\ge3$ and every integer $0\le j<r-2$, the neutral index is integral and equals
\begin{equation}
 \Omega_{r,0}[j]=\Om_{r,0}[j]=s_r(m_r-j)[t^j]\prod_{\ell\ge1}(1-t^\ell)^{288\ell},
 \qquad s_r=(-1)^{m_r-1}.
 \label{eq:allneutral}
\end{equation}
For $r\ge6$ the only additional CM hulls through $j=r-1$ are obtained from two pencil curves with relative colength zero or one.
\end{theorem}

\begin{proof}
Appendix~\ref{app:profiles}, in particular Sects.~\ref{app:triple} and \ref{app:next}, gives the hull calculation through six branes. We explain the large-rank argument here. Appendix~\ref{app:static} proves the numerical estimate, including the few cases where integer rounding affects the conclusion.

At $r\ge10$ the estimate forces a full-degree map from a rank-one ideal. It bounds the curve degrees in the two inclusions
\begin{equation}
  \I_{C/P}\subset F^{**}\subset D_U,\qquad
  D_U=\shHom_{\oo_P}(\I_{U/P},\oo_P).
  \label{eq:summaryideals}
\end{equation}
Here $P$ is the determinant support and the double dual is the CM hull. The two degrees are equal, say $x\le4$. We set $\epsilon_C=1+x(x+1)/2-g(C)$, with zero deficit for the empty curve, and similarly for $U$. The colength of $F^{**}/\I_{C/P}$ in $\omega_U(-r)$ is $\ell$. By \eqref{eq:twoidealenergy},
\[
 j=x(r-1-x)+\epsilon_C+\epsilon_U+\ell+\operatorname{length}(F^{**}/F).
\]
Proposition~\ref{prop:genusall} makes all four terms after the first nonnegative. For $2\le x\le4$ the first term already exceeds $r-1$. At $x=1$ it is $r-2$, and each curve must have genus two. The two curves are therefore complete intersections of linear equations. For $7\le r\le9$ the end-section argument in Appendix~\ref{app:transitionrank} gives the same alternatives, with the two inclusions possibly first obtained on the normalized dual. Duality interchanges the pencils. Below $r-2$ we have $x=0$ and the hull is $\oo_P$.

The sheaves $\I_{Z/P}$ in the strict range are stable by the strict slope gap for $\oo_P$ and finite colength. Lemma~\ref{lem:separate} gives independent evaluation for every $Z$ of length $j$, hence $H^1(\I_Z(r))=0$. Kodaira vanishing gives $H^2(\I_Z(r))=0$. Lemma~\ref{lem:incidence} applies everywhere. Each isomorphism class determines the incidence uniquely by the extension in its proof. The fibre has Euler number $m_r-j$ and contributes the smooth sign $(-1)^{m_r-j-1}$. The weighted Hilbert-scheme identity \cite{BF} gives the integrated point count $(-1)^j p_j$. Thus the product of signs is $s_r$, without requiring the Hilbert scheme to be smooth. Finally $j<r-2\le r^3/32$ for $r\ge4$ and $j=0$ at $r=3$, so \eqref{eq:threshold} excludes all nontrivial covers. This proves \eqref{eq:allneutral}.
\end{proof}

\begin{lemma}\label{lem:separate}
With $n=r-2$, evaluation in degree $r$ on schemes of length less than $n$ is onto. At length $n$ the only failures are \eqref{eq:Z}. For $r\ge6$ the failures at length $n+1$ consist of schemes containing a scheme \eqref{eq:Z} and additional subschemes of a single pencil curve. Each failure has defect one.
\end{lemma}
\begin{proof}
The short cases are proved in Lemma~\ref{lem:short} and Sects.~\ref{app:triple} and \ref{app:next}. For $r\ge7$ we take a minimal failing subscheme $Z$, of length $N\le n+1$. A non-zero functional annihilating the evaluations makes the multiplication pairing on its finite algebra perfect. Otherwise its radical gives a proper failing subscheme. Multiplication by a linear form $L$ non-zero on $Z$ gives a non-zero functional on the residual scheme $Z:L$ in degree $r-1$. If $L$ cuts length $k>0$, induction gives
\[
 N-k\ge n-1,\qquad k\le2 .
\]
When $k=2$ equality holds and the residual is a special complete intersection of length $n-1\ge4$. Each of its two linear forms must vanish on the whole of $Z$, since a proper cut of that length has just been excluded.

If the span of the three linear values on $Z$ has dimension three, a hyperplane through any length-two subscheme gives such a cut. If the dimension is two and all nonempty proper cuts are singletons, the argument for \eqref{eq:loss} gives independent evaluation already in degree $N-1$. In fact $p_*$ cannot coexist with an ordinary point in this case, and the two linear sections away from $p_*$ embed the finite scheme in a line. At $p_*$ alone any tangent direction kills a non-zero combination. Thus a minimal failure lies on a pencil curve $C$.

Restriction to $C$ is onto. Duality identifies the space of relations with $\hm_C(\I_{Z/C}(n),\oo_C)$. A non-zero map is injective and its image has colength $N-n$. At equality it gives \eqref{eq:Z}. At length $n+1$ it gives $\I_{p/C}$ and $h^0(\I_{p/C}^*)=1$. The last identity uses the absence of a base point of $\omega_C$ and holds also at singular points.

A nonminimal failure contains a length-$n$ special scheme $\xi$. It cannot contain two. Different pencils meet only at $p_*$, and on one curve two independent sections through a scheme of length $n-1$ would give two sections of a torsion-free rank-one sheaf of degree one. To see directly that the defect is one, we consider the space of annihilating functionals. Every degenerate functional factors through the unique $\xi$, hence lies on a single line. A perfect functional would force the preceding residual argument and hence $Z\subset C$, where duality already gives dimension one. This proves the assertion.
\end{proof}

\subsection{The two neutral corrections}

\begin{proposition}\label{prop:twolevels}
For $X\in\mathcal U_{10}$ and $r\ge5$ we set $n=r-2$, $h=n-1$ and
\[
 V=4m_n-4m_{n-1}+m_{n-2}=m_r-2r+2 .
\]
\par\noindent\textup{\textbf{(a) Geometry.}} At $j=n$ the excess point incidence and the new CM family have ordinary Euler contributions $3h$ and $9V-3h$. At $j=n+1$ and $r\ge6$ the exhaustive list is as follows.
\begin{enumerate}[label=\textup{(\roman*)}]
 \item The point incidence has the nested and the additional single-curve defects of Lemma~\ref{lem:separate}.
 \item A hull from the preceding CM family can have one marked point quotient.
 \item A new CM sheaf has two pencil curves $C,U$ and colength one in \eqref{eq:summaryideals}. They either agree or meet at $p_*$.
\end{enumerate}
The sum of the ordinary excess Euler numbers at $j=n+1$ is $3(5e_X+4)(V-1)$. This statement counts configurations before assigning local weights.

\noindent\textup{\textbf{(b) First signed correction.}} For every $r\ge5$,
\begin{equation}
 \Om_{r,0}[r-2]=s_r\big[(m_r-r+2)p_{r-2}+9V\big].
 \label{eq:cs1}
\end{equation}
\noindent\textup{\textbf{(c) Second signed correction.}}
For $r\ge10$, and also for $6\le r\le9$ under \tagg{L} and \tagg{T},
\begin{equation}
 \Om_{r,0}[r-1]=s_r\big[(m_r-r+1)p_{r-1}+3(5e_X+4)(V-1)\big].
 \label{eq:cs2}
\end{equation}
Theorem~\ref{thm:product} independently fixes the first total from $r=9$ and the second from $r=10$. The assignment of weights to individual families at the second level still uses Sect.~\ref{sec:local}.
\end{proposition}

\begin{proof}
The cost in Theorem~\ref{thm:neutral} allows at most one unit after introducing the two pencils. We first take $\ell=0$. The quotient of $D_U$ by $F^{**}$ is $\oo_C$. Its map from $\oo_P$ is restriction, and the second generator of $D_U$ maps to a section of $\oo_C(n)$. We lift this section to $X$ and subtract it from the generator. The coefficients in the two relations of $D_U$ now vanish on $C$. Resolving its ideal by its two linear generators and their Koszul relation gives exactly \eqref{eq:two}. Conversely that presentation gives the indicated inclusion and quotient. The two ordered pencils are intrinsic, recovered from sections in twist one of the sheaf and its normalized dual. The degree-$n$ entries are taken in the full coordinate ring of $X$, including the terms in $z$ when $n\ge5$. Column and row additions and the diagonal determinant kernel give $9V-3h$ as in Section~\ref{sec:neutral}. The excess of the point count is $e(\mathcal B)=3h$.

\emph{The signed point contribution.} We count the excess without assuming a pointwise potential. This argument also applies at $r=3,4$. At fixed $\xi$ of length $n=r-2$ take $A=\oo_X(-r)[1]$ and $B=\I_\xi$ in the heart tilted at slope $-r$ (equality on the shifted side). Both have only scalar endomorphisms and both cross Hom groups vanish, since $H^2(\I_\xi(r))=0$. In the two binding orders the extension spaces are $H^0(\I_\xi(r))$ and $H^1(\I_\xi(r))^*$, of dimension difference $k=m_r-n$. Every non-split extension also has only scalar endomorphisms, since an endomorphism preserves the filtration and the two scalars must agree. Write $J_{AB}$ for the Euler integral over $\PP\ext^1(A,B)$ of the full local weight after removing the scalar. The extension identities \cite[Lemma~2.6 and Thm.~2.7]{TodaHall} give
\[
 J_{AB}=(-1)^{k-1} k\,\nu_{\Hilb^n X}(\xi)+J_{BA}.
\]
Indeed $\chi(A,B)=-k$. Removing the scalar automorphism reverses each weight by smooth pullback \cite[Thm.~4.3]{JS}, once on the left of the difference identity and twice in the product. The shifted line bundle is rigid and the ideal has the Hilbert-scheme germ by the determinant argument of Lemma~\ref{lem:incidence}. Forward extensions give $\I_{\xi/P}$. A subsheaf of degree $a<r$ lies on a subdivisor $D$ in $\oo_D(a-r)\subset\oo_P$ and has slope at most $a/2-r<-r/2$. A proper subsheaf of full degree lowers the reduced Hilbert polynomial. Thus these sheaves are stable. Sheaves form an open substack of the complex moduli, so this uses their intrinsic weight even at a jump. The hull $\oo_P$ and the quotient recover $\xi$ uniquely since $H^0(\oo_P)=\CC$.

By Lemma~\ref{lem:separate} the reverse space is non-zero only at \eqref{eq:Z}, where its projectivization is a single point. Since sections of $\oo_C(n)$ lift to $X$, the three equations form a regular sequence. The reverse complex $K=[S\to T]$ consists of the two middle terms in the Koszul resolution
\[
 0\to\oo_X(-r)\to S=\oo(-2)\oplus\oo(1-r)^2
 \to T=\oo(-1)^2\oplus\oo(2-r)\to\I_\xi\to0 .
\]
The class is non-zero already locally, where it generates $\shExt^2(\I_\xi,\oo_X(-r))$ on the complete intersection. The determinant of the middle map vanishes identically, but $\operatorname{End}(K)=\CC$. All first-order deformations come from changing this map, since $H^1,H^2$ vanish for each line bundle in its endomorphism complex. A linear complement to infinitesimal changes of basis integrates every tangent direction, since any matrix is a differential of a two-term complex. This smooth family induces a tangent isomorphism, so the germ after removing scalars is smooth. With $[S,T]=\dim\hm(S,T)$ its dimension is
\[
 [S,T]-[S,S]-[T,T]+[T,S]+1
 =\begin{cases}10&r=3,\\21&r=4,\\V+3&r\ge5.\end{cases}
\]
Here $[T,S]$ counts homotopies, which inject since $\ext^{-1}(K,K)=0$. For $n\ge2$ the two endomorphism dimensions are each $5+2m_{n-1}$, while $[S,T]=12+4m_n+\delta_{n,2}$ and $[T,S]=m_{n-2}$. The parity gives $J_{BA}=s_r$. Integration over $\xi$ adds $s_3$ at $r=3$, $6s_4$ at $r=4$ and $3h s_r$ for $r\ge5$ to the regular term \cite[Thm.~4.11]{BF}. For $r\ge5$ the CM matrices in \eqref{eq:two} are likewise smooth of dimension $V+3$ by the same deformation calculation. Their contribution $s_r(9V-3h)$ gives \eqref{eq:cs1}. The extra channels at $r=3,4$ are those in \eqref{eq:neutralcollision}.

We next consider $j=n+1$ and $n\ge4$. The sheaf $\oo_C(n)$ is generated everywhere. The Euler number of the universal special divisor is $(h-1)(e_X+2)$. A point added to $\xi$ gives one choice away from it and $\PP^2$ on it by the three generators. A nonnested defect on $C$ is an embedding $\I_{p/C}\to\oo_C(n)$ modulo scale outside the hyperplane of regular sections. Thus the respective excesses are
\[
 3h e_X+2(h-1)(e_X+2),\qquad e_X+2 .
\]
They count actual schemes once by Lemma~\ref{lem:separate}. The point quotient of \eqref{eq:two} gives
\[
 (e_X-1)R(1)+R(3),\qquad
 R(L)=(V-1)(9+6L)-L^2-3h-(2h-2)L.
\]
Indeed the two indicators for a pencil passing through a fixed point give the four fibre counts in Lemma~\ref{lem:marked}. The diagonal kernel evaluates by $\oo_C(n)$ and $L$ is the Euler number of the pencils through the point. Both the free matrix entries and the diagonal kernel evaluate surjectively also at $p_*$.

The remaining case is $\ell=1$. The pure quotient $D_U/F$ is the unique non-split extension of $k_p$ by $\oo_C$, with $p\in C\cap U$. It is $\I_{p/C}^{*}$. For equal pencils there is a non-zero residue parameter with fibre $\CC^\times$ times an affine space. For different pencils one has $p=p_*$ and \eqref{eq:offdiag}. The free non-zero value $A_{r-1}(p_*)$ fixes the projective scale. The Euler contributions are therefore zero and six. This gives (iii) including the diagonal, whose vanishing in the weighted answer needs a hypothesis.

The sum of these excesses is $3(5e_X+4)(V-1)$. The sign on the regular part is the weighted Hilbert-scheme sign. At the additional strata we use the hypotheses of Section~\ref{sec:weights}, including the off-diagonal prediction $6s_r$. To see why this latter test is uniform, we take $D$ of degree $r-1$ non-zero at $p_*$ in \eqref{eq:qcomplex}. Modulo the linear coordinates the Hilbert series of $R_0$ is
\[
 \frac{(1-t^{10})(1-t^{r-1})}{(1-t^2)(1-t^5)}.
\]
Its socle degree is $r+2$, the pieces in degrees $2,r$ have dimension one and $y^2\ne0$. Thus \eqref{eq:cupmatrix} again leaves a free scalar $\beta$ on distinct pencils. The ordinary dimension is $V+4$, and on $\beta=0$ the model has ambient dimension $V+5$, of parity $m_r-1$. The complement integrates to zero. This proves \eqref{eq:cs2} under the stated local hypotheses. The exception at $r=5$ comes from cubic evaluation and the additional three-row presentation in Appendix~\ref{app:next}.
\end{proof}

\paragraph{Local contributions to the signed index}
We can compare the model weights with the intrinsic weights stratum by stratum. On each exceptional stratum $S$ we write $w_S$ for the weight used above, including the predicted weight as a function of $\beta$ on the two-pencil family. The difference between the true and model indices at each level is
\[
 \sum_S\int_S(\nu_{\cM}-w_S)\,de .
\]
At the first level the extension calculation fixes the integral, even if the pointwise model varies. At the second level the list (i)--(iii) restricts it to the failed evaluations, marked matrices and colength-one CM locus. On the diagonal $C=U$, fix the other parameters on a locally trivial piece and write $\phi(t)$ for the full weight at non-zero residue $t$. Constructibility gives a generic value $\phi_0$ and finitely many exceptions. Since $e(\CC^\times)=0$, the fibre integral equals $\sum_{t:\phi(t)\ne\phi_0}(\phi(t)-\phi_0)$. Hypothesis \tagg{T} sets the integral of these jumps over the remaining parameters to zero. Scaling the residue parametrizes the fibre and need not act on the moduli germ. In the strict range of Theorem~\ref{thm:neutral} the geometry fixes the intrinsic weight directly.

\subsection{Fixed charged residue and fixed excitation}

\begin{theorem}\label{thm:fixedflux}
For $X\in\mathcal U_{10}$, $d>0$ and $r\ge3d+11$ we set $N=r-d-2$ and choose the spectral-flow representative on $X_{10}$ with
\[
 q_1=\frac{r^2}{2}-d,\qquad \mu=-d .
\]
Every semistable sheaf with this charge and $E<E_0(r,d)+N$ is stable and has a unique presentation up to isomorphism
\begin{equation}
 C\subset P\in |rH|,\qquad
 F=\ker(D_C\twoheadrightarrow Q),\qquad
 E-E_0(r,d)=\epsilon_C+\operatorname{length}Q.
 \label{eq:chargedconstruction}
\end{equation}
Here $C$ is CM of degree $d$ and $\epsilon_C=1+d(d+1)/2-g(C)$. Conversely all such quotients in this range occur. Other lifts of the same residue are obtained by an integral line-bundle twist. At distance $N$ there are also CM sheaves with two curves of respective degrees $1,d+1$. In particular the interval of validity of the single-curve description is sharp for every $r$ in this range.
\end{theorem}
\begin{proof}
We apply Appendix~\ref{app:maptest} to the hull with $K=E_0+N$. With $z=d/r<1/3$ the useful inequality is
\begin{align}
 \sigma_*-(r/2-1+z)^2
 &=(r-3d-10)(1-z)+z-4z^2+12/r>0 .
 \label{eq:sharpmap}
\end{align}
Indeed $r-3d-10\ge1$ and $1-4z^2>0$. In particular $2\sigma_*>r^2/4$, so \eqref{eq:uvbound} gives $k=1$. Now $u=a+r/2-z$ and $v=s-t-u$. An integer $a\le-1$ makes $u$ too small, and $a\ge1$ makes $v$ too small. For $a=0$ we must have $s-t=r$, whence $s=r$, $t=0$. The first allowance in \eqref{eq:Dcost} gives
\[
 x\le \frac{3-d+z^2+3d(r-1)(r-d)/r^2+6N/r}{2}<d+5.
\]
For $1\le x\le d+4<N$ we have
\[
 x(r-d-1-x)-N=(x-1)(N-x)\ge0 .
\]
By \eqref{eq:twoidealenergy} all costs beyond this term are nonnegative. At strict inequality in the energy ceiling one therefore has $x=0$. The CM hull contains $\oo_P$ and equals $D_C$ by depth, since the remaining quotient has finite length.

The space of sections of $D_C$ is one-dimensional. Indeed a non-zero section of $\omega_C(-r)$ has image $\oo_{C'}$ for a CM subcurve $C'$ of degree $a>0$. By finite duality $\oo_{C'}(r)$ then injects into $\omega_{C'}$, forcing $ra\le2g(C')-2\le a(a+1)$, impossible here. We use $0\to\oo_P\to D_C\to\omega_C(-r)\to0$. Dualizing its unique section recovers $\I_{C/P}$. The determinant, hull and finite quotient are intrinsic. Conversely the strict slope gap of Section~\ref{sec:geometry} applies to any $D_C$ and its point modifications since $2d<r$. Additivity of $\chi$ proves the formula for $E$.

At the endpoint the only extra alternative is $x=1$ with both genus bounds saturated and both colengths zero. We write $C_1$ for the pencil and $U$ for the $(1,d+1)$ intersection. To realize it we use \eqref{eq:flagres} for $D_U$ with $a=d+1$, choosing both lower entries in $\I_{C_1}$ and the determinant non-zero. Such a choice exists by multiplication of linear forms. The second generator now gives a surjection $D_U\to\oo_{C_1}$ sending the first generator to zero. Its kernel is CM by depth. The kernel has no global section since the map is an isomorphism on $H^0$. It is stable, since any subsheaf of surface degree $k<r$ has slope at most
\[
 -r/2-(r-k)/2+(d+1)/k<-r/2+d/r
\]
by $k(r-k)\ge r-1>2(d+1)$. The kernel intersects $\oo_P$ in $\I_{C_1/P}$ and together with $\oo_P$ generates $D_U$. Equation~\eqref{eq:twoidealenergy} gives precisely $E_0+N$. Thus the extra case occurs, including when both curves pass through the base point.
\end{proof}

\begin{corollary}\label{cor:fixeddepth}
On the same $X$, at any fixed integer excitation $i\ge0$, it suffices to take $r\ge\max(3d+11,d+i+3)$. We write $\mathcal H_{d,a}$ for the CM locus of the curve Hilbert scheme of degree $d$ and deficit $a$. Over it we take the projective incidence of supports through the curve and the relative length-$(i-a)$ Quot scheme of the dual ideal. We denote the resulting space by $\mathcal Q_{a,i-a}(r)$ and its map to the moduli space of stable sheaves by $\pi$. The polar index is
\begin{equation}
 \Om_{r,-d}[\lfloor E_0\rfloor+i]
    =\sum_{a=0}^{i}\int_{\mathcal Q_{a,i-a}(r)}\pi^*\nu_{\cM}\,de .
 \label{eq:boundedcurves}
\end{equation}
At most $i+1$ pairs of curve polynomial and quotient length are needed, independently of $r$.
\end{corollary}
\begin{proof}
The energy is less than $rd/2+r<r^3/32$ in this range. This implies polarity and excludes every non-zero divisor correction by Section~\ref{sec:fractions}. We stratify the incidences for flatness and base change. Each geometric fibre of their disjoint union over a sheaf is one point by Theorem~\ref{thm:fixedflux}. The pushforward of the constant constructible function is therefore one. The projection formula gives \eqref{eq:boundedcurves} with the weight pulled back from the sheaf moduli. This uses uniqueness on geometric points and does not identify the two deformation functors. No universal sheaf on the coarse moduli space is required. For sufficiently large $r$ the support fibres are projective spaces of dimension $m_r-rd+g(C)-2$ by uniform Serre vanishing.
\end{proof}

\paragraph{The third excitation at rank fourteen}
At $r=14$, $d=1$ and $i=3$ the theorem applies with $N=11$ and $E_0=169/28$, so $j=9$. A degree-one CM curve is integral, and Sect.~\ref{sec:curveclose} restricts its genus to two or zero. The corresponding pairs $(a,i-a)$ are $(0,3)$ and $(2,1)$. Thus \eqref{eq:boundedcurves} reduces the index to two weighted integrals, one for a genus-two curve with three points and one for a rational curve with one point.

\paragraph{Evaluation when the incidences are singular}
For singular incidences the weight in \eqref{eq:boundedcurves} is pulled back from the full moduli space of sheaves. An intersection-theoretic expression makes the local multiplicities explicit. We use the projective moduli scheme $\cM$ of \cite{Simpson} for the polynomial
\[
 \chi(F(t))=\tfrac r2 t^2+(d-r^2/2)t+m_r-rd+d(d+1)/2-i.
\]
All semistables here are stable. In particular one keeps the full scheme structure on the geometric quotient of the stable framed locus. We embed $\cM$ in a smooth projective space and write $W_\alpha$ for the irreducible components of its normal cone, $b_\alpha$ for their generic lengths and $Z_\alpha$ for their reduced images. We set $n_\alpha=\dim Z_\alpha$. The tautological tangent bundle on the Nash blowup $\widetilde Z_\alpha$ is denoted by $\mathcal T_\alpha$. Then \eqref{eq:boundedcurves} equals
\begin{equation}
 \sum_\alpha (-1)^{n_\alpha} b_\alpha
 \int_{\widetilde Z_\alpha} c_{n_\alpha}(\mathcal T_\alpha).
 \label{eq:nash}
\end{equation}
Indeed the distinguished cycle sums the $Z_\alpha$ with these signed multiplicities. Its local Euler obstruction is $\nu_{\cM}$, and integration on a proper scheme gives the degree of the zero-dimensional Chern--Mather class \cite{Behrend}. The latter is the indicated Chern integral by the definition of the Nash blowup. In equations the cone is given by the associated graded algebra of the embedding ideal, and the blowup by closure of tangent spaces from the smooth locus of each $Z_\alpha$. The generic lengths $b_\alpha$ encode the local multiplicities. Corollary~\ref{cor:fixeddepth} bounds the number of curve and point types uniformly in $r$.

\paragraph{Closed evaluations at small excitation}
The sharper proof in Appendix~\ref{app:chargedhigh} gives a second uniform range. For every $r\ge7$ and $1\le d\le r/2$, including residues that grow with $r$, \eqref{eq:chargedconstruction} holds through $i=1+\boldsymbol 1_{d=1}$. The middle residue requires the additional stability check there. At $i=0$ the answer is \eqref{eq:lead}. For $i=1$ we set
\[
 U_d=\begin{cases}
 e_X+2&d=1,\\
 10(e_X-1)+18&d=3,\\
 (b_d-1)(2e_X+1)&d=2\ \text{or}\ d\ge4 .
 \end{cases}
\]
The point term is \eqref{eq:point} with $J=0$, since the two lower entries in \eqref{eq:flagres} have degrees at least four. The $d=5$ row in particular uses the value of $z$ at $p_*$. At $d=3$ we add
\begin{equation}
 (-1)^{V'+5}10 V',\qquad V'=3m_{r-2}-2m_{r-3}.
 \label{eq:threehigher}
\end{equation}
This is the dual of the coprime-minor presentation in \eqref{eq:rect}. The six-dimensional base of triples is smooth, and the supports form a projective bundle by the two linear syzygies. The section lifts since $H^1(D_C)=0$ by the resolution. The linear equations and syzygies lift with the curve, so these are the dimensions of the sheaf deformation spaces. Proposition~\ref{prop:genusall} excludes any other deficit-one curves.

At $d=3$ the ordinary fibre correction $J_{r,3}$ vanishes. The differential of the row equations detects a special locus in this case. At $p_*$ we consider the quotient row $(1,t)$ in \eqref{eq:flagres}. Its equations are $A_3+tB_{r-1}=L+tD_{r-3}=0$. At $t=0$ the two upper values vanish identically. A rank drop occurs when
\[
 d_{p_*} A_3=c\,d_{p_*}L,\qquad B_{r-1}(p_*)=c\,D_{r-3}(p_*)
\]
for a scalar $c$ in a local trivialization. We subtract the second column multiplied by a quadratic with value $c$ at $p_*$. The upper entry of the first column now lies in $\I_{p_*}^2$ and the lower in $\I_{p_*}$. After imposing $L+tD=0$, the remaining equation pairs two transverse positions and $t$ with three free coefficients. The argument of Lemma~\ref{lem:smoothing} applies with $J=\oo(4-r)$ and $T=J(-3)=\oo(1-r)$. The expected incidence dimension is $M+8$ and the neighbouring dimension is $V'+5=M+4$, since the third difference of $m_j$ is one. This is precisely the dimension change for three pairs in the corank-one model. Hypothesis \tagg{L} supplies the intrinsic sign on this locus.

At $d=1$ and $i=2$, equation \eqref{eq:chargedconstruction} gives either two point defects on a pencil hull or a degree-one genus-zero graph. The graph projects to a line by its degree and the other coordinates have weights two and five. For $r\ge7$ the last two entries in \eqref{eq:flagres} separate length two. This follows from duality on a pencil and from a linear cut away from a common pencil. The graph ideal is generated in degrees $1,2,5$. The two-point incidence and graph integrals of Section~\ref{sec:two} therefore give
\begin{equation}
 (-1)^{M+1}(M-2)(204867+230960).
 \label{eq:doublehigher}
\end{equation}
Hypothesis \tagg{A} enters the two-point count at coincident defects. For $r\ge9$ Theorem~\ref{thm:product} also applies at $E=(r+1)^2/(2r)<B_{r,1}$. Only $x=0$ contributes, giving \eqref{eq:doublehigher} with the degree-one input $\DT(1,1)=435827$, independently of \tagg{A}.

\newsub{The genus bound at all degrees}\label{sec:genusall}
The projection in \eqref{eq:curve} distinguishes the two sheets only up to degree four. The argument below uses a hyperplane of the decantic and supplies the genus bound in \eqref{eq:twoidealenergy}.

\begin{proposition}\label{prop:genusall}
For $X\in\mathcal U_{10}$ every CM curve $A$ of degree $a>0$ has
\[
 p(A)=g(A)-1\le a(a+1)/2.
\]
Equality holds precisely for intersections of degrees $1,a$. A deficit of one is possible only for $a=3$. For $a\ge5$ a deficit at most two forces a linear equation.
\end{proposition}
\begin{proof}
For a finite subscheme $Z$ of length $N$ we set $h_Z(i)=\rank[H^0(\oo_X(i))\to H^0(\oo_Z(i))]$, zero for $i<0$, and $L(Z)=\sum_{i\ge0}(N-h_Z(i))$. We first prove
\begin{equation}
 L(Z)\le N(N+3)/2.
 \label{eq:loss}
\end{equation}
If $Z$ lies on a pencil curve $C=H_1\cap H_2$, restriction to $C$ is onto in every degree. Its section dimensions are $1,1,2$ and $i-1$ for $i\ge3$. The ideal $\I_{Z/C}(i)$ has degree $i-N$. A torsion-free sheaf of rank one on this integral Gorenstein genus-two curve has no sections at negative degree and at most $1,1,2$ sections at degrees $0,1,2$. Indeed equality at zero forces triviality. A degree-one sheaf with a section embeds in $\I_{p/C}^*$ with the same degree, since the non-zero extension of $k_p$ by $\oo_C$ is unique. The latter has a single section by base-point-freeness of $\omega_C$. Duality gives the result in degree two and Riemann--Roch gives the higher degrees. Hence $h_Z(i)$ is bounded below by the difference of the section dimensions in degrees $i,i-N$ on $C$. Summing gives \eqref{eq:loss}. The bound is strict by at least two unless $Z\in|\oo_C(N)|$, since otherwise the inequalities at $N$ and $N+2$ are both strict.

If $Z$ is on no such curve, some linear form cuts out a scheme $Y$ of length $0<k<N$. Indeed, if the only support is $p_*$, any non-zero restriction of a linear form suffices. Otherwise we choose a form through an ordinary point that is non-zero on $Z$. The residual $Z'$ is defined by the ideal quotient by that form. Multiplication gives $h_Z(i)\ge h_Y(i)+h_{Z'}(i-1)$. Induction now gives
\[
 L(Z)\le L(Y)+L(Z')+N-k
 \le N(N+3)/2-(k-1)(N-k).
\]
For the application $Z$ lies on one hyperplane. If the span of linear values has dimension two and there is no cut of length between two and $N-1$, every linear combination cutting a nonempty scheme cuts length one. Away from $p_*$ the pencil maps this finite scheme isomorphically to its image on $\PP^1$. A collision or a killed tangent would give a longer cut. At $p_*$ the scheme must be simple, since one combination would vanish on a double point. If $p_*$ occurs together with an ordinary point, the form through the latter already gives a cut of length two. Thus for $N\ge3$ in the singleton case $h_Z(i)\ge\min(i+1,N)$, with loss at most $N(N-1)/2$. For $N=2$ the same conclusion applies away from $p_*$. We shall use the strict estimate for $N\ge4$.

A general linear form cuts $A$ in a finite scheme, since purity makes it a non-zero divisor. If $R$ is its homogeneous coordinate ring and $Z$ the section, the dimensions $a_i=\dim R_i-\dim R_{i-1}$ are at least $h_Z(i)$ by saturation. Summing to a large degree yields
\[
 p(A)=\sum_{i\ge0}(a-a_i)-a\le L(Z)-a .
\]
For $a\le4$ the maximum and its equality cases also follow from \eqref{eq:curve}. For $a\ge4$, if $Z$ is on no pencil, the preceding cut estimate loses at least $a-2$. Otherwise, if $A$ has no linear equation then $a_1=2$ and $h_Z(1)\le1$. This costs at least one further unit. On a hyperplane $S$ containing $A$, the CM sheaf $\I_{A/S}(a)$ is neutral of primitive surface degree with energy $a(a+1)/2-p(A)$. The primitive plane calculation in Appendix~\ref{app:profiles} gives only $\oo_S$ at energy at most one. This proves the equality statement also for curves with multiplicities.

It remains to exclude small deficits off a hyperplane. At deficit one for $a\ge4$, and at most two for $a\ge5$, the section $Z$ must lie on a pencil and achieve equality in \eqref{eq:loss}. The strict cut estimate is $a-2>2$ at $a\ge5$, while at $a=4$ we only test deficit one. We have $h_Z(0),h_Z(1),h_Z(2)=1,1,2$ in these ranges. Thus $\dim R_2\le6$ and a quadric contains $A$. If its ideal on that quadric is slope semistable, nonnegative energy for surface degree two gives
$p(A)\le a+a^2/4$. The loss is at least $a(a-2)/4$. Otherwise the destabilizing part has surface degree one. Write the quadric as $H_1+H_2$, allowing $H_1=H_2$. After ordering the sheets, the saturated part is generically the kernel of restriction to $H_2$. For a double hyperplane this is the ideal of the reduced sheet. Purity extends the kernel description globally. Thus the part is a residual ideal on $H_1$ twisted by $-1$, with residual curve of degree $u$. If $u=0$, the residual is empty by purity, so the equation of $H_2$ vanishes on $A$. Thus $u>0$, and destabilization gives $-3/2-u>-1-a/2$. Additivity on the two curves, dropping isolated points on the second, gives
\[
 p(A)\le u(u+1)/2+u+(a-u)(a-u+1)/2 .
\]
The loss is at least $u(a-u-1)\ge a-2$. Neither is possible. Section~\ref{sec:curveclose} treats the small degrees.
\end{proof}

\newsub{Short evaluations and local deformations}\label{sec:weights}

\begin{lemma}[The short evaluation tests]\label{lem:short}
For $4\le r\le6$ evaluation on $Z$ is onto for $|Z|<r-2$. At length $r-2$ a failure forces $Z$ onto a pencil curve and is precisely \eqref{eq:Z}. At length five in degree six a minimal failure lies on a pencil curve.
\end{lemma}
\begin{proof}
We normalize a general quadratic coordinate to one on $Z$, taking square roots in the local Artinian rings. In $A=H^0(\oo_Z)$ we write $T_{ij}=x_ix_j$ and $L_i=x_i z$. The entries of $T$ generate a subalgebra $U$. Then $T,L$ generate $A$ and $L_iL_j\in U$. For length two, failure of quartic evaluation means that the $T$ are constant, fixing a pencil away from $p_*$ or a tangent direction there. For length three in degree five, if the span of the $x_i$ has dimension at least two, failure forces this span to contain $z$ and be closed under $U$. Then $L_i\in U$ and $A=U$. The span also contains a unit, a contradiction. For length four in degree six, $1,T,T^2,T^3$ span $U$. Failure forces $\dim U=\dim(A/U)=2$ with the $L_i$ spanning a line modulo $U$. The module $A/U$ is free cyclic over $U$. We may choose coordinates with $L_0$ a generator and $L_1,L_2\in U$. Since $L_i L_0\in U$, $L_i=0$ for $i=1,2$. Then $T_{ij}L_0=T_{0j}L_i=0$ forces $T_{ij}=0$ for these $i$. Thus two linear equations vanish on $Z$.

For a minimal failure of length five the annihilating functional gives a perfect multiplication pairing, since its radical would give a shorter failure. The cubic image is isotropic, hence at most two-dimensional. If the linear values span two dimensions, they already span the cubics and are closed under $U$. Then $U$ is spanned by $1,T$ and all of $A=U+z\langle x_i\rangle$ evaluates in degree six, a contradiction. In all cases a failure lies on a pencil curve $C$. Restriction is onto there and $\omega_C=\oo_C(2)$. Duality gives a non-zero map $\I_{Z/C}(r-2)\to\oo_C$, impossible below length $r-2$ and an isomorphism at equality. Extending a shorter failure to the tested length proves the shorter assertions as well.
\end{proof}

\begin{lemma}[A common deformation of the two presentations]\label{lem:smoothing}
The subscheme $Z$ is cut out by a regular sequence $u=(u_1,u_2,u_3)^{\rm T}$ of degrees $a_i$, and we set $s=\sum_i a_i$. A point quotient on a summand $J$ with companion summand $K$ admits a deformation to a CM presentation if the selected relation from $T=J(-s)$ has entries $P=u^{\rm T}Ru$ in $J$ and $L=cu$ in $K$. The summand $K$ is absent in the neutral case.
\end{lemma}
\begin{proof}
We set $D=\bigoplus_i J(-a_i)$ and $V=\bigoplus_i J(-s+a_i)$. The alternating Koszul matrix $B(u)\colon V\to D$ satisfies $B(u)u=0$. We lift the remaining columns to $(p_i,L_i)^{\rm T}$ with source $T'$, so their original first entries were $u^{\rm T}p_i$. The conditions $P\in\I_Z^2$ and $L\in\I_Z$ admit the displayed expressions by the complete-intersection resolution and the vanishing of intermediate cohomology. For a scalar $\epsilon$ we have a complex
\begin{equation}
 T
 \xrightarrow{\ (u,-\epsilon,0)^{\rm T}\ }
 V\oplus T\oplus T'
 \xrightarrow{\ \left(\begin{smallmatrix}
 B(u)+\epsilon R & Ru & p_i\\
 \epsilon c & L & L_i
 \end{smallmatrix}\right)\ }
 D\oplus K .
 \label{eq:literal}
\end{equation}
At $\epsilon=0$ this resolves the kernel of the quotient. Exactness in negative degrees and flatness of the cokernel persist locally by the fibre criterion for a complex of vector bundles. For $\epsilon\ne0$ the two copies of $T$ cancel. The square presentation has full generic rank and its cokernel is CM.

The neutral case has $J=\oo$ and $a_i=1,1,r-2$. A lower-row point uses $J=\oo$ and $a_i=1,1,1$, selecting a cubic with vanishing linear part. For the upper row at $(6,3)$ we use $J=\oo(-2)$ and subtract a quadratic multiple of the other column. For a special pair we take $a_i=1,1,2$. A null covector of the differential selects the quartic and linear entries. These are precisely the changes of presentation used in Sect.~\ref{sec:local}.
\end{proof}

\begin{lemma}[Marking a matrix]\label{lem:marked}
In \eqref{eq:two} we assume that the middle entries and the diagonal determinant kernel evaluate freely at the marked point. If $L$ is the Euler number of pencil curves through that point and $h=h^0(\oo_C(r-2))$, the ordinary fibre contribution with a length-one quotient is
\[
 R(L)=(V-1)(9+6L)-L^2-3h-(2h-2)L .
\]
\end{lemma}
\begin{proof}
For fixed pencils the indicators $a,b'$ record whether the corresponding curves pass through the point. Before removing the determinant kernel the four answers are $V-1$, $2V-2$, $2V-2$, $3V-4$. In the first case the determinant imposes one equation. With one vanishing pair an extra quotient is available when two further entries vanish. With both pairs vanishing, a non-zero covector in the upper two rows gives a $\PP^1$ and imposes two conditions, and the bottom row contributes $V$. This gives $(V-1)(1+a+b')-ab'$.

On the diagonal the excluded kernel is a skew matrix times a section of $\oo_C(r-2)$. Away from $C$ it contributes $h$, and on $C$ it contributes $h+2(h-1)$. Integrating the two indicators over the ordered pair of pencils and subtracting these diagonal terms gives the formula.
\end{proof}

\begin{lemma}[The off-diagonal deformation pairing]\label{lem:pair}
We consider distinct pencil curves $C=(l,s)$ and $U=(l,t)$ in the colength-one case of Proposition~\ref{prop:twolevels}. Their common point is $p_*$. The support and the resolution of the corresponding sheaf are
\begin{align}
 P&=lA_{r-1}+st B_{r-2},\qquad A_{r-1}(p_*)\ne0,\label{eq:offdiag}\\
 \oo(-r-1)&\xrightarrow{\,q\,}\oo(-2)\oplus\oo(-r)^3
 \xrightarrow{\,M\,}\oo(-1)^2\oplus\oo(1-r).
 \label{eq:qcomplex}
\end{align}
We write $q=(D,x_0,x_1,x_2)^{\rm T}$, $D(p_*)\ne0$, and the rows of $M$ as $q^{\rm T}C_i$ with $C_i$ alternating. For
$R_0=\CC[x_0,x_1,x_2,y,z]/(z^2-f_{10},D,x_0,x_1,x_2)$ the remaining symmetric pairing is, up to scale,
\begin{equation}
 B_{ij}=\operatorname{tr}_{R_0}\big(h_i h_j\, [C_i\wedge C_j]_{0123}\big)
 \label{eq:cupmatrix}
\end{equation}
with numerator degrees $2,2,r$. The trace extracts the socle coefficient.
\end{lemma}
\begin{proof}
A support containing both curves lies in $(l,s)\cap(l,t)=(l,st)$. The second generator in $D_U\to\I_{p_*/C}^*$ maps to a section with a pole at $p_*$, fixed modulo regular sections by division by $t|_C$. Its residue is non-zero precisely when $A_{r-1}(p_*)\ne0$. At $p_*$ one has $\I_{p_*/U}(2-r)=\oo_U(1-r)$. We resolve it and $\I_{C/P}$, lifting its generator by $H^1(\I_{C/P}(r-1))=0$. This gives \eqref{eq:qcomplex}. The entries of $q$ have no common zero. Its three linear entries must span all linear forms, as one positive-degree section cannot be nowhere zero on a whole curve. Exactness of the Koszul complex gives the alternating matrices.

Only cohomology rows zero and three occur in the endomorphism spectral sequence. Varying $M$ imposes the ideal of $q$ in degrees $r,r,2$, giving the cokernel at $(2,0)$. Its dual at $(-2,3)$ has representatives $h_i/(q_0q_1q_2q_3)$ in the four-open \v Cech complex. We write the differential as $\sum q_\nu d_\nu$. The $d_\nu$ anticommute. Each step in $d_4$ cancels one factor of the denominator and applies the graded commutator with $d_\nu$. Only two left and two right multiplications can survive. Antisymmetrizing their four indices gives \eqref{eq:cupmatrix}.
\end{proof}

\paragraph{The sign hypothesis at the next neutral grade}
In \eqref{eq:cupmatrix} the off-diagonal column records the two differences $a$ of the pencils and the lower-right entry vanishes. We denote the upper block by $B'$. The \tagg{T} prediction uses the incidence sign at failed evaluations and on the marked family, including their intersections. For the additional CM family it uses the local form
\[
 W_{\rm pair}=\lambda^{\rm T}B'\lambda+u\,a^{\rm T}\lambda
\]
after removing smooth variables and massive pairs. The diagonal in \tagg{T} is treated by the weighted integral in Sect.~8.2. At $r=5$ the ring has $y^2=0$, so $B'=0$. For distinct pencils a pair is removed and the remaining dimension is even. For $r\ge6$ the restriction of $B'$ to $a^\perp$ is the free coefficient $\beta$ of the remaining term $\beta v^2$. The open $\beta\ne0$ locus integrates to zero. At $\beta=0$ the local Milnor fibre has Euler number zero and the parity is that of $m_r-1$. This gives the predicted $6s_r$. The pairing determines the tangent-space jump, and \tagg{T} specifies the contribution of higher interactions to the index.

\newsec{Other Calabi--Yau hypersurfaces}\label{sec:other}
Section~9.1 reviews the geometric transitions and the current lattices of \cite[Sect.~9]{Count}. We use them to identify the flux sectors on $X_5,X_6,X_8$. For the counts we work on the smooth members where the relevant incidence equations cut out reduced finite sets. These are the lines and conics on $X_5$ and the degree-one graphs on $X_6,X_8$. We require the quintic conics to be smooth. These conditions define the open subsets $\mathcal U_5,\mathcal U_6,\mathcal U_8$ used also in Appendices~\ref{app:oct}--\ref{app:otherdata}. Tables~\ref{tab:quin}--\ref{tab:oct} and Appendix~\ref{app:otherdata} give the resulting coefficients.

\subsection{Review of geometric transitions and worldsheet currents}

The number of independent linear open-string fields is $m_1$. Both the sextic and the octic have four, yet their flux sectors differ. To see the distinction, we compare the covering maps, the intersection forms and the charges of the tensor modes.
\begin{center}\small
\begin{tabular}{@{}lrrrrrl@{}}
\toprule
$X$&$\kappa$&$c_2$&$e_X$&$m_1$&$\ell_1$&Ambient weights\\
\midrule
$X_{10}$&1&34&$-288$&3&24&$1,1,1,2,5$\\
$X_5$&5&50&$-200$&5&36&$1,1,1,1,1$\\
$X_6$&3&42&$-204$&4&30&$1,1,1,1,2$\\
$X_8$&2&44&$-296$&4&31&$1,1,1,1,4$\\
\bottomrule
\end{tabular}
\end{center}
Adjunction gives these data from $\prod_i(1+w_iH)/(1+\deg(X)H)$. The last three hyperplane systems have no base point. Their neutral one-point correction is thus just $(-1)^{m_r-1}(m_r-1)e_X$.

\paragraph{Changing the threefold}
An explicit transition relates $X_6$ and $X_8$. We suppress the leading cubic in the weight-two coordinate $u$ of the sextic and homogenize the remaining quadratic along a projective line. Its discriminant is a special octic,
\begin{equation}
 A_2u^2+B_4u+C_6=0\qquad\longrightarrow\qquad
 w^2=B_4^2-4A_2C_6 .
\end{equation}
The common zeros of the coefficients give $2\cdot4\cdot6=48$ whole line fibres above ordinary nodes. At infinity the exceptional quadric resolves the order-two hyperconifold on the sextic side \cite{Kapustka,Davies,Count}. The Euler check is $-204+4-2\cdot48=-296$. The finite map, the evaluation of sections, and the D2 residue lattice all change on smoothing the target.

There are related projections at the other ends of the family. For the quintic we use $Q_2=\varepsilon u$ and $L_1u^2+2B_3u-D_5=0$. Elimination at $\varepsilon\ne0$ gives degree five. At $\varepsilon=0$ the discriminant $B_3^2+L_1D_5$ gives a sextic double cover of the quadric with $30$ nodes. For the decantic we start with the degree-$(6,4)$ intersection and write $L_1z+A_2u+B_4=0$, $z^2=C_2u^2+D_4u+E_6$. The discriminant after eliminating $z$ is the degree-ten form
\[
 A_2^2 E_6-A_2B_4D_4+B_4^2C_2+L_1^2(D_4^2/4-C_2E_6).
\]
Here the projection contracts $64$ lines and four conics \cite{Count}. The quintic and the decantic thus enter through separate transitions.

\paragraph{The primitive strings}
For $n=m_1-1$, we reverse the sign on the primitive tensor lattice and write $U$ for the hyperbolic plane. With a choice of marking one can use
\begin{equation}
 \Gamma_X\simeq U^{2n}\oplus E_8^n\oplus G_X,\qquad
 \begin{array}{c|cc}
 X&G_X&\text{auxiliary charge lattice}\\ \hline
 X_{10}&E_8&0\\
 X_5&A_4&A_4\\
 X_6&E_6&A_2\\
 X_8&E_7&A_1
 \end{array}
 \label{eq:markedfamily}
\end{equation}
The finite congruence couples the last two columns. For example, on the quintic the pair of $A_4$ cosets is labelled by $(2\mu,\mu)$ up to charge conjugation. The two fundamental discriminant weights $3/5$ and $2/5$ add to one. Likewise the pairs of weights on the sextic and octic are $(2/3,1/3)$ and $(3/4,1/4)$. Gluing completes the pair to an $E_8$ lattice. The number of paired real directions is fixed by \eqref{eq:localsplit}. A marking specifies integral momenta. It gives an enhanced chiral algebra only at periods where the corresponding right momenta vanish.

This comparison has a geometric limit \cite{Count,Wrapped}. On an elliptic surface over a rational base curve of self-intersection $n-1$, the fibre and section split off a unimodular plane. The remaining reversed lattice is $U^{2n}\oplus E_8^{n+1}$. On specializing to $n$ fibres of type $\mathrm{II}^*$ and four of type $\mathrm{IV}$, the roots visible before extension are $E_8^n\oplus A_2^4$. On the ternary discriminant group the plane generated by $(1,1,1,0)$ and $(0,1,-1,1)$ is isotropic. Its nine classes extend $A_2^4$ to $E_8$. Separating this extension from the complementary periods changes both lattices through a common sublattice of index nine. Passage to the original surfaces involves contractions. The negative self-intersections on the decantic, quintic, sextic and octic paths are respectively $[4]$, $[8,2,2,2,2]$, $[6,2,2]$ and two disjoint $[4]$ curves. The index of the compact trace can change in this step.

The permutation action offers a second comparison. We fix an origin $o$ on an elliptic curve $E$. The sum-zero quotient of five points by $S_5$ is $|5o|=\PP^4$. Fixing one point at $o$ leaves four ordered points of sum zero. Their three pair sums with the first point give an isogeny to $E^3$ with kernel the four diagonal elements of $E[2]$. Even permutations act by even sign changes and cyclic permutations. Adjoining the simultaneous inversion gives $(\PP^1)^3/C_3$, a double cover of $\operatorname{Sym}^3\PP^1=\PP^3$. Removing the cyclic gauging, retaining two coordinates and gauging their exchange instead gives $\operatorname{Sym}^2\PP^1=\PP^2$. These are operations on the divisor coordinates. The sextic and octic models also admit a common compact parent with two different order-four gaugings. Their interface is $\mathcal I_8\mathcal I_6^\dagger$, with $\mathcal I_i^\dagger\mathcal I_i=\sum_{g\in H_i}U_g$ on the parent. It transports the invariant subspace with the chosen marked current. The quintic construction additionally uses a signed Wilson insertion \cite{Count}. The different values of $c_R$ distinguish these transitions from exactly marginal deformations.

\paragraph{The charge measured by the current}
We use $A=A_{\kappa-1}$, with the trivial interpretation for $\kappa=1$. At a compact point $\mathcal V_\mu$ denotes the level-one module of the marked current and $\mathcal K_\mu$ its multiplicity space. In a sector twisted by $g$ the projection is the average of the lifted commuting elements. The resulting decomposition and the trace, with a possible line insertion $\mathcal W$, have the form
\begin{align}
 \mathcal H_{\rm orb}&=\bigoplus_{[g]}
  \left(\frac{1}{|C(g)|}\sum_{h\in C(g)}
      \epsilon(g,h)\widehat h\right)\mathcal H_g
  =\bigoplus_\mu\mathcal V_\mu\otimes\mathcal K_\mu, \nonumber\\
 J[\mathcal W](\tau,z)
 &=\sum_\mu \frac{\Theta_{A,\mu}(\tau,z)}{\eta^{\kappa-1}}\,
 \operatorname{Str}_{\mathcal K_\mu,{\rm R\,ground}}
   \left(\mathcal W\,q^{L_0-(c_L(1)-3)/24}\right).
 \label{eq:families}
\end{align}
Only right-moving Ramond ground states contribute to the trace. In the compact representatives of \cite{Count} the second factor is $\eta^3h_{1,\mu}$. A shift $v$ acts by $e^{2\pi i(v,p)}$ on a momentum $p$ and replaces the twisted momenta by $p+v$. It can change the multiplicity spaces even when it fixes every root of $A$.

For example, the common sextic and octic parent has three torus factors and a chiral lattice of rank 32. One first gauges even sign changes and the cyclic permutation. Two further involutions act geometrically by simultaneous inversion and half-translation. Composing each with a pure current shift changes their lifts. Keeping the two simple roots of $A_2$ in one quotient and only the first root in the other gives three successive pairs $(c_L,c_R)$. They describe the compact parent, the multiplicity trace and the result with the universal sector restored.
\[
 X_6:\ (44,18)\longrightarrow(42,18)\longrightarrow(45,24),\qquad
 X_8:\ (44,18)\longrightarrow(43,18)\longrightarrow(46,24).
\]
The shift and the restriction of the current are both necessary. On the quintic the operator $\mathcal W_5$ realizes a signed sum of one vacuum trace and four differences of projected traces. These identities describe the physical content of the branching spaces. Primitive polar data guided the choice of embeddings \cite{Count}. The higher-rank counts follow independently from the large-volume geometry.

There is a direct geometric interpretation of the first charged cost. If $C$ lies on a smooth $P\in|rH|$, the component of its flux orthogonal to the diagonal has energy
\begin{equation}
 -\frac12\left(C-\frac d{\kappa r}h_r\right)^2
    =\frac{rd}2+\frac{d^2}{2\kappa r}+1-g(C).
 \label{eq:costgeom}
\end{equation}
This follows from adjunction and $C\cdot h_r=d$. For a line on a primitive surface the three energies on $X_5,X_6,X_8$ are $1+3/5$, $1+2/3$ and $1+3/4$. The fractional parts agree with the three nontrivial flux weights of \eqref{eq:markedfamily}. The integral part is controlled by the self-intersection of the curve. A point quotient raises the energy by one without changing the residue. The dual ideal extends this computation to singular supports, including non-Cartier curves.

\paragraph{A common counting prescription}
The cases $k=\kappa=5,3$ obey
\begin{equation}
 \begin{aligned}
 E_k(r,d)&=\frac{(r-1)d(kr-d)}{2kr}+\eta_k(d),\\
 \eta_5(0,\pm1,\pm2)&=(0,8/5,12/5),\qquad
 \eta_3(0,\pm1)=(0,5/3),
 \end{aligned}
 \label{eq:ek}
\end{equation}
where the arguments of $\eta_k$ are residues modulo $k$. The analogous octic expression is given in \eqref{eq:first8}. Here these functions specify the first supported level in the computed windows through six branes. The primitive quintic at $d=2$ reaches its first state just outside the polar interval. The two-brane middle residue requires the rational square convention of Section~\ref{sec:fractions}.

For maximal curves of degree $d$ and genus $g$, we denote the base of curves by $\mathcal B_d$ and set $V=m_r-rd-1+g$. Whenever the section is unique the answer at the first state is
\begin{equation}
 (-1)^{\dim\mathcal B_d+V-1}e(\mathcal B_d)V .
 \label{eq:otherfirst}
\end{equation}
Appendix~\ref{app:others} proves the exclusion and flag statements for the quintic and sextic. The proof uses the extremal primitive modules on a hyperplane. This also explains why the shifts $\eta_k$ appear again at higher rank.

The degree-one number $N_1$ follows from the equations on the Grassmannian of lines. We denote its dual tautological bundle by $R$. On the quintic we integrate $c_6(\Sym^5R)$ on $\gr(2,5)$. For the covers, $(h,w)=(3,2),(2,4)$ give the covering degree and the weight. The graph coordinate admits a compactification in $\PP(\oo\oplus\Sym^wR)$. The monic equation excludes infinity, and the projective bundle formula gives
\[
 N_1=h^{hw+1}\int_{\gr(2,4)}
 \left[\frac{c(\Sym^{hw}R/h)}{c(\Sym^wR)}\right]_4 .
\]
The slash in the numerator scales each Chern root by $1/h$. All these equations are generated by ambient coefficients, so a generic section is transverse. Each graph has Euler characteristic two. If its ideal is generated in degree $r$, the one-point incidence contributes
\[
 (-1)^{V-1}N_1(V-1)(e_X+2),\qquad V=m_r-r-1 .
\]
Away from the graph one equation removes one support parameter. On the graph the two independent normal coefficients give $2(V-1)$ instead of $V-1$. The row equations of a point quotient have surjective differential. The formula applies at $r\ge2$ for the quintic and sextic and $r\ge4$ for the octic in the tables. No degree-one CM curve can lose one genus there.

For the neutral prefixes the ordinary incidence \eqref{eq:neutralregular} applies, with two octic exceptions in Appendix~\ref{app:oct}. The lower-rank lists for the quintic and sextic at $j\le2$ and the point separation by $2H$ suffice at $r=2,3$. At $r=1$ the quintic also separates pairs. For $r\ge4$ the plane enumeration, the associated section test and the separation of small point configurations in Appendices~\ref{app:oct}--\ref{app:filtered} give the stated ranges. Appendix~\ref{app:otherdata} gives the coefficients at ranks five and six. The online series extend through rank ten in \mswdata{X5} for the quintic, \mswdata{X6} for the sextic and \mswdata{X8} for the octic.

\newsub{The quintic}\label{sec:five}
On $\mathcal U_5$ the line integral gives $N_1=2875$. For conics we first choose a plane with dual tautological bundle $B$ of rank three and then a quadratic equation on that plane. On $\PP(\Sym^2 B)\to\gr(3,5)$ the quotient
\begin{equation}
 \Sym^5 B\,/\,\big(\oo(-1)\otimes\Sym^3 B\big)
\end{equation}
has rank eleven, equal to the dimension of the base of plane conics. Its top Chern integral is $609250$. For an explicit evaluation we choose a triple $I$ from five generic diagonal weights. The multiset $W_j(I)$ consists of sums of $j$ weights of $I$, with repetitions allowed and order ignored. At a fixed quadratic weight $q$ in $\Sym^2B$ the contribution is
\begin{equation}
 \frac{\prod_{u\in W_5(I)}u}
 {\displaystyle
  \prod_{a\in I,\ b\notin I}(a-b)
  \prod_{\substack{v\in W_2(I)\\v\ne q}}(v-q)
  \prod_{w\in W_3(I)}(q+w)} .
\end{equation}
The first two products below the line give the tangent Euler classes of the Grassmannian and the projective fibre. The last removes the quintic equations divisible by the chosen quadratic. There are ten triples and six terms per triple. For instance the weights $(1,11,101,1009,10007)$ separate the six quadratics in each fibre, and summing the sixty fractions gives the stated integer. The restriction maps are onto even for singular conics. The singular conic locus has smaller dimension and is missed by a general equation. Both numbers are obtained from these incidence integrals.

For example at $r=3,d=7$ the extremal curve lies on a hyperplane through a conic. There is a projective line of such hyperplanes and a $\PP^3$ of inclusions of the normalized ideal. The supports have $V=20$. Equation~\eqref{eq:otherfirst} gives $-2\cdot4\cdot20\cdot609250=-97480000$. For this residue seven further degree lists survive the projection test. Appendix~\ref{app:quintickernel} uses the kernel of evaluation to exclude all seven and establish that the displayed number is the full coefficient.

The quintic conic costs $E=12/5$, above the primitive polar limit $55/24$. Its coefficient in the primitive trace is $[q^{13/120}]h_{1,-2}=-1218500$ \cite[Sect.~5.2]{AFKPS}. The same isolated conics occur at rank two. For a rigid conic the restriction $\rho$ in Sect.~\ref{sec:bridge} is onto $H^0(\PP^1,\oo(2r))$. The flux lifts all $2r+1$ of these modes. The surviving $m_r-1-(2r+1)$ modes give support spaces $\PP^1$ and $\PP^9$, respectively. Thus \eqref{eq:otherfirst} gives $\Om_{2,-2}[3]=(10/2)\Om_{1,-2}[2]=-6092500$ at $E=16/5$. Here a non-polar term of the primitive trace supplies a polar multiplicity at higher charge.

\paragraph{An independent check at rank two}
At rank two all $20$ positions in Table~\ref{tab:quin}, including eleven zeros, agree with \cite[Eq.~(5.5)]{CYC}. Of the $36$ polar positions, $32$ are supplied in \mswdata{X5} and all agree. The entry $-155/4$ at $d=5$ tests the rational normalization.

\paragraph{The sign of a moving support}
The dimension of the support fibre fixes the relative sign in \eqref{eq:otherfirst}. At genus loss $i$, let $I_d$ denote the intrinsic signed contribution of a new family of curves. On the open set where the support projection is smooth with fibre $\PP^{U-1}$, $U=V-i$, the fibre has Euler characteristic $U$ and smooth pullback multiplies the Behrend function by $(-1)^{U-1}$. The contribution is therefore
\[
 (-1)^{U-1}U I_d=(-1)^{V-1}U\,(-1)^i I_d .
\]
Extracting the common sign $(-1)^{V-1}$ thus leaves a factor $(-1)^i$ on this summand. The \href{\repositoryURL/blob/d15df1fb2bcd759a3557341caf3a2e09d1fba647/code/python/msw_modular/quintic_sign/README.md}{repository} treats the loci where the number of sections jumps.

\begin{table}[H]
\centering\small
\caption{Quintic $X_5$. All terms below $j_*$ vanish. At $r=1,d=2$ no polar grade is occupied. The dash in the $j_*$ column indicates that the two zeros are displayed at $j=0,1$.}\label{tab:quin}
\begin{tabular*}{.93\linewidth}{@{\extracolsep{\fill}}rrrrrrr@{}}
\toprule
$r$&$d$&$\delta_d$&$j_*$&$\Om[j_*]$&$\Om[j_*+1]$&$\Om[j_*+2]$\\
\midrule
1&0&$0$&0&$5$&$-800$&$58\,500$\\
&1&$3/5$&1&$8625$&&\\
&2&$2/5$&--&$0$&$0$&\\
\addlinespace[3pt]
2&0&$0$&0&$15$&$-2800$&$253\,500$\\
&1&$1/20$&2&$-34\,500$&$6\,261\,750$&\\
&2&$1/5$&3&$-6\,092\,500$&&\\
&3&$9/20$&3&$5\,483\,250$&&\\
&4&$4/5$&2&$77\,625$&&\\
&5&$1/4$&1&$(-155/4)^{\mathrm{S}}$&&\\
\addlinespace[3pt]
3&0&$0$&0&$35$&$-6800$&$643\,500$\\
&1&$8/15$&2&$89\,125$&$-17\,077\,500$&\\
&2&$2/15$&4&$-17\,059\,000$&&\\
&3&$4/5$&4&$-15\,840\,500$&&\\
&4&$8/15$&4&$215\,625$&&\\
&5&$1/3$&3&$250$&&\\
&6&$1/5$&5&$759\,000$&&\\
&7&$2/15$&6&$-97\,480\,000$&&\\
\addlinespace[3pt]
4&0&$0$&0&$-70$&$13\,800$&$-1\,326\,000$\\
&1&$1/40$&3&$186\,875$&$-36\,432\,000$&\\
&2&$1/10$&5&$37\,164\,250$&&\\
&3&$9/40$&6&$-35\,336\,500$&&\\
&4&$2/5$&6&$-483\,000$&&\\
&5&$5/8$&5&$550$&&\\
&6&$9/10$&7&$-1\,759\,500$&&\\
&7&$9/40$&9&$-233\,952\,000$&&\\
&8&$3/5$&9&$280\,255\,000$&&\\
&9&$1/40$&9&$2\,716\,875$&&\\
&10&$1/2$&7&$-2250$&&\\
\bottomrule
\end{tabular*}
\end{table}

\newsub{The sextic}\label{sec:six}
On $\mathcal U_6$ we allow a general cubic in the weight-two variable, including noncyclic covers. The three torus factors describe the auxiliary compact theory. The graph integral gives $N_1=7884$. The degree-two curve of maximal genus is the residual of one graph inside the inverse image of its projected line. It has genus one. At $r=2$ it has seven independent support equations before projection to $\PP^6$, giving $55188$. At $r=4,d=5$ the residual is instead taken inside an intersection of degrees one and two. The base contributes $2\cdot4$ to the Euler characteristic per graph. Projection of the $31$ independent coefficients to $\PP^{30}$ gives a total of $7884\cdot 8\cdot31=1955232$.

For the middle residue at $r=2$, the two linear rows span a square with four arrows. Its rational index is $-17$. Since the signed primitive vacuum is $-4$, the correction from the double constituent is $-1$ and the integral index is $-16$. The octic gives the same square count, although the ground energy and D2 residue differ. This is one case in which the number of linear fields fixes the gauge-quotient contribution independently of the intersection number.

\begin{table}[H]
\centering\small
\caption{Sextic $X_6$. The initial $j_*$ coefficients of each row vanish.}\label{tab:sex}
\begin{tabular*}{.93\linewidth}{@{\extracolsep{\fill}}rrrrrrr@{}}
\toprule
$r$&$d$&$\delta_d$&$j_*$&$\Om[j_*]$&$\Om[j_*+1]$&$\Om[j_*+2]$\\
\midrule
1&0&$0$&0&$-4$&$612$&\\
&1&$2/3$&1&$-15\,768$&&\\
\addlinespace[3pt]
2&0&$0$&0&$11$&$-2040$&$182\,682$\\
&1&$1/12$&2&$-63\,072$&$11\,147\,976$&\\
&2&$1/3$&2&$55\,188$&&\\
&3&$3/4$&0&$-17^{\mathrm{S}}$&&\\
\addlinespace[3pt]
3&0&$0$&0&$-24$&$4692$&$-446\,556$\\
&1&$5/9$&2&$-157\,680$&$30\,258\,792$&\\
&2&$2/9$&3&$-141\,912$&&\\
&3&$0$&2&$-108$&&\\
&4&$8/9$&3&$-709\,560$&&\\
\addlinespace[3pt]
4&0&$0$&0&$-46$&$9180$&$-893\,112$\\
&1&$1/24$&3&$323\,244$&$-63\,702\,720$&\\
&2&$1/6$&4&$-299\,592$&&\\
&3&$3/8$&3&$222$&&\\
&4&$2/3$&5&$-1\,561\,032$&&\\
&5&$1/24$&6&$1\,955\,232$&&\\
&6&$1/2$&4&$-868$&&\\
\bottomrule
\end{tabular*}
\end{table}

\newsub{The octic}\label{sec:octsix}
For a double cover the two-coordinate projection of Section~\ref{sec:bound} is particularly effective. Here $w=4$, $\kappa=2$ and the plane is ordinary. Projection of the curve to a line gives
\begin{align}
 g&\le g_*(d)=\max_{\lceil d/2\rceil\le n\le d}
 \left[1-d+\binom n2+\binom{d-n}{2}+4(d-n)\right],\label{eq:g8}\\
 E_2(r,d)&=\frac{(r-1)d(2r-d)}{4r}
       +\frac74\,\boldsymbol 1_{d\ {\rm odd}},\qquad 0\le d\le r\le6.
 \label{eq:first8}
\end{align}
The maximal genera at degrees one through six are $0,3,3,7,8,13$. The maximum requires the smallest $n$. For even degree $d=2a$ the curve is the inverse image of a plane curve of degree $a$. A genus loss of one is impossible since a double pullback loses genus in even steps and a larger $n$ loses at least three. At these first two levels the complete-intersection incidence of Section~\ref{sec:geometry} applies with flag Euler number $B$ and universal curve Euler number $U$ given by
\[
 (B,U)=
 \begin{cases}
 (\binom{4}{2},\binom{3}{2}e_X),&a=1,\\
 (4b_a,3(b_a-1)e_X),&a>1,\quad b_a=m_a-m_{a-1}.
 \end{cases}
\]
The sign exponent is the base dimension plus $V-1$, where the base dimension is four or $b_a+2$ respectively. The unsigned one-point integral is $(V-1)(B e_X+U)$. At the middle charge the constant-term test still selects the indicated orientation. The proper-section exclusions are given in Appendix~\ref{app:oct}, in particular Sect.~\ref{app:oct6}.

For $d=2a-1\ge3$ the projection is a plane curve of degree $a$. The residual of the original curve in its full inverse image is a degree-one graph. Conversely a plane through its projected line gives $\PP^1$ and the remaining degree-$(a-1)$ equation on the plane gives $\PP^{t-1}$, $t=\binom{a+1}{2}$. The projection to a line has shifts $0,\ldots,a-1$ and $4,\ldots,4+a-2$. Its generators give surjective restriction and allow the two equations to lift in deformations. Residuation in their complete intersection then recovers the graph in families. With $N_1=29504$ this contributes $(-1)^{t+V-1}2tVN_1$.

At rank two the five non-zero entries $-10,2664,-344564,206528,-17$ and the two zeros in Table~\ref{tab:oct} agree with \cite[Sect.~4.2]{AFKP}. In particular $-344564$ tests the total with the local weight \tagg{L}. The reference series has $14$ polar positions. All $13$ supplied in \mswdata{X8} agree.

\begin{table}[H]
\centering\small
\caption{Octic $X_8$. The initial $j_*$ coefficients of each row vanish. The two neutral second excitations use the pair calculation of Appendix~\ref{app:oct}.}\label{tab:oct}
\begin{tabular*}{.93\linewidth}{@{\extracolsep{\fill}}rrrrrrr@{}}
\toprule
$r$&$d$&$\delta_d$&$j_*$&$\Om[j_*]$&$\Om[j_*+1]$&$\Om[j_*+2]$\\
\midrule
1&0&$0$&0&$-4$&$888$&\\
&1&$3/4$&1&$-59\,008$&&\\
\addlinespace[3pt]
2&0&$0$&0&$-10$&$2664$&$-344\,564^{\mathrm{L}}$\\
&1&$1/8$&2&$206\,528$&&\\
&2&$1/2$&0&$-17^{\mathrm{S}}$&&\\
\addlinespace[3pt]
3&0&$0$&0&$-20$&$5624$&$(-6\,978\,316/9)^{\mathrm{L}}$\\
&1&$7/12$&2&$-472\,064$&&\\
&2&$1/3$&1&$-96$&&\\
&3&$1/4$&3&$-2\,301\,312$&&\\
\addlinespace[3pt]
4&0&$0$&0&$-36$&$10\,360$&$-1\,464\,312$\\
&1&$1/16$&3&$914\,624$&$-260\,225\,280$&\\
&2&$1/4$&2&$-180$&$77\,256$&\\
&3&$9/16$&4&$4\,602\,624$&&\\
&4&$0$&3&$-624$&$288\,600$&\\
\bottomrule
\end{tabular*}
\end{table}

\newsec{Conclusion and outlook}\label{sec:conclusion}

We have developed a direct counting prescription for polar MSW invariants on four compact Calabi--Yau hypersurfaces. On the decantic we establish uniform results at arbitrary D4 charge and obtain explicit evaluations in a growing range of excitations. The string identifies the energy of a flux sector and the cost of joining its constituents. The brane calculation determines which configurations occur there. On the decantic the common zero of the three linear modes shifts the index from $-576$ to $-575$. At rank three the extra point incidence cancels the subtraction of an orbit with unpaired bulk modes. The determinant exclusion gives a separate $+9$ in the rank-four matrix sector. Table~\ref{tab:known} tests this direct derivation against indices obtained by other means. In the reverse direction, the protected trace supplies high-genus GV invariants through \eqref{eq:ptgv}.

On the decantic the simplification at large magnetic charge comes from keeping the excitation fixed. For $r\ge3$ and $0\le j<r-2$, one counts $j$ point defects on a moving surface. For $r\ge4$ a family with two degree-one curves enters at $j=r-2$. At positive flux $d$, for $r\ge3d+11$, one curve of degree $d$ and point defects suffice for $0\le E-E_0<r-d-2$. A configuration with two curves of degrees $1$ and $d+1$ occurs at equality. These bounds extend the calculation to arbitrary magnetic charge at fixed depth.

We have checked the determinant correction through rank six for matrices built from three independent linear fields. The electronic tables contain $97\,602$ coefficients through rank~50 on $X_{10}$ and rank~10 on $X_5,X_6,X_8$, including the $1\,088$ printed positions. At ranks 3--50 on $X_{10}$, the neutral formula \eqref{eq:neutralpreview} reproduces all $1\,176$ coefficients in its strict range and \eqref{eq:lead} reproduces all $624$ charged ground state indices.
\Needspace{15\baselineskip}
\paragraph{Coverage and limitations}
At ranks two, three and four the printed decantic data supply $4$ of $7$, $4$ of $11$ and $10$ of $26$ polar positions. The separate \fixedlink{RESULTS.md}{fixed-geometry model} fills these sectors subject to incidence weights, duality at point defects and extra section counts. The agreement of the flux thresholds in Sect.~\ref{sec:m5} tests the relative lattice. Tracking BPS fluxes through changes of marking would give a microscopic explanation of this agreement.

At ranks 11--50 the product range $E<B_{r,d}$ of Sect.~\ref{sec:uniform} tests $13\,155$ non-zero decantic entries. With the archived PT inputs, $9\,687$ agree, including all $1\,758$ direct entries tested. The $3\,468$ differences concern conditional terms, $3\,368$ with the extra rank-two assumption. They first occur at $(r,d,j)=(16,3,24)$. We retain the original release for comparison and flag these predictions for revision. The \fixedlink{fixedgeo_curves.csv}{later curve data} agree with all $689$ PT inputs after sign conversion. At degrees $13$ and $17$ on the quintic, the factor $(-1)^i$ in Sect.~\ref{sec:five} changes one summand at $i=3$ in each of \supplink{data/X5/modular/support_sign_audit.csv}{nine coefficients}. The archived modular series retain the earlier convention. The primitive compact model was selected using known polar data. The determinant test covers the linear matrix sector.

\Needspace{9\baselineskip}
\paragraph{The full polar spectrum and exact modular forms}
At fixed rank, the modular anomaly equation expresses the non-holomorphic contribution in terms of lower charges \cite{AP,ABanomaly,ABmock}. Subtracting a particular solution leaves a weakly holomorphic vector-valued modular form. We can expand it in a basis with the allowed poles and match the polar coefficients already computed. The kernel of this linear system tells us which additional polar terms would distinguish the remaining solutions. Computing those terms geometrically would fix the exact series, which could then be tested against independent non-polar counts.

\paragraph{The interacting string}
A microscopic description of the boundary condition that couples a local patch to the moving surface could explain how the compact trace removes the fourth-order pole in \eqref{eq:zerocharacter}. A spin refinement would also require the vanishing cycles and spin shifts of the open-string configurations.

At higher charge the interacting M5 theory must distinguish normalizable bound states from the continuum of split strings. A concrete test would be an independent worldsheet determination of the neutral rank-three multiplicity $\Om_{3,0}[5]=248116927923$ in \cite[Eq.~(6.4)]{CYC}.

\paragraph{Extension to other hypersurfaces}
The transitions of Sect.~\ref{sec:other} suggest a test on further weighted hypersurfaces. The flux lattice fixes the charge sectors, while the defining equation controls where the open-string matrices lose rank. One can compare the two descriptions at the first excitation where distinct flux configurations compete. The known MSW indices of the determinantal Calabi--Yau threefold in \cite{DetCY} offer an independent test beyond hypersurfaces.

\paragraph{Data availability}
The \href{\repositoryURL}{project repository} contains rational and integral MSW indices, coverage tables and calculation flags in \mswdata{X5}, \mswdata{X6}, \mswdata{X8} and \mswdata{X10}. It also provides \href{\repositoryURL/tree/\mswsnapshot/data/GV\%26PT}{PT and GV data and worldsheet comparisons}, modular expressions, \href{\repositoryURL/tree/\mswsnapshot/code/python}{calculation scripts} and \href{\repositoryURL/tree/\mswsnapshot/code/lean}{partial Lean proofs}.
The comparisons use \snapshotlink{} for the main tables and \fixedlink{RESULTS.md}{\texttt{550b911}} for the later decantic calculation. The \leanlink{} lists the geometric hypotheses. The verification archive includes the finite lists and a row-by-row DT--PT comparison.

\Needspace{6\baselineskip}
\pdfbookmark[2]{Acknowledgements}{acknowledgements}
\paragraph{Acknowledgements}
The author thanks Kimyeong Lee, Ying-Hsuan Lin, Guglielmo Lockhart, Jan Manschot and Xin Wang for helpful discussions. The author also thanks Gongrui Cheng and Junkai Wang for technical support with Lean~4. The author is especially grateful to Ying-Hsuan Lin for first pointing out that the worldsheet construction of the MSW CFT and its decomposition into sectors could clarify the structure of the elliptic genus. The author also thanks Guglielmo Lockhart and Xin Wang for their hospitality in Bonn and at the University of Science and Technology of China (USTC), respectively.

AI tools assisted with symbolic checks, the mathematical proofs of Theorems~\ref{thm:neutral} and~\ref{thm:fixedflux}, supplementary proofs in the appendices, and editing and polishing the text. The author takes full responsibility for the scientific content of this manuscript.
\clearpage
\appendix

\setlength{\abovedisplayskip}{5pt plus 2pt minus 2pt}
\setlength{\belowdisplayskip}{5pt plus 2pt minus 2pt}
\setlength{\belowdisplayshortskip}{4pt plus 2pt minus 2pt}

\newsec{Finite-rank input to the fixed-depth theorem}\label{app:profiles}
This appendix supplies the low-rank exclusions in Theorem~\ref{thm:neutral} and the end tests used in Appendix~\ref{app:static}. The finite reductions here and in Appendices~\ref{app:static} and~\ref{app:oct} are computer-assisted. Each row of \file{profiles.csv} records the two projected slope lists, the energy bound and the remaining budget. Regenerating the lists with \file{slope_filter.py} gives $36,44,77$ neutral cases at ranks $4,5,6$. The shifts are negatives of slopes. The arguments below test which lists admit the coordinate actions.

\newsub{Plane and end tests}
For a bundle $T$ on the smooth stack $\PP(1,1,2)$ of Sect.~\ref{sec:proj} of rank $a$, slope $\alpha$ and order-two stabilizer trace $\rho$,
\begin{equation}
 \chi(T(j))=a\left[\frac{(\alpha+j+2)^2}{4}-\frac18\right]
    +\frac{(-1)^j\rho}{8}-\frac{\Delta(T)}{4a}.
 \label{eq:plane}
\end{equation}
One checks this on the generating line bundles using $1/[(1-t)^2(1-t^2)]$. For a torsion-free term the discriminant cannot increase on passing to the reflexive hull. For a semistable term of slope in $(-4,0)$ both end cohomologies vanish. A rank-two term at half-integral slope has trace zero, so twisting to $-1/2$ gives $\Delta/a\ge7/2$. For a rank-three term at $-2/3$, $\rho\ge-1$ gives $\Delta/a\ge10/3$. These penalties in both translated blocks exclude the fractional alternatives at $(3,1)$.

A saturated rank-one first plane term is a line bundle, as is the corresponding term of the dual filtration. Thus a leading zero gives a section, and a final shift $r+4$ gives a dual section. If a slope-zero rank-two term precedes a line of slope $-1$, the map induced by $x_2$ to the next twisted line is non-zero whenever invariance would violate the block bound. Its kernel is a degree-zero line and supplies a section. We use the same argument in the normalized dual or after twisting by one. For a first $W$ line $\oo_B(-4)$ followed by $\I_Z$ in the next block, penalty at most four gives orbifold length at most one. Then $H^1(\I_Z)=0$, also for a length-two invariant atlas point. Thus $\ext^1_B(\I_Z,\oo(-4))=0$ and the lift extends by reflexivity. These tests are made at the ends, where saturation or duality supplies the required line.

For a primitive unfluxed surface the two ranks are one with separation five at energy at most one, as in Sect.~\ref{sec:bound}. At $(2,1)$ the shift-zero pair at $E=1/4$ is the linear matrix. At $E=5/4$ the allowed cost $\Delta/a=2$ on the first block forces a section by \eqref{eq:plane}. A proper section is unstable and a full section would require a degree-one genus-one curve. At the middle residue in even rank, a proper section on $P_{r-1}$ ties in slope. The primitive quotient has $\chi$ at most $\chi(\oo_H(1-r/2))=3+r(r-2)/8$. This gives $E\ge E_0$ and excludes equality for $r>2$ by the constant term. At rank four the one-point kernel gives Sect.~\ref{sec:equal}. At rank six $34/5>40/6$ still excludes it. The opposite hyperplane has reduced constant at most six.

Applying the end tests and the translation test of Sect.~\ref{sec:proj} to the low-energy lists leaves, besides sections, the linear square at $(3,0)$, the blocks $1^2,2^2$ or $1^2,2,\ldots,(r-2)^2$ at neutral charge, the rectangular block $1^3,2,\ldots,r-2$ at $r-d=3$, and $1^4$ at $(4,2)$. At $(5,1)$ two steps above the ground one also has $1^2,2^2,3$. These are the presentations counted in Sects.~\ref{sec:quiver} and \ref{sec:higher}. The last neutral grade and the remaining six-brane lists need the following refinements.

\newsub{The rank-four endpoint}\label{app:triple}
At $E\le3$ there are 36 projected lists. The translated first blocks are
\[
 0,1,2,3\quad\big|\quad 1^2,2^2\quad\big|\quad
 1,(3/2)^2,2\quad\big|\quad 1,(5/3)^3\quad\big|\quad
 (4/3)^3,2\quad\big|\quad (3/2)^4 .
\]
Here bars separate alternatives. Applying \eqref{eq:plane} to both copies removes the last four. For the last case twisting to $-1/2$ with $\rho\ge-4$ already gives $\Delta/4\ge5$ in one block. The first list supplies a section. In the second the allowed penalty per translated block is two. Normalizing a rank-two term to slope zero gives either the trivial hull with a quotient of orbifold length $1/2$ or a bundle $T$ of $c_2=1$ in units of $H_B^2$. The first term is saturated. A singular second term cannot be repaired since the point $o$ has trivial quotient character and $\ext^1(\I_o(-2),\oo(-1))=\ext^2(k_o,\oo(1))=0$.

For $T$, integrality in \eqref{eq:plane} gives $\chi(T)=1$. A section has no divisorial zero and length $1/2$ at $o$. The locally free extension of $\I_o$ by $\oo$ has resolution
\[
 0\longrightarrow\oo(-2)\xrightarrow{(x_0,x_1,y)^{\rm T}}
 \oo(-1)^2\oplus\oo\longrightarrow T\longrightarrow0 .
\]
By duality we put $T(-1)$ first. Since $H^1(T(1))=0$ the plane bundle splits. Every map $T\to\oo$ kills its section and every map $T\to T(1)$ preserves that line up to twist. In a lift of the latter map a constant times $y$ in either linear row cannot be a linear multiple of $x_0,x_1$. This gives an invariant line of slope $-1$ in a block of slope $-3/2$, a contradiction.

For a triple annihilated by quartic evaluation, a line of annihilating functionals $t$ gives the pairing $t(ab)$ on its finite algebra. The span of $1,T,T^2$ in Lemma~\ref{lem:short} is $U$. If $\dim U=2$ it is isotropic. If $\dim U=1$ we have a square-zero tangent plane at $p_*$. In either case the pairing has rank two and its radical is a length-one ideal. Factoring it out gives exactly a special pair. Conversely the trace-free functional on a special pair pulls back to such a line, so the nested count includes the corank-two defects with their proper multiplicity. The pairs have Euler number six, and their universal family has Euler number $e_X+2$. Adding a point gives one choice away from the support and a $\PP^2$ on it. The excess is $6e_X+2(e_X+2)=-2300$.

For the marked quadratic matrix the selected row must consist of two independent quadrics through the point. The choices form $\gr(2,6)$. The other row has $13$ parameters before projection modulo overall scale. A common linear factor removes a locus of Euler number two with seven possible flags off $p_*$ and nine at $p_*$. Thus $I_{\rm quad}=15\cdot13e_X-2[7(e_X-1)+9]=-52132$. Lemma~\ref{lem:marked} with $V=17,h=2$ gives $I_{\rm mixed}=(e_X-1)R(1)+R(3)=-66348$. Both families have dimension $23$. At a triple the corank-one equation has three bilinear pairs. At the tangent plane the linears $x,y$ give a basis $1,x,y$ and $z=c+\alpha x+\beta y$. Reducing $xz,yz$ by the columns from $x^2,xy,y^2$ leaves $c$ times the identity, hence the residual equations are $Au+cv=0$ with $A$ of size $2\times3$. The predicted drop from $27$ to $23$ gives the \tagg{A} assumption in
\[
 \Om_{4,0}[3]=-\big[19p_3-2300-52132-66348\big]=71844108 .
\]

\newsub{The neutral end tests at five and six branes}\label{app:next}
At $E\le r-1$ the projection gives 44 and 77 lists. After removing failed translations and end sections, the distinct types are
\[
\begin{array}{cl}
5&1,2^3,3\quad|\quad1^2,2,3^2\quad|\quad1^2,2,3,4,5,6,7,8^2\\
6&1^2,2,3,4^2\quad|\quad1^2,2,3,4,5,5,6,7,8,9^2 .
\end{array}
\]
The long list at each rank can have one or two blocks. For the doubled initial shift, penalty at most two excludes $T(-1)$ by the preceding invariant-line test on the first two layers, also for the dual. Thus there are two sections of each of $F(1),G(1)$. Their pairing is a rank-one matrix of quadrics. Indeed the complementary-minor identity makes its determinant divisible by the determinant support of degree $r>4$. A non-zero section has degree at least $r-2$ by slope. Equality would exhaust the section space since the degree-two quotient has no section in twist one and the saturation gains no curve degree. The support thus has degree at least $r-1$. No pair of non-zero sections can pair to zero since the pairing kernel has degree at most one. The two polynomial factors must therefore be independent pairs of linear forms.

A linear relation in either pair would have image of degree at most one in the opposite kernel in twist two. At six branes slope excludes it. At five the only remaining possibility is $\oo_H(-2)$ of equal slope. Its degree-four quotient has $\chi=25$ and, after twisting by one, reaches the middle-residue maximum with at most one section, contradicting the original two. The relations therefore give maps from the two pencil ideals. An image on $P_s$ of degree $s<r$ would have slope at least $-s/2-1/s>-r/2$ for the possible $s\ge r-1$. If its curve lay outside $P$, depth would extend the ideal map to a section. Thus both lie on $P$, giving \eqref{eq:summaryideals}. The intersection with $\oo_P$ is $\I_{C/P}$, since any enlargement would again extend to a section. Euler characteristics give $F/\I_{C/P}=\I_{p/U}(2-r)$ in the colength-one case. Purity of $D_U/F$ makes it the unique non-split extension of $k_p$ by $\oo_C$, so $p\in C\cap U$. Lemma~\ref{lem:pair} and Sect.~\ref{sec:weights} give the corresponding local models and signs.

For the short list $1,2^3,3$ at five branes, cancellation leaves the additional presentation
\[
 \oo(-3)^2\oplus\oo(-4)\ \longrightarrow\
 \oo(-2)^2\oplus\oo(-1),\qquad
 \begin{pmatrix}T&b_2\\ a_2&c_3\end{pmatrix}.
\]
The linear $2\times2$ block $T$ must be balanced with non-zero determinant. A constant kernel or cokernel destabilizes. The column $b_2$ must remain non-zero in every size-one quotient. Quotients of degree at most two of no larger slope kill the generator of twist one and hence factor through that column test. The dual test excludes a degree-one constituent of larger slope. Equal-slope degrees one and two have Euler numbers at most $6$ and $12$, both below the $31/5$ reduced constant. The dimension is $(4m_1+4m_2+m_3)-2(5+2m_1)+1=32$. Smooth determinant conics have Euler number zero. For different lines the split and non-split counts are $3\cdot16N$ and $6(4N-4)$ with $N=8+m_3=21$ remaining row and cubic parameters. The subtraction comes from two column choices with two-dimensional determinant kernel. For a repeated line the split case has $\gr(2,4)$ of column choices and a one-dimensional kernel, increased by one on a projective line. The non-split case has a projective line of extensions and a space of columns of Euler number four. Altogether the four contributions give $1008+480+354+504=2346$.

For the point correction we write $n=r-2$. A degenerate annihilating pairing factors through the unique special length-$n$ subscheme by Lemma~\ref{lem:short}. The nested counts are $3(n-1)e_X+2e(U_n)$ with $e(U_3)=e_X+5$ and $e(U_4)=2(e_X+2)$. The extra point lies at $p_*$ for every cubic divisor. Embeddings $\I_{p/C}\to\oo_C(n)$ outside the regular hyperplane add $e_X+2$. At rank six the perfect-pairing case is covered by Lemma~\ref{lem:short}. At five branes linear and quartic values are orthogonal. Off a pencil the linear values and $U$ then both have dimension two. Away from the vertex this is a full inverse image of a length-two scheme downstairs, excluding vertical pairs, giving $12-3=9$. A mixed vertex and ordinary pair is nested. At $p_*$ a curvilinear length-four scheme has a cubic socle killed by the functional. The remaining Hilbert function $(1,2,1)$ gives a tangent plane and a non-degenerate quadratic up to scale, or $3(3-2)=3$ units. The additional excess is twelve.

For a marked matrix the base contribution in Lemma~\ref{lem:marked} becomes $3(9V-3h)$ at $r=5$ since all cubics vanish at $p_*$, and remains $R(3)$ at $r=6$. Together with $(e_X-1)R(1)$ this gives $-109398$ and $-176920$. With the \tagg{T} weights in Sect.~\ref{sec:weights}, the full corrections to the two regular terms are
\[
 \begin{aligned}
 \Om_{5,0}[4]&=7977192552-2294-286+12-109398+2346+6=7977082938,\\
 \Om_{6,0}[5]&=-660388322304-3736-286-176920+6=-660388503240 .
 \end{aligned}
\]
The second expression is the first instance of \eqref{eq:cs2}.

\newsub{The two commuting actions at rank six}\label{app:cyclic}
A full section of $G(1)$ at $d=1,2,3$ gives a curve of degree $5,4,3$. At $d=1$ the genus is at least $14$ and at $d=2$ the deficit is at most one. The genus bound forces a linear equation in both cases, giving a section of $F$. At $d=3$ the extra possibility is the coprime matrix \eqref{eq:rect}. A section on $P_5$ can gain at most one degree at $d=1$, and none at $d=2,3$. A gain gives at most $31+4<36\le\chi(G(1))$. With no gain, the primitive quotient is bounded by $\oo_H(1-d)$. For a quotient with one or two points, the CM extension obstruction is dual to evaluation of $\oo_H(6-d)$ there. Quintics separate pairs and quartics have no base point. The remaining primitive hull of cost two at $d=1$ has shifts $1\mid4$ and no first cohomology in any twist. Thus the section lifts by duality. At $d=3$ failed cubic evaluation at $p_*$ instead gives $\oo_H(-2)$ with quotient $\I_{p_*/P_5}$. The row on the three quadratic relations is proportional to the coefficient vector of $H$ by the linear Koszul relation. A non-zero scalar gives \eqref{eq:gcd} and zero leaves the point singularity.

At $d=2$ the unpaired first shift three followed by $0,1,\ldots,8,(17/2)^2$ exhausts the allowance $7/2$ on the last term, so the shift-zero line lifts. At $d=3$ two single-block lists remain,
\[
 (1/2)^2,1,2,\ldots,8,(17/2)^2,\qquad
 1^3,2,3,\ldots,7,8^3 .
\]
Over the function field of the plane each internal line maps nontrivially to the next under $x=x_2$, or the upper part would be invariant. For the double end, the kernel of the first exit has degree at least $-1$ and cannot be invariant. For the triple end the first and second kernels have degree at least $-2$, since the second condition maps to a line of degree at most zero. A stabilized kernel contradicts the mean $-9/2$. We apply the dual test at the other end. Choosing $e$ on the last non-zero first-layer kernel gives a cyclic basis $e,xe,\ldots,x^{11}e$.

Since $z$ of degree five cannot map the first layer to the last, $ze=g(x)e$ for $\deg g\le10$. A local square presentation of the CM sheaf has determinant of class $6H$. The adjugate shows that this equation annihilates the module, even on multiple sheets. By the weights it reads $A_6+Lz=0$. If $L=0$, the non-zero polynomial $A_6(x)$ of degree at most six contradicts independence of $e,\ldots,x^6e$ over the function field of $B$. We choose the projection with $L$ of degree one in $x$. Then $(A_6+Lg)e=0$ is an identity of degree at most eleven, so $\deg g\le5$. The cover equation would similarly give $f_{10}=g^2$, contradicting integrality. The remaining first $W$ line of shift two supplies $\oo_H(-2)$ and a neutral rank-five quotient at level at most one. The dual possibility is excluded by $6<40/6$ for the quotient constant.

\newsec{A numerical bound for sheaves on the decantic}\label{app:static}

We use a Chern-character inequality on a single sheaf to force a map from a rank-one ideal at fixed large-volume stability. The constant in Lemma~\ref{lem:static} enters both the neutral threshold $r\ge10$ below and the charged estimate \eqref{eq:sharpmap}. The \leanlink{} separates these geometric inputs from the formal deductions that use them.

\subsection{Two elementary modifications}

We write $S\in |H|$ for a general hyperplane and $C\in|H|_S$ for a general member of its canonical pencil. Both are smooth. This follows by Bertini off the base point and by the three local linear coordinates at that point. Adjunction gives $K_S=H|_S$, $\chi(\oo_S)=3$ and $g(C)=2$. In dimension $m=2,3$ we set
\[
 x=\frac{H^{m-1}c_1(A)}{\rank A},\qquad
 z=\frac{H^{m-2}\ch_2(A)}{\rank A}.
\]
The following estimate exploits the degree-one polarization. The correction at $x=1/2$ will be useful in the threefold estimate.

\begin{lemma}\label{lem:strong}
For a torsion-free slope-semistable sheaf on $X\in\mathcal U_{10}$ or its general hyperplane $S$ and $0\le x\le1$ one has
\[
 z\le f(x)=x/2-\delta(x),\qquad v=\min(x,1-x),
\]
where one may take
\begin{equation}
 \delta_S=\min(4v,4/5),\qquad
 \delta_X=\min(6v/5,1/3+v/4,4/9).
 \label{eq:sharpen}
\end{equation}
At other slopes continue by $f(x+1)=f(x)+x+1/2$.
\end{lemma}
\begin{proof}
Both functions are even after continuation. It suffices to treat stable sheaves. We take a counterexample of least rank and then least $x^2-2z$, which is nonnegative by the classical Bogomolov inequality and Hodge index, and discrete at fixed rank. Reflexive hull, duality and twist allow $0<x\le1/2$ and $A$ reflexive. The restriction to the chosen smooth hyperplane is torsion-free. On the surface $A$ is locally free. In dimension three the singular locus of a reflexive sheaf is finite and depth at a point of the hyperplane drops by at most one.

We put $D=\delta(x)$ and let $\nu$ range over the slopes of the restriction factors. We claim
\begin{equation}
 1-D/x\le\nu\le D/(1-x).
 \label{eq:restrictband}
\end{equation}
For the lower end we take the last quotient on the hyperplane of relative rank $h$ and slope $\nu$. Its elementary transform lies between $A(-1)$ and $A$. Its coordinates are $x-h,z-h(\nu-1/2)$ by the divisor pushforward formula. Its maximal slope is at most $x$ by the inclusion in $A$. Every torsion-free quotient receives a generically surjective map from $A(-1)$, so the minimal slope is at least $x-1$. The graph of $f$ on $[x-1,x]$ lies below the line $y(1/2-D/x)$ through $(x,f(x))$. For $y\ge0$ use monotonicity of $\delta(y)/y$. For $y<0$ we use $f(y)\le y^2/2$ and $D/x\ge1-x/2$ on this half interval, or the continued linear pieces directly. At $x-h$ the excess over this line is $z-f(x)+h(1-D/x-\nu)$, positive for a violation. If it is not stable, we use the smaller ranks and the same line, also for Jordan--H\"older factors. If it is stable, the discriminant changes by $2h(\nu-1/2-x+h/2)<0$, a contradiction. Indeed $1-D/x\le x$ and in the proper case $h<1$.

For the upper end we take the inverse image in $A(1)$ of the first factor twisted by one. The coordinates are $x+h,z+h(\nu+1/2)$. On $[x,1+x]$ we use the line $y/2+(y-1)D/(1-x)$. This majorizes $f$ by monotonicity of $\delta(y)/(1-y)$ up to one and continuation beyond one. More explicitly $\delta(t)/t\ge D/x$ for $0<t\le x$, and $D/x+D/(1-x)\ge1$. The excess over the line is now $z-f(x)+h(\nu-D/(1-x))$. The same two inclusions, twisted by one, bound the slopes. The discriminant changes by $2h(x+h/2-\nu-1/2)<0$ if the upper bound fails. A single restriction factor already has slope $x$ in the interval. This proves \eqref{eq:restrictband}.

On $S$, the slope band lies in $[-3,2]$. Restriction to $C$ bounds both $h^0(A)$ and $h^0(A^*(1))$, since the kernels have strictly negative slope. For a semistable bundle $V$ of slope $u$ on $C$, the sum of the numbers of sections of $V$ and $V^*(H)$, divided by its rank, is at most
\[
 2+(-2-u)_+\qquad(-3\le u\le2).
\]
For $0\le u\le1$ a general point bounds either space by the rank. At an endpoint we avoid the finitely many degree-one line factors. For $1<u\le2$ we use two points, with the analogous choice at equality. For $u<0$ we use this argument on the dual twist up to slope two, and Riemann--Roch thereafter. We bound the mean of this convex function on the band by its endpoint chord. The mean slope is $x=x(1-D/x)+(1-x)D/(1-x)$. Riemann--Roch and Serre duality on $S$ therefore give
\[
 3-x/2+z\le 2+(D-3x)_+\le 3-D .
\]
The last step follows from $D=\min(4x,4/5)$. This contradicts the choice of $A$.

On $X$ we use the surface inequality for each restriction factor. We write $l=1-D/x$, $h=D/(1-x)$. If $x\le4/9$, then $-1/5\le l\le0$ and $h\le4/5$. On this band the continued penalty $u/2-f_S(u)$ is at least $u\min(4,4/(5h))$. Its mean is at least $D$ because $D^2\le4x(1-x)/5$. Indeed $4x(1-x)/5-D^2$ equals $4x(5-14x)/25$ up to $x=20/57$ and $(4-9x)(69x-20)/720$ from there to $4/9$. If $4/9\le x\le1/2$, then $0\le l\le1/9$ and $4/5\le h\le8/9$. Concavity of $\delta_S$ on $[0,1]$ gives a mean penalty at least
$4xl+4(1-x)(1-h)=4(1-2D)=D$.
Since restriction preserves $x,z$, this proves the second assertion.
\end{proof}

\subsection{The third Chern character at one test point}\label{app:bn}
We put $C_i=H^{3-i}\ch_i$, $C_i^b=H^{3-i}(e^{-bH}\ch)_i$. In the first tilted heart $\operatorname{Coh}^b X$, the degree $-1$ cohomology is torsion-free with maximal slope at most $b$ and the degree zero cohomology has torsion-free quotient of minimal slope $>b$. We use the centred slope
\[
 \nu_{b,\sigma}=\frac{C_2^b-\sigma C_0/2}{C_1^b},\qquad \sigma>0,
\]
with value $+\infty$ at zero denominator. Here $\sigma$ is a real stability parameter. The uncentred coordinates of \cite{Koseki} are $(\beta,\alpha)=(b,(\sigma+b^2)/2)$. The centred slope subtracts the same $b$ for every charge.

\begin{lemma}\label{lem:static}
For $X\in\mathcal U_{10}$, if $F$ of rank zero and surface degree $r$ is semistable for this test at $b=C_2(F)/r$ and $\sigma>\{b\}(1-\{b\})$, then
\[
 \frac{C_3^b(F)}r\le\frac \sigma6+\frac12.
\]
\end{lemma}
\begin{proof}
Lemma~\ref{lem:strong} gives $\mathrm{BG}_3(1/3)$ since $z<-x/2$ for $0<x\le1/3$. The sufficient choice in \cite[Thms.~3.4 and 5.5]{FKLR} then gives $\Gamma\cdot H=12-17/6=55/6$. To reach $1/2$ we retain the slope dependence of \eqref{eq:sharpen}. We apply the general reduction \cite[Def.~2.1 and Thm.~2.3]{Koseki}, whose hypotheses are a smooth projective threefold, an ample divisor and $\Gamma\cdot H\ge0$. On $X_{10}$ the restriction $H$ is ample and Cartier, and we take $\Gamma=H^2/2$. Bertini away from $p_*$ and the independent linear differentials there give the smooth sections used in Lemma~\ref{lem:strong}. The reduction uses neither a morphism defined by $|H|$ nor smoothness of the cover base. It suffices to check, for a Brill--Noether stable object $B$ of $l=C_1>0$, $t=C_2/l\in[0,1/2]$, $a=C_0/l$,
\begin{equation}
 \frac{\chi(B)}l\le\frac{17}6+\frac{2t^2}{3}+\frac12(1-at).
 \label{eq:BNtarget}
\end{equation}
Indeed $\chi(B)=C_3(B)+17l/6$, while $Q^\Gamma_{0,0}(B)/(6l^2)=2t^2/3-C_3(B)/l+(1-at)/2$. The parameter restriction of \cite[Thm.~2.3]{Koseki} becomes precisely $\sigma>\{b\}(1-\{b\})$. For the class in the lemma the resulting inequality reduces to $\sigma r^2-6r(C_3^b-r/2)\ge0$.

We give a direct version of the evaluation argument of \cite{Li,FKLR} that also works at $t=0$. We consider any object $V$ of the same $l,t$ such that every non-zero inclusion $A\hookrightarrow V$ in the tilted heart satisfies $C_1(A)>0$ and $C_2(A)/C_1(A)\le t$. The ratio for every quotient of positive $C_1$ is then at least $t$. If $C_0(V)>0$, the last torsion-free slope quotient of its degree-zero cohomology has slope $0<u\le l/C_0(V)$. It is a quotient in the tilted heart. If $C_0(V)<0$, shift by one the first slope factor of its degree $-1$ cohomology. This gives an inclusion in the tilted heart, and the unshifted slope is $-u$ with $0<u\le-l/C_0(V)$. The zero-slope case would contradict the hypothesis. Applying Lemma~\ref{lem:strong} yields $t\le f_X(u)/u$ and $t\ge-f_X(u)/u$ respectively. Thus
\begin{equation}
 -M(t)\le C_0(V)/l\le 3/2-t,\qquad
 M(t)=\max\{3/2+t,\,9(1/2+t)/4\}.
 \label{eq:BNrank}
\end{equation}
Indeed $f_X(u)<0$ for $0<u<2/3$, and $f_X(u)\le 3u/2-1$ on $[2/3,1]$. For the other bound, $u<4/9$ is excluded even at $t=1/2$, and the penalty on $[4/9,1]$ is at least $\min(4/9,1-u)$. Slopes above one already satisfy both estimates.

Indeed $B$ is tilt stable at $b=0$ for every small $\sigma>0$. An inclusion of zero twisted degree has infinite slope and is excluded. For each fixed inclusion of positive degree the limit $\sigma\downarrow0$ gives the required weak inequality, including at $t=0$. We write $L=\oo_X[1]$. Every inclusion $A\hookrightarrow L^N$ in the tilted heart identifies $A$ with a constant summand. In fact both it and its quotient have $C_1=C_2=0$, since $C_1\ge0$ in the heart and $C_2\ge0$ at $C_1=0$ by classical Bogomolov. The degree-zero cohomology of either object thus has dimension at most zero. That of the quotient vanishes by the cohomology sequence. Its degree $-1$ sheaf is torsion-free, of degree zero and generated outside finitely many points by $\oo_X^N$. A basis at the generic point has determinant a non-zero constant, so trivializes the reflexive hull and hence the sheaf itself. The assertion follows by taking the kernel.

We put $h=\dim\hm(\oo_X,B)$ and $k=\dim\hm(B,L)$. In the heart there are sequences
\[
 0\to B\to U\to L^h\to0,\qquad
 0\to V'\to B\to L^k\to0 .
\]
For the first use a basis of $\ext^1(L,B)$, and for the second we take all maps to $L$. The latter map is onto by the constant-summand property. For every non-zero inclusion $A\hookrightarrow U$, the intersection $A\cap B$ is non-zero since a disjoint summand would split the universal extension on a non-zero subspace. This intersection has the same $C_1,C_2$ as $A$. Hence \eqref{eq:BNrank} applies to $U$ and $V'$ as well. Since $C_0(U)=C_0(B)-h$ and $C_0(V')=C_0(B)+k$, Serre duality yields
\[
 \chi(B)/l\le (h+k)/l\le 3/2-t+M(t).
\]
Here $\ext^2(\oo_X,B)$ is dual to $\hm(B,L)$ and the other non-zero terms have odd degree. The right side in \eqref{eq:BNtarget} is smallest for $a=3/2-t$. The two terms in $M(t)$ cross at $3/10$. Subtracting $3/2-t+M(t)$ from the right side of \eqref{eq:BNtarget} at this value of $a$ gives
\[
 \begin{cases}
 (4-9t+14t^2)/12,&0\le t\le 3/10,\\
 (1-2t)(17-14t)/24,&3/10\le t\le 1/2 .
 \end{cases}
\]
The first quadratic has negative discriminant and the second expression is nonnegative. Equality at $t=1/2$ explains the choice of constant in this estimate. At $t=0$ the estimate reads $\chi(B)/l\le3<10/3$.
\end{proof}

\subsection{Forcing a map from an ideal}\label{app:maptest}
We suppose $F$ is pure, CM and slope semistable with $b=-r/2+d/r$. Its centred third character is $r^3/24-E$. We fix an energy ceiling $K$ and put
\[
 \sigma_*=\frac{r^2}{4}-3-\frac{6K}{r}.
\]
We assume $\sigma_*>\{b\}(1-\{b\})$. We choose one test with $\sigma$ just below $\sigma_*$, close enough to give the same weak discrete inequalities below. By Lemma~\ref{lem:static}, if $E\le K$ there is an inclusion $A\hookrightarrow F$ of strictly positive slope in the tilted heart. We can choose $A$ so that no non-zero term of infinite slope embeds in the quotient. For instance take the positive part of the Harder--Narasimhan filtration. Ordinary cohomology gives a map of sheaves
\[
 0\longrightarrow B\longrightarrow A\longrightarrow F\longrightarrow R\longrightarrow0.
\]
We write $T$ for the torsion of $A$, $t$ for its surface degree, $s$ for the surface degree of the image, $k=\rank A=\rank B$, $a=C_1(A/T)$,
\[
 u=a-kb,\qquad v=s-t-u.
\]
Here $k>0$ since a torsion term embedded in $F$ would be a subsheaf of nonpositive centred slope. The sheaf $T$ embeds in $F$. It is saturated there since a subsheaf of dimension at most one in $F/T$ maps trivially to the tilted quotient, and therefore lifts to $A$. Also $B$ is reflexive since $B^{**}/B$ otherwise maps nontrivially to $B[1]$ in that quotient. Both statements use the infinite slope of a sheaf of dimension at most one.

All the $b$-centred slopes of $A/T$ are positive, those of $B$ are nonpositive. Applying classical Bogomolov to each slope factor and bounding a sum of squares by the square of the sum gives
\begin{equation}
 \frac{k\sigma_*}2\ \le\ C_2^b(A)
 \ \le\ \min\{u^2/2+C_2^b(T),\,v^2/2+C_2^b(\im(A\to F))\}.
 \label{eq:uvbound}
\end{equation}
Both extra terms are nonpositive. Discreteness justifies $\sigma_*$ in the weak inequality, since $k\le r^2/(4\sigma)$ is bounded. In rank one $A/T=\I_D(a)$ and $B=\oo(a+t-s)$. In particular
\begin{equation}
 \deg D-C_2^b(T)\le (u^2-\sigma_*)/2,\qquad
 \deg_1 R\le(v^2-\sigma_*)/2\quad(s=r).
 \label{eq:Dcost}
\end{equation}
Here and below curve degree ignores isolated points. The map of the kernel into the rank-one ideal cuts out a divisor of class $(s-t)H$ containing $D$. This argument tests existence of maps, with no counting of auxiliary objects.

\paragraph{The two ideals on a support}
In the case $k=1$, $t=0$, $s=r$, twist by $-a$. The surface module $Y=F(-a)$ contains the ideal of a curve in $\oo_P$, up to points, with $P$ its determinant divisor. The map is generically an isomorphism since the image is $\I_{D/P}$ and the cokernel has dimension at most one. Inside the total quotient module, we take the intersection and the double dual of the sum with $\oo_P$. This gives
\begin{equation}
 \I_{C/P}=Y\cap\oo_P\ \subset\ Y\ \subset\
 (Y+\oo_P)^{**}=D_U,\qquad D_U=\shHom_{\oo_P}(\I_{U/P},\oo_P).
 \label{eq:ladder}
\end{equation}
The intersection is CM by depth, and the dual ideal of the sum is CM as well. Thus $C,U$ are empty or CM curves. With $x=\deg C\le\deg D$, $y=\deg U\le\deg_1 R$, $e=d-ra$, we have $y-x=e$. The quotient of $Y$ by the intersection is a subsheaf of $\omega_U(-r)$ of finite colength $\ell$. With $p(C)=g(C)-1$, $p(\varnothing)=0$, one obtains
\begin{align}
 E &=r(x+e/2)+e^2/(2r)-p(C)-p(U)+\ell,\nonumber\\
 E-E_0(r,e)&=x(r-e-x-1)+\epsilon_C+\epsilon_U+\ell,\qquad
 \epsilon_C=x(x+1)/2-p(C).
 \label{eq:twoidealenergy}
\end{align}
The second equality uses $E_0(r,e)=(r-1)e(r-e)/(2r)$ as a polynomial even outside the preferred representatives. A vanishing $x$ gives a section of $Y$. A vanishing $y$ gives one of its normalized dual. These facts also apply starting from any full-degree inclusion of a curve ideal into a CM sheaf. They require no smoothness assumption on $P$.

\subsection{Neutral and charged reductions in the finite transition range}\label{app:transitionrank}

We record the details at the small ranks where rounding matters. The elementary genus estimate used throughout is Proposition~\ref{prop:genusall}. For $r\ge10$, $d=0$, $K=r-1$, we have $\sigma_*-(r/2-1)^2=r-10+6/r>0$ and $2\sigma_*>r^2/4$. Thus $k=1$, and the spacing of $u,v$ gives $u=v=r/2$, $s=r$, $t=a=0$. Now $x\le4$ by \eqref{eq:Dcost}. By \eqref{eq:twoidealenergy} $x\ge2$ already costs more than $r-1$. At $x=1$ the curves must both be pencil curves since there is no genus-one curve of degree one. The colength is zero or one.

\paragraph{Projection at seven to nine branes}
On the stack $B=\PP(1,1,2)$ the two operators have weights $1,5$. The argument in Appendix~\ref{app:filtered} applies verbatim to a binary complete intersection of degrees $s,10$ and weights $1,5$. We use total rank $2r$, mean $-(r+4)/2+d/r$ and the variance in \eqref{eq:variance}. The reference list of a cyclic module of degree $s$ consists of $0,\ldots,s-1$ and $5,\ldots,s+4$. After $z=y^5$ its Hilbert vector is $\min(j+1,s,10,s+9-j)$. Both ends are tested assuming no untwisted section. The table precedes the operator tests.
\begin{center}\small
\begin{tabular}{@{}ccrll@{}}
\toprule
$r$&$d$&Lists&Consequence&Exceptional lists\\
\midrule
7&0&9&Both first twists&0\\
8&0&25&One first twist, opposite twist $\le2$&0\\
9&0&143&One first twist, opposite twist $\le3$&7\\
7&1&1&$G(1)$&0\\
7&2&7&$G(1)$&0\\
7&3&12&$G(1)$&2\\
\bottomrule
\end{tabular}
\end{center}
For neutral rows we use $K=r-1$. For charged rows we use $K=E_0+1+\mathbf1_{d=1}$. A consequence naming a twist means it has a section. In the seven exceptional lists both first slopes are strictly below $-1$. In the two exceptional charged lists $F(1),G(2)$ have sections and $h^0(F(1))+h^0(G(2))\ge4$.

Here are reproducible instructions for the last column. For a plane factor of rank $n$, degree $p$, upper-bound $z=2\ch_2$ in units of $H_B^2$ by $p^2/n$. For each twist $j$ with $-4n<p+nj<0$ impose
\[
 2z+4pj+2nj^2+8(p+nj)+7n+(-1)^j\rho\le0,
\]
initially with the smallest possible signed trace, $-n+2((n-p-nj)\bmod2)$. This is \eqref{eq:plane}. For the ends we enumerate $\rho=n-2i$, $0\le i\le n$, $i\equiv p\bmod2$. We lower $z$ on the hull until the same expression divided by eight is integral at $j=0$ and nonpositive throughout the indicated range. Further lowerings are multiples of four. We charge two more units of $z$ per possible lost section for a point defect, allowing a point of the atlas with order-two stabilizer. The first saturated term has no such defects. At either end we sum the Euler bounds over the whole prefix with $p+nj\ge0$ before taking the positive part. Its second cohomology vanishes. We use disjoint prefixes at the two ends and the shared allowance $4(K-E_{\min})$. Indeed the first prefix is in the kernel of the map to the dual of the other prefix. In the middle one has a torsion-free subquotient and the cokernel at the far end costs a nonnegative length. This proves additivity of the lower bounds even when internal factors are not locally free. A first shift $1$ of multiplicity one, or a double shift $1$ followed by a single $2$, already gives a section. In the latter case the kernel test of Appendix~\ref{app:profiles} applies because a first block invariant under $x$ would violate \eqref{eq:wslopes}. The function \texttt{decantic\_transition} in \file{filtered_projection.py} records each surviving list, its unused energy and the end test in \file{projection_lists.csv} under \texttt{X10}.

For the exceptional neutral lists at nine branes, \eqref{eq:uvbound} gives $k=1$ and $\min(u,v)\ge7/2$. If both are $9/2$, we use the two ideals with $x\le4$ as above. Otherwise one of the allowances $(u^2-\sigma_*)/2,(v^2-\sigma_*)/2$ at $7/2$ is $1/6$. If $u=7/2$ and $t=0$ the ideal has no curve, so depth extends its map to a section of $F(1)$. If $v=7/2$ and $s=r$ the map $B[1]\to F/A$ gives the corresponding section of $G(1)$ by duality because the cokernel $R$ has dimension zero and hence no second Ext into a line bundle. In the other cases the smaller allowance forces a non-zero proper subsheaf of exactly equal slope since the slope deficit is integral. We use $T$ when $u=7/2$ and the image when $v=7/2$. When both equal $7/2$ and both are proper the same test applies. A split of surface degrees $1+8$ or $2+7$ at equal slope costs at least $9$ or $63/4$ in energy. Indeed the costs are $9i(9-i)/8$ plus the energies of the two semistable factors. For degree eight at slope $-9/2$, a postulated negative energy in the middle residue would give $\sigma_*=13$ at $K=0$, impossible for the two half-integral distances $u,v$ in \eqref{eq:uvbound}. In degree seven the required neutral nonnegativity follows first from the seven-brane argument below. For the degree-one and degree-two factors it follows from the original projection. This excludes the exceptional lists.

\paragraph{A section in the first twist at neutral charge}
We interchange $F,G$ if necessary and let the section be in $Y=F(1)$. A full section gives a curve of degree $r$ in $P$, with $G=\I_{A/P}(1)$ and $p(A)\ge r(r+1)/2-(r-1)$. A section in $G(j)$, $j\le3$, gives an equation of degree at most four. If $A$ has a linear equation there is already a section in $G$. Otherwise we choose its smallest surface degree $a$. The residual step of Proposition~\ref{prop:genusall} on a split $a=i+j$ twists the first ideal by $-j$. Its degree $u$ satisfies $1\le u<ir/a-ij/2$ by the slope test. Its contribution to $p(A)$ is at most $L_i(u)+ju$, with $L_i(u)=\lfloor iu/2+u^2/(2i)\rfloor$ also at $u=1$. We repeat on the residual degree $r-u$. The low-degree nonnegativity used here follows by running \eqref{eq:variance} at the last negative level, allowing sections. Alternatively a section gives nonnegativity by Proposition~\ref{prop:genusall} and the proper-section test in Appendix~\ref{app:profiles}. For $r=7,8,9$ and $2\le a\le 2,3,4$ respectively, the bound $L_a(r)$ is too small. Substitution for
$1\le i<a$, $1\le u<ir/a-i(a-i)/2$ leaves only $a-i=1,u=1$. A degree-one CM curve is integral, and its linear system of degree one has at most two sections by restriction to the normalization. The residual degree-one curve therefore lies on a hyperplane, so minimality forces $a=2$. Multiplication by the equation of the complementary hyperplane gives a map of its residual ideal to $G$. This has full surface degree: an image on a proper surface of degree $k$ has slope at least $-k/2-1/k>-r/2$. We can now use \eqref{eq:twoidealenergy}.

For a proper section the support has degree $s=r-2$ or $s=r-1$. At $r-2$ saturation can gain no degree. The equal-slope split costs at least $r(r-2)/4>r-1$. At $s=r-1$ we write the saturated image as $D_{A}$ on $P_s$ with $\deg A=u\le s/2$, and the primitive quotient as $Q$. The latter has the charge of a degree $1-u$ twist on a hyperplane $S$, with possible loss $E_Q\ge0$. Additivity of Euler characteristics gives
\[
 E=u(r-1-u)+\epsilon_A+E_Q.
\]
Only $u=0,1$ survive. At $u=1$ the curve is a pencil curve and $Q$ is $\oo_S$ or a one-point ideal. The latter is impossible for a CM middle term. Indeed $\ext^1_X(D_A,\oo_S)\to\ext^1_X(D_A,k_p)$ is onto by evaluating the two entries of degree $s-1$ in the dual of \eqref{eq:flagres}. By Serre duality a non-zero point obstruction cannot occur. For $Q=\oo_S$, the map $\I_A\to\I_{A/P_s}$ lifts to $G$ since
$\ext^1_X(\I_A,\oo_S(1-s))=0$ by the two linear generators and $H^1(\oo_S(j))=0$. This gives the same full-degree inclusion as before.

\paragraph{Lifting past a primitive quotient}
We detail the argument for $u=0$, useful also in the charged cases. For
$0\to\oo_{P_s}\to Y\to Q\to0$, a map to the normalized dual of $Y(-1)$ lifting the unit on $P_s$ has obstruction
\[
 \xi\in \ext_X^2(Q,\oo(-s))
      =\ext^1_S(Q(s-1),\oo_S).
\]
This follows from the divisor sequence and adjunction. If the class is non-zero we let $W$ be its rank-two extension on $S$, with quotient $Q(s-1)$ of degree $a$ on $S$. The energy of $W$ as a surface sheaf is $E_Q-(a^2-1)/4$. Here $a=s$, $E_Q\le r-1$, so this is negative. Nonnegativity at surface degree two forces a destabilizing rank-one subsheaf. Its quotient $K'$ receives the unit nontrivially by the slope inequality. If $i=\deg K'$, then
\begin{equation}
 0\le i<a/2,\qquad E_Q=i(a-i)+E_{\rm sub}+E_{K'}.
 \label{eq:liftcost}
\end{equation}
Both losses are nonnegative by the primitive bound. For $i=0$ the injection of the unit is an isomorphism by depth, splitting the extension. For $i=1$ the remaining loss is at most one, so $(K')^{**}=\oo_S(1)$. The resulting linear form kills $\xi$ under pushout. We pull back the unit by the ideal of the corresponding pencil curve $C$ in $X$. Its restriction map to $\oo_S$ factors through $\oo_S(-1)$, hence the obstruction vanishes. This statement also holds for derived restriction since the map to $\oo_S$ factors through ordinary restriction. Adjunction gives a lift $\I_C\to G$. Its image again has full surface degree by slope. No larger $i$ is possible. This completes the neutral reduction.

\subsection{The first charged levels at every rank from seven}\label{app:chargedhigh}
In this subsection $K=E_0(r,d)+p$, with $p=2$ for $d=1$ and $p=1$ otherwise. We first classify CM hulls with $E\le K$. Removing points only decreases $E$. We assume there is no full section. In the middle charge a proper section on $P_{r-1}$ has equal slope. Its saturation has no degree gain, and at these ranks it still destabilizes after the permitted point modification since $(r-2)/24>1/(r-1)$. A section in $G$ is excluded by slope for $d>0$.

\paragraph{Seven branes}
Except for two lists, $G(1)$ has a section by the preceding certificate. A full section gives $F=\I_{A/P}(1)$ with $a=7-d$ and genus loss at most $p$. Proposition~\ref{prop:genusall} forces a linear equation. For a proper section on $P_6$, we let $u$ be the degree gain. The slope bound gives $0\le u\le\lfloor6(1/2-d/7)\rfloor$. The cost above $E_0$ is
$u(6-d-u)+\epsilon_A+E_Q$. Thus $u=0$. We apply \eqref{eq:liftcost} with $a=6-d$, $E_Q\le p$. Even $i=1$ costs too much. A section of $F$ follows.

In the two remaining lists $d=3$. We take a general section in $F(1)$. If full, its curve $A$ has degree ten and $p(A)\ge36$. The section of $G(2)$ gives a cubic containing it. In degree one a linear equation would give a section of $G$. On a surface of minimal degree two or three the semistable bounds are $35$ and $31$, respectively. The same residual step as in Sect.~\ref{app:transitionrank} leaves a hyperplane containing all but at most three degrees of the curve. For clarity, on a quadric the residual degree is at most three. On a cubic with a complementary hyperplane it is also at most three. With a complementary quadric the first degree $u$ is one or two. The semistable bound for the remaining $10-u$ on that quadric is too small. The second residual degree is at most $3-u$, by substitution. The length inequality for the union follows by multiplying the equation of the hyperplane on the two residual pieces. Thus an ideal of degree at most three maps to $G$. The proper image test is $-k/2-3/k>-7/2-3/7$ for $1\le k<7$. In \eqref{eq:ladder} the opposite degree is then zero, giving a section of $F$.

A section on $P_5$ has gain $u\le2$. The full Euler characteristic is at least $43$. The saturated piece contributes at most $35,31,28$ for $u=0,1,2$ and the remaining degree-two quotient at most $7,9,12$. For the latter we use $C_2=-2-u$ and nonnegative energy, or two primitive factors with slopes at least $-29/14$. This excludes that support. For a section on $P_6$ the gain satisfies $u\le5$ and the excess energy is $-18+u(9-u)+\epsilon_A+E_Q$. Thus $u\le3$. We suppose every section in $F(1)$ is proper. A general one has complementary hyperplane $S$, the same for all general sections since there are finitely many components of $P$. The products with sections of $G(2)$ are cubics divisible by the equation of $S$. No such product of non-zero sections is zero, since the two supports have degrees six and at least four. After division there is a matrix of quadrics of rank one over the polynomial ring. Indeed the original minors have degree six, less than seven, and restriction in degrees at most six is injective modulo the equation of $P$. Its rows and columns are independent over the constants. The kernel of the pairing with one such section of $F(1)$ is contained in the dual of $Q$ twisted by $-6$, that is, a primitive module bounded by $\oo_S(u-9)$ in slope. In particular it has no section through twist four.

If $h^0(F(1))=1$, the opposite system has at least three quadrics. A common linear factor would leave all three linear forms. Their linear syzygies lift, giving a section of $G(1)$ by depth at $p_*$. Otherwise two coprime quadrics give a map from their ideal to $G$ since the degree-four relation lifts by the same kernel bound. The image has degree at least six since its projection in the original pairing is the equation of $S$ times that ideal. Degree six fails the slope test $-3-4/6>-7/2-3/7$. At full degree the two ideal degrees are $3,0$ or $4,1$. The first gives a section of $F$ and the second costs at least two above the ground state.

For the other orientation, a section of $G(2)$ has degree at least five. Indeed its slope is $-27/14$ and $\chi(G(2))\ge41$. At degree four the saturation is $\oo_{P_4}$, and the degree-three quotient has $C_2=-11/2$ and Euler characteristic at most $14$ by the degree-three bound and its possible slope factors. At degree five the gain is $0,1,2$ and the corresponding total Euler bounds are $42,38,36$. These bounds follow by maximizing $\lfloor(i^3+68i)/24+C_2^2/(2i)\rfloor$ on the quotient factors of degree $i$ and slope at least $-27/14$. Thus at degree five the gain is zero. Consequently the pairing kernel on the $F$ side has no sections at twist two and at most one at twist three. For degree six its primitive quotient on the $G(2)$ side has slope at least $-3/2$, and the kernel at twist three is dualized with $\oo(-2)$. At degree five the remaining degree-two quotient has $C_2=-1$. The same duality gives a semistable module of slope $-3/2$ with no sections or two primitive factors with at most one section in total.

If both spaces have at least two sections, factorization of the matrix of quadrics gives linear systems on both sides. A linear syzygy on the $F$ side lifts and defines a map $\I_C\to F$ from a pencil ideal. At degree six the Euler bound costs at least two as in \eqref{eq:properhigh} below, and the same is true at full degree by \eqref{eq:twoidealenergy}. Its image has degree at least six by the pairing. Finally, if $h^0(G(2))=1$ the certificate gives $h^0(F(1))\ge3$. We take three independent quadrics $M_1,M_2,M_3$ after division. The two Koszul relations with $M_1$ land in a space of dimension at most one in the kernel at twist three. A nontrivial linear combination therefore lifts to a relation between two sections. If the two corresponding quadrics have a common factor, the shortened linear relation already lifts at twist two and gives the pencil case. If coprime they give a map $\I_{(M_1,M')}\to F(-1)$. Degree six fails the slope test. At full degree the two ideal degrees must be $4,0$, giving a section of $G(1)$. This exhausts the two exceptional lists.

\paragraph{Eight or more branes}
In \eqref{eq:uvbound} the possible data $(a,t,r-s)$ are contained in
\[
 (0,0,0),\quad (1,0,0),\quad(0,0,1),\quad(0,1,0).
\]
To reproduce this short check we take $1\le k\le r^2/(4\sigma_*)$ and $\sqrt{k \sigma_*}\le u,v$ with $u+v\le r$. At $8\le r\le10$ the only extra possibility is $k=2$ at $(8,4)$ with $u=v=4$. Here $b=-7/2$. Two distinct positive centred slopes are half-integers summing to four. Their largest half sum of squares is
\[
 \frac12\left[\left(\frac12\right)^2+\left(\frac72\right)^2\right]
 =\frac{25}{4}<7=\frac{k\sigma_*}{2}.
\]
The semistable bound is four. Both possibilities are therefore excluded.

For $r\ge11$ we put $\alpha=d/r$ and $B_0=3+3(r-1)\alpha(1-\alpha)+6p/r$. Then $\sigma_*=r^2/4-B_0>r^2/8$ and
\[
 \sigma_*-(r/2-1-\alpha)^2
 \ge 2r/3-9/2-12/r>0 .
\]
This excludes $k\ge2$ and all integer choices except the four above, since $2-\alpha\ge1+\alpha$. We denote the two allowances at $u=r/2-\alpha$ and $v=r/2-1+\alpha$ by $X_0,Y_0$, respectively. Then
\[
 X_0\le 3/2+r/6+6/r,\qquad
 2(Y_0-d)\le 4-2r/3+12/r<0 .
\]
In particular $x(r-d-1-x)>p$ for integers $1\le x\le X_0$. For $r=11$ we use $x\le3$. For $r\ge12$ the second factor is at least one, and is larger than two when $x=1$ or $d=1$. At ranks eight through ten direct substitution gives $Y_0<d$, $X_0<4$, with $x=3$ possible only for $(9,3),(10,3),(10,4)$. The same product inequality holds.

In the first case $x\le X_0$ and \eqref{eq:twoidealenergy} forces $x=0$. In the second case we apply the same equality to $F(-1)$, interchanging the curve degrees, so the positive flux on the dual side is $r-d$. The smaller degree $y$ satisfies $0\le y\le Y_0<d$ by \eqref{eq:Dcost}. The remaining cost after $y(d-y-1)$ is at most $p$. The curve of degree $r-d+y$ has a linear equation by Proposition~\ref{prop:genusall}. This gives a section of $F$.

For the two proper cases the degree-$(r-1)$ object is the saturation of the image in the third case and $(F/T)^{**}$ in the fourth. It contains a curve ideal on its support, with two ideal degrees $x,y$ as in \eqref{eq:ladder}. The complementary primitive sheaf has twist $h=1-r+d+x-y$. We include all point costs in $L\ge0$. Additivity gives
\begin{equation}
 E-E_0=x(r-d-1-x)+y(d-1-y)+xy+
 \epsilon_C+\epsilon_U+E_{\rm prim}+L .
 \label{eq:properhigh}
\end{equation}
Here $E_{\rm prim}$ uses the CM primitive sheaf. In the third case $y\le x$ by slope and in the fourth $y\le Y_0<d$ by the second allowance of \eqref{eq:Dcost}. In either case $x\le\deg D\le X_0$. The sum $y(d-1-y)+xy$ is nonnegative, so the product inequality forces $x=0$. The third case then gives the excluded proper section at the middle charge.

In the fourth case we put $J=F/T$. The unit of $J^{**}$ lifts to $F$. We spell out the two possible obstructions. If $E_{\rm prim}\le1$, depth gives $T=\oo_S(h)$. If $E_{\rm prim}=2$ then $d=1$, $L=0$. In both cases $H^1(T)=0$. In the second case a non-zero class of $H^1(T)=\ext^1_S(\oo_S,T)$ would give a non-split extension. We dualize it on $S$. Since $T$ is CM over the Gorenstein surface, this is a nontrivial extension of $T^*$ by the unit. Its degree $-h=r-2$ is at least six and \eqref{eq:liftcost} excludes it.

If the unit maps nontrivially to $Z=J^{**}/J$, we write $Z_0$ for its cyclic image. The obstruction in $\ext_X^2(Z,T)$ induced by $0\to T\to F\to J\to0$ restricts trivially to the unit on $X$. But $\ext_X^2(Z_0,T)\to\ext_X^2(\oo_X,T)$ is injective because its Serre dual is evaluation of sections of degree $1-h$ on the intersection of $Z_0$ with $S$. This length is at most one, or at most two when $d=1$. The indicated degree generates at one point and separates two in the respective cases. Triviality on $Z_0$ would give an extension of $J$ inside $J^{**}$ lifting the original extension, with quotient $Z_0$ over $F$. This contradicts depth two of $F$ since the extended middle term is pure. Thus the unit lands in $J$ and lifts by the vanishing just proved.

At $d=r/2$ a length-one kernel cannot stabilize the excluded orientation. On the allowed side even after removing one point the primitive subsheaf has smaller reduced constant, since $(r-2)/24>1/r$.

\newsec{Additional bounds for the octic}\label{app:oct}
For a semistable term of rank $N$ on $\PP^2$ with fractional slope part $0<a<1$, twisting into both negative intervals of nonpositive Euler characteristic gives
\begin{equation}
 \frac{\Delta}{N}\ge N\max\{(1-a)(2-a),\,a(1+a)\}.
\end{equation}
We apply this separately to both blocks of the double cover. The primitive extremal objects up to twist are $\oo_H$ and the oriented degree-one graph of \eqref{eq:g8}, with opposite orientation $\I_{R/H}$ for the lifted line $R$. Restriction to $R$ is onto in nonnegative degrees. A one-unit loss gives only a point modification, since a line cannot lose genus.

\newsub{Low ranks and the exceptional neutral pairs}
\label{app:octpairs}
In ranks two and three the first charged lists give sections, with the linear square of Appendix~\ref{app:flagothers} at $(2,2)$. At $(3,3)$ a proper section on $P_2$ has reduced constant $5$. The primitive quotient has degree $-1$ on a hyperplane and $\chi\le3$, giving at most $13$ in total, so the section destabilizes. The other first levels have strict slope separation.

At $j=2$ the neutral pair fails evaluation exactly on the full double-cover fibre, including the tangent at ramification. Quadrics and cubics are pulled back from $\PP^3$, hence the excess is four. At rank three the extra list is $1^3$ and its translate, giving $\oo(-2)^3\to\oo(-1)^3$. The four excluded skew matrices cancel the pair excess and leave $\Kbar_{4,3}$. At rank two the allowance $\Delta/N=3/2$ gives a plane bundle of slope $-1/2$ and $c_2=1$. After one twist it has at least three sections. Each non-zero section vanishes at one point and has no divisor, so the unique locally free extension of $\I_p(1)$ by the unit identifies the original bundle with $\Omega^1_{\PP^2}(1)$.

We lift the omitted linear coordinate to the resolution $\oo(-1)\to\oo^3$ of the twisted plane bundle. The three extra relations have one quadratic syzygy with coefficients the three plane coordinates and the omitted coordinate plus a linear form. The Euler sequence gives
\[
 0\longrightarrow T_{\PP^3}(-2)\longrightarrow \oo_{\PP^3}^3
 \longrightarrow J\longrightarrow0,\qquad F(1)=\pi^*J .
\]
This is a three-plane in $\wedge^2 H^0(\oo_{\PP^3}(1))$. Its determinant fails precisely for $\wedge^2 W$, $\dim W=3$. Indeed a net whose kernels cover $\PP^3$ lies entirely on the quadric of rank-two alternating forms. The other ruling has a common linear factor and invertible generic evaluation. The bad planes have Euler number four. A proper equality of slope would require a rank-one term of slope $-1/2$ in the first block. The plane bundle is rigid and $H^1(\operatorname{End}(\Omega^1_{\PP^2})(-4))=0$, so the smooth dimension is nine.

The missing evaluation has perfect trace pairing of derivative rank three. At rank two the syzygy $(u,0)$ of a fibre with three linear equations $u$ deforms to $(u,-\epsilon v)$ for $v$ nonvanishing there. For a supporting quadric $u^{\rm T}Ru$ we use $B(u)+\epsilon v R$ with the column $Ru$. At $\epsilon\ne0$ the four entries are independent coordinates. Rank three uses \eqref{eq:literal}. Thus the net contribution after cancellation at rank two is $-\binom63$. Both pair signs carry \tagg{L}.

\paragraph{Four and five branes}
At rank four each remaining list requires a section of $F$, or of its dual at $d=0$. At $d=4$ the primitive quotient of a proper section has $\chi\le6$. Even removing a point from $\oo_{P_3}$ gives $19/3>25/4$ at the second level. At rank five the final shift eight at $d=1$ forces the original section test, and the internal zero shift at $d=2$ lifts through $\oo(-3)$ since its defect has length at most one. For $d=3,4,5$ we use $F$ or $G(1)$. The half-integral list at $d=5$ is excluded by Appendix~\ref{app:cyclic} with ten powers, slope drop six and support $A_5+Lz$. A full twisted section yields degree $7,6,5$ and genus $15,13,8$ respectively, or $12$ for the second degree-six test. Equation~\eqref{eq:g8} forces a plane at equality and excludes genus twelve. A section on $P_4$ may gain degree one only at $d=3$, giving at most $31+6<39$. Otherwise the quotient has Euler bounds $3,6,6$ and lifts by the primitive calculation. At $d=4$ cubic evaluation excludes a point defect, and at $d=5$ the proper section of $F$ has $36/4>42/5$.

\newsub{Six branes}\label{app:oct6}
The $698$ octic lists from \eqref{eq:variance} are recorded in \file{oct_profiles.csv} by \file{oct_bound.py}. Equality is a subset of the induced tests in the preceding column.
\begin{center}\small
\begin{tabular}{@{}crrrrrr@{}}
\toprule
$d$&Lists&Plane&Section&Cyclic&Induced bound&Equality\\
\midrule
0&61&5&40&4&12&0\\
1&74&4&54&6&10&0\\
2&77&2&61&9&5&0\\
3&98&0&80&12&6&0\\
4&106&8&77&13&8&0\\
5&133&10&90&16&13&4\\
6&149&12&104&14&6&13\\
\bottomrule
\end{tabular}
\end{center}
The plane tests include translation. The section tests include the kernel and lifting tests of Appendix~\ref{app:profiles}. For six neutral lists, avoiding a section after one twist at a slope-$-1$ end of rank $a$ would cost $\Delta/a\ge2a$. The allowance after the fractional terms is too small at the two ends together.

A single block starts in one orientation with $(1/2)^2,1$ or $1^3,2$. The initial size is $a=2,3$. As in Appendix~\ref{app:cyclic}, successive kernels supply $e,\ldots,x^{a-1}e$ spanning the first term. Each new saturated line loses at most one degree. At ten powers the total degree is at least $-37$ or $-38$, above the allowed mean even on the reverse tests, where the mean is at most $-47/12$. Hence at least eleven powers are independent. The first four units of slope drop have dimension at most $a+5$ and contain $e,\ldots,x^{a+3}e,ze,xze$. Thus $Lze=Pe$ for $0\ne L$, $\deg L\le1$, $\deg P\le a+3$. As in Appendix~\ref{app:cyclic}, the annihilating determinant is $A_6+Q_2z$ since $z$ has weight four. Here $Q_2=0$ would give a relation among the first seven independent powers. Choosing $\deg_xQ_2=2$, the polynomial $LA_6+Q_2P$ of degree at most eight vanishes identically. Hence $\deg P\le5$ and $P^2=L^2f_8$ by independence through degree ten, contradicting integrality of the cover.

\paragraph{Induced bounds}
For $Y=F$ or $G$ set $h=H\cdot\ch_2(Y)=-36\pm d$. The initial $W$ block $A$ has plane rank $a\le2$ and degree $p$. Its $A^-$ has even rank and cannot be the whole block by slope, so the pullback injects. Its saturation $S$ has $2p-a\le u=H\cdot\ch_2(S)\le\lfloor ah/6\rfloor$. For slope factors $(r_i,h_i)$ of $S$ and $Y/S$ one has $h_i/r_i\le h/6$ and $\ge h/6$ respectively, and
\begin{equation}
 E(Y)=18+\frac{h^2}{24}
    +\sum_i\left(E_i-\frac{r_i^3}{12}-\frac{h_i^2}{4r_i}\right).
 \label{eq:add}
\end{equation}
We use \eqref{eq:first8} with the absolute least residue of $h_i+r_i^2$ modulo $2r_i$. The previous proper-section bounds apply to slope-semistable factors too. The integer search leaves only $(Y,\pm d,u,h-u)=(F,5,-6,-25),(F,5,-9,-22),(F,6,-5,-25),(G,-6,-7,-35)$. Each has rank-one $S$ and a semistable rank-five quotient. At $d=5$ both reach the bound and $H^1(S)=0$ lifts the quotient section. At $d=6$, after twisting the last orientation, $S=\oo_H(-2)$ and $Y/S=\oo_{P_5}$ at the bound. A point on the quotient cannot give a CM extension by cubic evaluation.

\paragraph{Proper and full sections}
A section of $G(1)$ on $P_4$ requires $d=0$ and gives $36+16<60$. On $P_5$ a degree gain $0\le l\le\lfloor5(1-d/6)\rfloor$ leaves a primitive quotient $Q$ of $u'=1-d-l$. The sum is bounded by
\[
 60-5l-1+g_*(l)+\frac{15+(u')^2}{4}
       -\frac74\,\boldsymbol 1_{u'\ {\rm even}} .
\]
Only $l=0$ reaches the required row. For $d>0$, $Q^{**}(5)$ evaluates at a point and $H^1(Q^{**}(5))=0$. The two-term resolution and duality make $\ext^1_X(\oo_{P_5},Q^{**})\to\ext^1_X(\oo_{P_5},Q^{**}/Q)$ onto. A nontrivial point defect therefore violates depth, and a CM quotient lifts the opposite section. At $d=0$ the primitive lists after twisting by $-1$ are $0\mid4$, $1\mid3$, $2^2$. The first uses separation of four points by sextics. The second is an extension of $\I_Z(-3)$ by $\oo(-1)$ for $|Z|\le1$, with $Z$ empty if a further point occurs. The last is split. All give the same lifting.

A full section gives degree $D=12-d$ and genus at least $39,34,30,24,20,15,12$ in increasing $d$. Without a linear equation the monomial loss in \eqref{eq:g8} is at least $n-2$, doubled for $2n=D$. A nonconstant linear relation costs $\binom n2$. Only $(D,n)=(12,11),(12,12),(11,11)$ remain with respective allowances $0,6,2$. Five independent monomials through degree two would cost an additional $n-4$. Thus two quadrics on the generic fibre share a line by degree. Its intersection has length $n-1$, since the two residual factors annihilate the image of the common factor, of dimension one. In the equation $y=fx+g$ the trace bounds the poles of $g$ by those of $f$. If their latter degree is $v$, comparing power bases costs at least $\binom{n-1}2v$ while clearing denominators recovers at most $v$. Thus $v=0$ and the line comes from a fixed plane $L$.

The image of $L$ upstairs is generated generically by $L,zL$, of dimension $b=1$ or $2$. Removing point torsion from the quotient gives a planar curve $C_0$ of degree $k=D-b$. The kernel has degree at least $-1$ or $-6$, respectively, so
\[
 g(C)\le g(C_0)+4(b-1),\qquad
 g(C_0)\le 1+k/2+k^2/4-\tfrac74\boldsymbol 1_{k\ {\rm odd}}.
\]
This bounds the genus by $35$ in degree twelve and $31$ in degree eleven, both too small. Hence a full twisted section gives a section of $F$. Finally, at length $j\le r-2$ the ordinary coordinate algebra has dimension at least $\lceil j/2\rceil$ and is spanned through degree $j-1$. Its quotient is generated by $z$ with dimension at most $\lfloor j/2\rfloor$. The remaining $r-4$ degrees suffice for the ordinary monomials multiplying $z$, proving neutral separation.

\newsec{A projection test for the quintic and sextic}\label{app:filtered}
We use $(\kappa,w)=(5,1)$ for $X_5$ and $(3,2)$ for $X_6$. We forget coordinates $x,z$ of weights $1,w$, with centre off the given support. The bundle $U$ on $B=\PP^2$ has rank $N=\kappa r$. Finite duality and the shifts $i+wj$, $0\le i<r$, $0\le j<\kappa$, give
\begin{align}
 m&=-\frac{r+3}{2}+\frac{d}{N},\qquad U(G)=U(F)^*(-r-3),\nonumber\\
 2E&=\kappa V(r)+r w^2V(\kappa)-\sum_i n_i(\alpha_i-m)^2
                  +\sum_i\Delta_i/n_i .
 \label{eq:kvar}
\end{align}
The plane filtration is taken directly. A gap larger than $w$ leaves an invariant upper block and violates semistability.

\newsub{The generated part and its Hilbert function}
We take an initial part $A$ of rank $g$, degree $u$ and last slope $\alpha$. We generate its saturation over the function field by monomials in $x,z$ through weighted degree $j$, with rank increments $q_j$, $q_0=g$. The full invariant object has surface degree $s\le r$. Each new layer receives a generically surjective map from copies of $A(-j)$. Its degree is at least $q_j(\alpha-j)$ and all maps to lower slopes vanish. Consequently
\begin{align}
 u+(\kappa s-g)\alpha-\sum_{j\ge1}j q_j&\le \kappa s m,\nonumber\\
 \sum_{i=0}^j q_i&\le\sum_{\alpha_l\ge\alpha-j}n_l .
 \label{eq:prefix}
\end{align}
The ambient equation and determinant support annihilate this module. Their leading forms have no common point at the projection centre. The degree filtration thus gives a module over a binary complete intersection of degrees $\kappa w,s$ in weights $1,w$. We adjoin the $g$ generators successively. Every cyclic quotient has dimension at least one, and its Hilbert vector $h$ is bounded termwise by the coefficients of $(1-t^{\kappa w})(1-t^s)/[(1-t)(1-t^w)]$.

After the free extension $z=y^w$, the vector becomes $\widetilde h_j=\sum_{i=0}^{w-1}h_{j-i}$. Its ratios to $b_j=\min(j+1,s,\kappa w,s+\kappa w-1-j)$ are nonincreasing where $b_j>0$. Indeed on the increasing part $a$ independent binary forms generate at least $a+1$ forms one degree later, by multiplying their leading monomials by each variable. On the plateau one relation has appeared, and on the decreasing part we use the annihilator and perfect complementary pairing. The mean is therefore at most $(s+\kappa w-2)/2$ after extension, or $(s+3)/2$ before it. Equality requires the full vector. In \eqref{eq:prefix} this gives $\alpha_1\le d/N$, with equality requiring $s=r$ and a single generator. The same argument applies to the dual.

We enumerate the integer $h$ satisfying these tests, add $g$ vectors to length $\kappa s$, and test \eqref{eq:prefix}. At fixed length and generator count one may discard a vector whose cumulative ranks dominate another's at every step. The other fits at least as easily and has no smaller first moment. The two halves are joined about $-(r+3)/2$, keeping all predecessors that can satisfy the variance bound. The function \texttt{report()} in \file{filtered_projection.py} returns these numerical lists.

\newsub{End sections and the residual genus bound}\label{app:sections56}
Allowing sections, the last negative energy leaves no list at $r\le3$ in any residue, or at $r=4$ in residues $0,\pm1$. This gives the nonnegativity tests below, also for point modifications. Now exclude sections of both $F$ and $G$ at
\[
 E_{\rm last}=r-2\quad(d=0),\qquad
 E_{\rm last}=2+r/2+1/(2\kappa r)\quad(d=1).
\]
Positive leading slopes are excluded by \eqref{eq:prefix}. A slope-zero end of rank $n$ costs $\Delta/n\ge2n$ to avoid a section and is impossible for $n=1$ by saturation. At twist $t=1,2$ we write $f_t,g_t$ for the Euler bounds from the prefixes of nonnegative twisted slopes, using minimum penalties. Second cohomology vanishes. The two prefixes are disjoint since $2t<r+3$. For opposite saturated prefixes $A,B'$ one has $A\subset(B')^\perp$ and the remaining quotient has hull $(B')^*$. Hence both bounds together can fall by at most the unused Euler allowance $v$. The numbers of survivors for $(d=0,1)$ at $r=4,5,6$ are $(2,13),(108,299),(6911,14357)$ on $X_5$ and $(0,1),(1,6),(39,57)$ on $X_6$. Both second twists always have at least three sections. At rank four both first twists have a section. Only at rank six can $f_1+g_1\le v$, in $(175,608)$ and $(0,2)$ cases respectively. Without first-twist sections the second twists then have at least $f_2-v+g_1\ge7$ and $g_2-v+f_1\ge7$ sections.

\paragraph{Residual curves}\label{app:smallgenus}
We use $B_a(x)$ as an upper bound on $g(C)-1$ for a CM curve of degree $x$ with minimal support degree $a\le3$. For a semistable ideal on $P_a$ nonnegativity gives
\begin{equation}
 L_a(x)=\left\lfloor\frac{ax}{2}+\frac{x^2}{2\kappa a}\right\rfloor,
 \qquad L_a(1)=-1,\qquad L_a(0)=0 .
 \label{eq:smallL}
\end{equation}
The value at one uses the line projection. Otherwise the first destabilizing factor of surface degree $i<a$ is the intersection with the ideal of a complementary divisor $P_j$, $j=a-i$. This holds generically by the powers of a local parameter and globally by purity of the quotient. The factor is $\I_{C_1/P_i}(-j)$ and the quotient the ideal of $C\cap P_j$. Removing isolated points increases the genus bound. Writing $u=\deg C_1$, slope and additivity give
\begin{equation}
 1\le u<\frac{ix}{a}-\frac{\kappa ij}{2},\qquad
 g(C)-1\le L_i(u)+ju+B_j(x-u).
 \label{eq:residual}
\end{equation}
A smaller equation of the second curve, multiplied by that of $P_i$, contradicts minimality. Similarly $i=2,u=1$ is excluded. Thus $B_a$ is the maximum of $L_a$ and the displayed residual bounds. For nonminimal support allow all smaller degrees too.

\newsub{The first twist and the lifting obstruction}
At $d=0$ we take either orientation with a first-twist section. At $d=1$ we first try $G(1)$, then $F(1)$ assuming $G(1)$ has no section. We denote the signed degrees by $b=0,-1,+1$ and the chosen untwisted side by $Y$. A full section of $Y(1)$ gives $x=\kappa r+b$ and
\[
 g-1\ge T=rx/2+x^2/(2\kappa r)-E_{\rm last}.
\]
The opposite side is $\I_{C/P}(1)$. Its second twist forces a cubic, or its first a quadric at rank four. No linear equation is allowed, and at $b=1$ no quadric is allowed either. For either geometry the minima of $T-B_a(x)$ over the possible degrees at $b=-1,0,1$ are $(2,3,\text{--}),(3,3,1),(4,3,2)$ at $r=4,5,6$. This excludes full sections under the assumption.

A section on $P_{r-2}$ requires $b\ge0$ and gains no curve degree since $(r-2)b/r<1$. A rank-two quotient gives by additivity
\[
 E\ge\frac{\kappa}{24}\big(r^3-(r-2)^3-8\big)
           -\frac{(r-2)b^2}{4\kappa r}>E_{\rm last}.
\]
Splitting the quotient raises the cubic part by $\kappa/4$ at additional variance cost at most $1/(4\kappa)$. For $s=r-1$ we let $l\le\lfloor s(\kappa/2+b/r)\rfloor$ be the degree gained on saturation, $Q$ the primitive quotient and $h=\kappa/2+b-l$. The opposite second twist maps to $\I_{C'/P_s}(2)$ for the associated curve $C'$. Its primitive CM kernel has slope at most $2-r/2-b/(\kappa r)$ and at most one section for $r\ge5$. At rank four the first twist has kernel slope below $-1/2$. Thus $C'$ has an equation of degree at most two, or one at rank four. With $B(l)$ the corresponding bound,
\begin{equation}
 m_r-rx/2+\frac{x^2}{2\kappa r}-E_{\rm last}
 \le\chi(Y(1))\le m_s-sl+B(l)+m_1+\frac{h^2-\kappa^2/4}{2\kappa}-E(Q).
 \label{eq:proper56}
\end{equation}
Substitution leaves only the four rows below, where $e_1=3/2+1/(2\kappa)$.
\begin{center}\small
\begin{tabular}{@{}lrrrr@{}}
\toprule
$(b,l)$&$(0,0)$&$(-1,0)$&$(1,0)$&$(1,1)$\\
\midrule
Upper bound on $E(Q)$&$r-2$&$e_1+1$&$e_1+r$&1\\
Opposite twist $t$&0&0&1&1\\
\bottomrule
\end{tabular}
\end{center}
Duality puts the obstruction to lifting the opposite section in $\ext^2_X(Q,\oo(t-s))=H^1(Q(s-t))^*$. It must vanish except at $(1,0)$, where dimension less than $m_1$ suffices.

\paragraph{Cohomology on primitive support}
We put $T=Q(-1)$. At neutral charge a hull with a section on either side is $\oo_H$. Twisting by $r$ separates the permitted defects, since linear forms embed $X_5$ and quadrics embed $X_6$ with $2(j-1)\le r$ for $j\le r-2\le4$. Other hull lists at energy three are $1^2,2,3^2$ and $1,2,3$, respectively. At four they are $1,2^3,3$ on $X_5$ and $2^3$, $1,(5/2)^2$, $(3/2)^2,3$ on $X_6$. Integral factors at minimum penalty split. The normalized half-integral factor has $(c_1,c_2)=(-1,1)$ and after twisting once a section through one point. With one unit of Euler characteristic left, successive sections of slope-zero factors using $\chi=n-c_2$ reduce to lines or a single point ideal. These have the required vanishing. This covers $(0,0),(1,1)$.

For $b=-1$ the opposite primitive minimum $e_1$ gives $0,1,2,3^2$ on $X_5$ and $0,2,3$ on $X_6$. A section forces the line $R$, hence the required orientation is $\I_{R/H}$. Its twist is generated with vanishing first cohomology. The only other CM list at $e_1+1$ is the split $1^2,3$ on $X_6$ before dualizing.

For $(1,0)$ one needs $h^1(T(r-1))<m_1$ at $r=5,6$. On nongraph lists $h^0(T(1))\le2$, $h^2(T(1))=0$ and $\chi(T(1))\ge m_1-1-r$. This gives $h^1\le r-2<5$ on $X_5$ and $h^1\le r-3<4$ on $X_6$ when $h^0=0$. First cohomology cannot increase after twist one. A general hyperplane curve avoids the defects and has genus $1+\kappa$ and restriction degree $\kappa t+1>2\kappa$ for $t\ge2$. The support has at most isolated singularities by finiteness of the map given by ordinary partial derivatives where the weighted derivative vanishes. For the sextic list $1^2,3$ we use $h^1(\I_Z(j))\le\max(0,|Z|-j-1)$ for the plane point ideals of total length at most $r-1$. For $1,2^2$ we let $z$ be the first length and $c$ the normalized rank-two second Chern number, $z+c\le r-2$. A section reduces to point ideals, and without one $h^1(T(2))\le\max(0,z-2)+c-2<4$. Finally the graph hull extends $\oo_R(-3)$ by $\oo_H$. Of at most $r$ point conditions the two parts evaluate independently up to their lengths capped at $3$ and $r-3$. The deficit is at most three. This proves the required section lift.

\newsub{The remaining quartic pairing}
If neither first twist has a section, $r=6$ and both $V=H^0(F(2))$, $W=H^0(G(2))$ have dimension at least seven. They pair into $H^0(\oo_X(4))$. A section on degree $a\le3$ is impossible. At $a=1$ the slope suffices. For $a=2,3$ the saturated image has slopes in $[-a/2,\lambda]$ and the quotient slopes are at least $\lambda=-1\pm d/(6\kappa)$. Concentrating the excess on one quotient rank gives, with $h=a/2-1+d/(6\kappa)$,
\[
 E\ge\frac{\kappa}{24}\big(216-a^3-(6-a)^3\big)
           -\frac{\kappa}{2}a(1+a)h^2>E_{\rm last}.
\]
A rank-four factor here has residue $0,\pm1$, covered above. A constant kernel of the pairing would force every opposite section into the dual quotient of degree at most two, of maximum slope $-1+1/(6\kappa)$. This allows at most one section, so there is no such kernel.

The equation $p$ cuts out $P$. The pairing is the adjugate of a square presentation modulo $p$, hence each $j$-minor is divisible by $p^{j-1}$ by complementary minors. Degree excludes rank four. At rank three all third minors would be constants times $p^2$, giving a constant kernel. At rank two the array of second minors divided by $p$ has rank one with quadratic entries. Factoring off the divisorial part of a row gives two vectors of total degree two. A constant vector forces a fixed plane. A linear vector spans decomposable bivectors by the quadratic relations. Each of at most $m_1$ generating planes meets the first in a line, so the span has dimension at most $m_1+1\le6$. Either gives a constant kernel. Thus $M_{ij}=u_i v_j$ for two systems of at least seven independent quadrics.

Each system has an integral member. A system of products of linear forms has dimension at most $m_1$. Indeed the rank bound on $xy+tq$ forces $q$ to vanish on $x=y=0$ and its mixed terms $xU+yV$ to satisfy $UV=0$. By linearity one map vanishes identically. Either all members share a factor, or the system uses only $x,y$. A sextic quadric involving the weighted coordinate is already integral. A general $v$ avoids all components of $P$, so the associated section fills $P$, giving degree $x=12\kappa-d$ and $F=\I_{C/P}(2)$. The residual curve to $v$ on $C$ lies on all $u_i$. Its degree $l$ satisfies $1\le l\le4\kappa$, since $l=0$ supplies a section and two integral members meet in degree $4\kappa$. The ideals on both integral quadrics have nonnegative energy. Consequently
\[
 3x+\frac{x^2}{12\kappa}-E_{\rm last}
 \ \le\ g(C)-1\ \le\ L_2(x-l)+L_2(l)+2l .
\]
Substitution for $d=0,1$ and the indicated integer $l$ makes the upper bound strictly smaller. This exhausts the alternatives. The neutral hull is $\oo_P$, with separated point conditions, and the degree-one hull is dual to the graph ideal. The finite inequalities and the plane enumeration are reproduced by \file{curve_bounds.py} and \file{filtered_projection.py}.

\newsec{The charged windows on the quintic and sextic}\label{app:others}
For $k=\kappa=5,3$ set $P(0)=0$ and use the periodic functions of \eqref{eq:ek},
\begin{equation}
 P(d)=d/2+d^2/(2k)-\eta_k(d),\qquad
 E_k(r,d)=rd/2+d^2/(2kr)-P(d).
 \label{eq:otherP}
\end{equation}
In this appendix $P(d)$ denotes the bound on $g-1$ and $S_a\in|aH|$ a surface. The inequalities are implemented in \file{curve_bounds.py} and \file{filtered_projection.py}.

\newsub{The extremal genus}\label{app:smallsharp}
\begin{lemma}
For $X\in\mathcal U_5$ or $\mathcal U_6$ and CM curves of degree $d\le20$ on the quintic and $d\le14$ on the sextic, $g-1\le P(d)$. Every maximizer has a hyperplane equation.
\end{lemma}
\begin{proof}
A general hyperplane $S$ cuts the curve in a length-$d$ scheme $Z$. Every hyperplane curve $B$ on this $S$ is integral. A reducible or multiple quintic plane section would contain a line or conic. On the sextic a split cubic over a line gives a degree-one graph. These curves are isolated on the stated open sets by the incidence calculation of Sect.~\ref{sec:other}, hence avoided by $S$.

If $Z\subset B$, we use $g(B)=k+1$, $\omega_B=\oo_B(2)$ and surjective restriction. The bound $b(t)$ on sections of a rank-one torsion-free sheaf of degree $t$ is zero for $t<0$, is $t-k+b(2k-t)$ for $t>k$ and otherwise has values $(1,1,1,1,2,3)$ for $k=5$ and $(1,1,1,2)$ for $k=3$. Indeed a section dualizes to a length-$t$ ideal. On the plane quintic it imposes at least $\min(t,3)$ conditions on quadrics. On the sextic the three binary quadrics and the weight-two coordinate embed $B$, hence impose at least two conditions from length two on. Duality gives the stated values, exact at $\oo_B(i)$. In the notation of \eqref{eq:loss},
\[
 L(Z)\le\sum_{i\ge0}\big[d-b(ki)+b(ki-d)\big]=d+P(d).
\]
The sum stops at $\lfloor d/k\rfloor+2$ and is evaluated by residue modulo $k$.

Otherwise a maximal linear cut has length $j<d$ and spans $a=3,2$ linear values respectively, since a smaller span would allow one more point. We bound its loss by $Y(j)=j+P(j)$, improved to $2,3,7$ at $j=3,4,5$ on the quintic by growth of noncollinear values on quadrics, and to $1,3$ at $j=2,3$ on the sextic since $2H$ embeds. Multiplication by the cutting form gives the recursion
\[
 L(n,c)=\max\left(\{n+P(n)\}_{n\le c}
 \ \cup\ \{Y(j)+n-j+L(n-j,j):a\le j\le\min(c,n-1)\}\right)
\]
for a maximal cut of length at most $c$. The residual cut cannot be longer. Substitution gives $L(d,d-1)<d+P(d)$ except at quintic degrees $18,19,20$. Only $j=3$ survives there, with excess at most one. The first three cuts give a degree-two lower bound $3+3+1=7$. To reach $g-1\ge P(d)$ the total surplus, including saturation, can be at most one. Thus the original degree-two dimension is at most $5+8<15$ and a quadric contains the curve. Without a hyperplane, \eqref{eq:residual} and induction bound $g-1$ by
\[
 \max\big\{d+d^2/20,\ \max_{1\le u<(d-5)/2}(P(u)+u+P(d-u))\big\}<P(d).
\]
Finally if $Z$ is on a hyperplane curve but the original curve has no linear equation, the degree-one saturation loss is at least one, since $h_Z(1)\le m_1-2$ while the difference of dimensions is $m_1-1$. This proves both assertions.
\end{proof}

\newsub{Forcing a section in small rank}\label{app:low}
For a primitive surface module at flux $u$ one has
\begin{equation}
 \chi\le C_k(u)=m_1+(u^2-ku)/(2k)-\eta_k(u).
 \label{eq:primitivechi}
\end{equation}
We reduce by twist and duality to $0\le u\le k/2$. The no-section list of Appendix~\ref{app:filtered} is empty through $E_k(1,u)$. Equality gives $\oo_S$ at zero, and otherwise, up to orientation, the ideal of a line or plane conic $R$. At degree two on the quintic the equality of linear Hilbert functions forces the plane. This minimum lies outside the primitive polar interval. The extremal modules have vanishing $H^1$ in every twist by the ideal sequence, projective normality and surface duality. In rank two the same list is empty through the ground levels, one further step at $d=1$ and $j=2$ at zero. At $d=k$ the proper section gives equal-slope hyperplanes and the full section gives the square discussed below.

At three branes on the sextic all charged lists require a section. On the quintic the numbers surviving the untwisted tests for $d=1,\ldots,7$ are $1,2,2,0,0,7,14$, including the first point at $d=1$. For the sextic at $r=4$, $d=2,\ldots,6$ they are $2,1,2,2,0$. Apart from the first quintic row treated in Sect.~\ref{app:otherhigh} and nine cases treated next, a section of $G(1)$ is forced. A full section gives a maximal curve of degree $kr-d$ since $E_k(r,kr-d)=E_k(r,d)$. Its hyperplane yields a section of $F$. For a proper section, saturation adds $0\le u\le(r-1)(k/2-d/r)$ and
\[
 m_r-r(kr-d)+P(kr-d)
 \le\chi(G(1))\le m_{r-1}-(r-1)u+P(u)+C_k(k-d-u).
\]
Substitution leaves $u=0$ at equality. Dualizing gives a quotient of $F$ onto $\oo_{S_{r-1}}$ with extremal primitive kernel, so the unit lifts.

\newsub{The nine exceptional quintic lists}\label{app:quintickernel}
We need the bound for a torsion-free semistable sheaf of slope $x\in[0,1]$
\[
 \frac{H\ch_2}{5\rank}\le x/2-\delta_5(x),\qquad
 \delta_5(x)=\min\{v,\,1/8+2v/5,\,2/7\},\qquad v=\min(x,1-x).
\]
We apply the two modifications of Lemma~\ref{lem:strong} dividing intersection coordinates by five. On the surface we put $\delta_S=\min(v,1/5+4v/15,3/10)$. Both concave penalties dominate $x(1-x)$, so the majorants give \eqref{eq:restrictband}. For $0<x\le1/2$ the surface band lies in $[0,3/5]$. On the plane quintic a restriction factor of slope $u=5\nu$ has $h^0/\rank\le(u+1)/2$ for $1\le u\le9$ \cite[Prop.~2.9]{LN}. Below one use a general point. The sum for $u,5-u$ is at most $7/2+(1-u)_+/2$. Its chord on the band for $D=\delta_S(x)$ gives $7/2+(5D-4x)_+/2\le5-5D$ if the upper endpoint reaches one, and otherwise $4\le5-5D$. This proves the surface test by Riemann--Roch. On $X$ take $D=\delta_5(x)$, $l=1-D/x$, $h=D/(1-x)$. The difference $x\delta_S(l)+(1-x)\delta_S(h)-D$ is a minimum of affine functions on each piece. Its endpoint values at $0,5/24,45/112,1/2$ are $0,0,17/3360,1/70$, proving the bound.

We suppose $H^0(F)=H^0(G(1))=0$. The disjoint end allowances give $h=h^0(F(1))\ge6$ for the two lists at $d=6$, and $h\ge5$ for the seven at $d=7$. For $J=\im(\oo_X^h\to F(1))$ of surface degree $s$ we let $K$ be the kernel. Then $c_1(K)=-sH$, $1\le s\le3$, and $H\ch_2(K)>0$ by the negative slope of $F(1)$. A degree-zero first factor has constant generic span by its minors and contradicts independence by purity. A degree-$-1$ factor of rank $a\ge2$ has linear Pl\"ucker coordinates. Proportional coordinates give a rank-one image of $a$ constant generators on a hyperplane of degree at most two there. Restricting to a plane quintic is injective on sections and allows only one.

Otherwise the Pl\"ucker quadrics vanish identically on the linear system since they vanish on the quintic. Its members share a fixed $(a-1)$-space or lie in a fixed $(a+1)$-space, by intersecting with two members spanning a line. The former contradicts purity. The latter gives a row of $a+1$ independent linear forms and hence a map through their common ideal twisted by one. Finite base locus gives a section of $F$ by depth. The only other possibility is three forms cutting out a contained line $R$, giving $\I_R\to F$. An image of degree one violates slope. At degree two the ideal degrees obey $0\le y<x\le1$ by \eqref{eq:ladder}, and
\[
 15+P(x)+P(y)-2y+C_5(d-10+x-y)<35-3d+P(d).
\]
For a full image $y=d+x$ and $3x+P(d)-P(x)-P(y)>0$ at $x=1$, while $x=0$ gives a section. Rank one of degree $-1$ lies below the mean. This exhausts degree $-1$.

If $K$ is semistable the bound after twisting gives $H\ch_2(K)\le3/8$ at $(s,h)=(3,5)$, impossible on the positive half-integral lattice, and at most zero otherwise. The remaining factors have degrees $-2,-1$, $s=3$, and first rank $a>2h/3$. For $a\ge5$ the first contributes at most $-17/8$, hence at most $-3$, while the last gives at most $5/2$. Thus $a=4,h=5,d=7$. The first contribution is at most $-5/7$, hence at most $-1$. It follows that $H\ch_2(K)\le3/2$ and $F(1)/J$ has curve degree at most one. The last factor gives a non-zero map $K\to\oo_X(-1)$ and hence an extension of $J$. The quotient of the resulting sheaf of extensions by $G(1)$ embeds in $\shExt^2(F(1)/J,\oo_X(-1))$. This gives a map of an ideal of degree at most one to $G(1)$. Slope excludes degree one for the image. At degree two repeat the bound with $d=8,y\le x$ and target $19$, forcing $x=y=0$. At full degree $(1,9)$ costs one above threshold. Either way a section results.

\newsub{Higher charged residues}\label{app:otherhigh}
For the quintic at $r=4,5,6$ and the sextic at $r=5,6$, we apply Appendix~\ref{app:maptest} with $C_i/k$ and the bounds of \cite[Thm.~1.2]{Li} and \cite[Thm.~1.2]{Koseki}, respectively. We set
\[
 b=-r/2+d/(kr),\qquad \sigma_*=r^2/4-6E_k(r,d)/(kr)-6\gamma,
 \quad \gamma=0\ (X_5),\quad 2/9\ (X_6).
\]
We use the same test for $(X_5,3,1)$ at one higher energy. Throughout $\sigma_*>\{b\}(1-\{b\})$. For a factor of rank $j$ and first Chern class $uH$ we round the classical bound to
\[
 Z(j,u)=u/2+\frac1k\left\lfloor k\left(\frac{u^2}{2j}-\frac u2\right)\right\rfloor-bu+jb^2/2.
\]
We write $Z_\pm(N,a)$ for the maximum sum over decompositions of $(N,a)$ with $u/j>b$ or $u/j\le b$ respectively. The signed distances have fixed sum. The finite tests for the common rank $N$ of the two ideals' ambient objects are
\begin{align*}
 &1\le N\le r^2/(4\sigma_*),\quad 0\le t<s\le r,\quad 0<a-Nb\le s-t,\\
 &L=k[Z_+(N,a)-N\sigma_*/2]\ge\{k(t/2+bt)\},\\
 &R=k[Z_-(N,a+t-s)-N\sigma_*/2]\ge\{k(s/2+bs)\}.
\end{align*}
At $N=1$ one has $(a,t,r-s)=(0,0,0),(1,0,0),(0,0,1),(0,1,0)$. For the first two, $0\le x\le L$, $0\le y\le R$, $y-x=d-kra$. The additional energy is at least
\begin{equation}
 r\min(x,y)+P(|y-x|)-P(x)-P(y).
 \label{eq:otherfull}
\end{equation}
For the last two we take $0\le x\le L$ and respectively $0\le y\le x$ or $0\le y\le R$. Adding the two ideal contributions on degree $r-1$ and the primitive complement gives
\begin{equation}
 m_r-rd+P(d)\le\chi(F)\le m_{r-1}+P(x)+P(y)-(r-1)y+C_k(d-k(r-1)+x-y)
 \label{eq:otherproper}
\end{equation}
at the extremal energy. For $xy>0$ the cost \eqref{eq:otherfull} is positive except at $(X_6,5)$ for $(d,x,y)=(4,12,1),(5,12,2)$. At equality $a=0$ forces $x=0$, whereas $a=1$ gives a maximal curve and thus a linear equation. In \eqref{eq:otherproper} only $x=y=0$ remains, with extra $t=1$ triples $(4,0,1),(5,0,2)$ on the same sextic. Slope or the constant term excludes a proper section, and $H^1$ of the primitive kernel vanishes to lift the unit when $t=1$. In the extra quintic test only $(0,0,0)$ occurs with $x\le3$, and the cost exceeds one for $x>0$.

For $N>1$ only the rank-five sextic remains, with $t=0,s=5$ and
\[
 \begin{array}{c|rrrr}
 (d,N,a)&(5,2,-2)&(6,2,-2)&(7,2,-2)&(7,3,-4)\\ \hline
 L&7/3&13/25&181/75&13/25\\
 R&4/3&13/25&256/75&13/25
 \end{array}
\]
The left maximum uses $0,-2$ or $0,-2,-2$. A semistable rank-two term of slope $-1$ loses three units. At $N=3$ a decomposition without a degree-zero first line loses more than $13/25$. Thus an ideal of degree at most two maps to $F$. An image of degree $s'\le3$ has slope at least $-s'/2-2/(3s')>b$. For degree four we use \eqref{eq:otherproper} with $y\le x\le2$, and for degree five we use \eqref{eq:otherfull} with $x\le2$, $y=d+x$. Again $x=0$ is necessary.

\newsub{Flags and the index}\label{app:flagothers}
We write $d=ka+h$, $|h|<k/2$. For $h\ne0$ we take a line or conic $R$ of degree $\ell=|h|$ and put $z=m_1-\ell-1$. On a containing hyperplane $S$, the normalized ideal $\I_{C/S}(a)$ saturates \eqref{eq:primitivechi}. It is the ideal of $R$ for $h>0$ and its dual for $h<0$. The inclusions into $\oo_S$ up to scale have dimension $L-1$ with
\[
 L=\begin{cases}
 m_a-m_{a-1}+\max(0,(a-1)\ell-1)&h>0,\quad a\ge1,\\
 m_a-m_{a-1}-a\ell-1&h<0 .
 \end{cases}
\]
We use the quotient $\omega_R(a-1)$ of $D_R(a)$ for the positive case and restriction to $R$ for the negative case. At $a=0$ the base is $R$ alone. At $a=1,h<0$ we take $\gr(2,z)$ to count the span of two linear equations once. Otherwise the hyperplane is unique. At $h=0$ we use the complete intersections of Sect.~\ref{sec:other}.

Vanishing of $H^1$ of the primitive modules in all twists lifts both the linear equations and the section recovering $R$. Inclusions form projective bundles by base change. The hyperplane ideal sequence gives $H^1(\I_C(j))=0$ for every $j$. As in Theorem~\ref{thm:fixedflux}, $2P(x)<rx$ for $1\le x\le d$ gives a unique section of $D_C$ except for the rank-two middle charge, and duality gives $H^1(D_C)=0$. Thus the smooth flag dimensions give the signs. The slope test of Sect.~\ref{sec:geometry} is strict except at the middle residue, where the complementary reduced constant exceeds the total by at least $k(r-2)/24$.

For $r=2,d=k$ a stable linear square has two sections. A proper section is detected by divisibility of a row of cofactors by the complementary hyperplane, the common-line test in \eqref{eq:subspace}. Such a matrix is an extension of two hyperplane structure sheaves. Conversely these extensions lift to triangular matrices by vanishing of intermediate cohomology. A singular size-two square fails semistability, and first-order deformations lift to the free presentation. The rational result is $\Kbar_{m_1,2}$.

As checks at rank six, a quintic conic gives $z=2$ and $L=11,13$ for $d=12,13$ respectively. The support equations have $151$ and $148$ coefficients before projection modulo overall scale, giving $-2023928500$ and $2344394000$. On the sextic a line similarly gives $L=7,9$ at $d=7,8$, with support counts $97,94$. Thus the indices are $-2\cdot7\cdot7884\cdot97=-10706472$ and $2\cdot9\cdot7884\cdot94=13339728$. At $d=9$ the residual line disappears and the result is $-4\cdot13\cdot93=-4836$.

\clearpage

\newsec{Five and six branes on the other hypersurfaces}\label{app:otherdata}
Tables~\ref{tab:highrestneutral} and \ref{tab:highrest} continue the calculations of Sect.~\ref{sec:other}. For the charged rows we suppress the $j_*$ initial zeros. The residue at $d=\kappa r/2$, when it exists, occurs only once. The repository gives the full tables of computed coefficients for ranks one to ten in \supplink{data/X5/X5.csv}{\texttt{data/X5/X5.csv}}, \supplink{data/X6/X6.csv}{\texttt{data/X6/X6.csv}} and \supplink{data/X8/X8.csv}{\texttt{data/X8/X8.csv}}. The accompanying coverage files give the range of grades computed in each charge sector.

\begin{table}[H]
\centering\small\renewcommand{\arraystretch}{1.01}
\caption{Neutral coefficients on the other hypersurfaces. Each row begins at $j=0$.}\label{tab:highrestneutral}
\begin{tabular}{@{}lrl@{}}
\toprule
$X$&$r$&$\Om_{r,0}[0],\ \Om_{r,0}[1],\,\ldots$\\
\midrule
$X_5$&5&$125$, $-24\,800$, $2\,398\,500$, $-150\,548\,000$\\
&6&$205$, $-40\,800$, $3\,958\,500$, $-249\,268\,000$, $11\,441\,713\,950$\\
$X_6$&5&$-80$, $16\,116$, $-1\,583\,244$, $100\,991\,968$\\
&6&$129$, $-26\,112$, $2\,577\,846$, $-165\,259\,584$, $7\,727\,220\,375$\\
$X_8$&5&$-60$, $17\,464$, $-2\,497\,944$, $233\,947\,152$\\
&6&$-94$, $27\,528$, $-3\,962\,256$, $373\,494\,576$, $-25\,920\,287\,100$\\
\bottomrule
\end{tabular}
\end{table}
\begin{table}[H]
\centering\small\renewcommand{\arraystretch}{1.01}
\caption{Charged coefficients at ranks five and six. Each group displays $j_*$ followed by the coefficients from that grade. A blank group is outside the independent residues.}\label{tab:highrest}
\setlength{\tabcolsep}{5pt}
\begin{tabular}{@{}rrlrl@{}}
\toprule
$d$&\multicolumn{2}{c}{$r=5$}&\multicolumn{2}{c}{$r=6$}\\
\cmidrule(lr){2-3}\cmidrule(l){4-5}
&$j_*$&$\Om_{5,-d}$&$j_*$&$\Om_{6,-d}$\\
\midrule
\multicolumn{5}{@{}l}{\textit{Quintic} $X_5$}\\
1&3&$342\,125$, $-67\,171\,500$&4&$-569\,250$, $112\,142\,250$\\
2&6&$-69\,454\,500$&7&$-116\,976\,000$\\
3&7&$-67\,017\,500$&9&$113\,929\,750$\\
4&8&$922\,875$&10&$1\,578\,375$\\
5&8&$1050$&10&$-1800$\\
6&10&$3\,450\,000$&13&$6\,003\,000$\\
7&12&$-467\,904\,000$&15&$823\,706\,000$\\
8&13&$-566\,602\,500$&17&$-1\,005\,262\,500$\\
9&13&$5\,494\,125$&17&$-9\,780\,750$\\
10&12&$4500$&16&$8000$\\
11&13&$7\,417\,500$&19&$-13\,368\,750$\\
12&14&$-1\,112\,490\,500$&20&$-2\,023\,928\,500$\\
13&&&20&$2\,344\,394\,000$\\
14&&&20&$20\,148\,000$\\
15&&&18&$-14\,500$\\
\midrule
\multicolumn{5}{@{}l}{\textit{Sextic} $X_6$}\\
1&3&$-583\,416$, $116\,257\,464$&4&$-961\,848$, $192\,700\,728$\\
2&5&$-551\,880$&6&$922\,428$\\
3&4&$-408$&6&$-684$\\
4&7&$-2\,980\,152$&9&$5\,108\,832$\\
5&8&$-3\,784\,320$&10&$-6\,559\,488$\\
6&7&$-1652$&10&$2856$\\
7&9&$-6\,070\,680$&12&$-10\,706\,472$\\
8&&&12&$13\,339\,728$\\
9&&&11&$-4836$\\
\midrule
\multicolumn{5}{@{}l}{\textit{Octic} $X_8$}\\
1&3&$-1\,593\,216$, $459\,731\,328$&4&$2\,566\,848$, $-745\,979\,136$\\
2&3&$-312$, $135\,864$&4&$-504$, $221\,112$\\
3&5&$-8\,320\,128$&7&$13\,807\,872$\\
4&4&$-1104$, $519\,480$&6&$-1824$, $865\,800$\\
5&6&$-14\,870\,016$&9&$25\,137\,408$\\
6&&&7&$-2800$, $1\,368\,408$\\
\bottomrule
\end{tabular}
\end{table}

\clearpage

\newsec{The decantic from one to ten branes}\label{app:highdata}
Tables~\ref{tab:highneutral} and \ref{tab:highcharged} give the two parts of each vector. The exponent in the modular component is $-c_L/24+\delta_d+j$. The superscripts follow Table~\ref{tab:dec}. The marks record the original calculation. Proposition~\ref{prop:twolevels} distinguishes integrated results from assumptions on individual weights. Here \tagg{A} also marks the three-point assumption at rank four in Appendix~\ref{app:triple}, and \tagg{T} denotes the conditional intersection weights of Sect.~\ref{sec:weights}. Section~\ref{sec:fractions} and Table~\ref{tab:known} explain the four entries for which the rational and integral indices differ. The file \supplink{data/X10/X10.csv}{\texttt{data/X10/X10.csv}} gives both indices through rank~50. The accompanying \mswcoverage{} specifies the computed range for each charge sector at ranks 11--50.
\begin{table}[H]
\centering\small\renewcommand{\arraystretch}{1.105}
\caption{Neutral decantic coefficients $\Om_{r,0}[j]$. Empty positions lie beyond the computed range.}\label{tab:highneutral}
\begin{tabular*}{\linewidth}{@{\extracolsep{\fill}}rrrrr@{}}
\toprule
$j$&$r=1$&$r=2$&$r=3$&$r=4$\\
\midrule
0&$3$&$7$&$13$&$-22$\\
1&$-575$&$-1728$&$(-10\,313/3)^{\mathrm{L}}$&$6048$\\
2&&&&$(-3\,261\,233/4)^{\mathrm{L}}$\\
3&&&&$71\,844\,108^{\mathrm{A}}$\\
\bottomrule
\end{tabular*}
\par\vspace{5pt}
\begin{tabular*}{\linewidth}{@{\extracolsep{\fill}}rrr@{}}
\toprule
$j$&$r=5$&$r=6$\\
\midrule
0&$35$&$53$\\
1&$-9792$&$-14\,976$\\
2&$1\,344\,816$&$2\,078\,352$\\
3&$-120\,796\,941^{\mathrm{L}}$&$-188\,745\,600$\\
4&$7\,977\,082\,938^{\mathrm{T}}$&$12\,609\,111\,195^{\mathrm{L}}$\\
5&&$-660\,388\,503\,240^{\mathrm{T}}$\\
\bottomrule
\end{tabular*}
\par\vspace{5pt}
\begin{tabular*}{\linewidth}{@{\extracolsep{\fill}}rrr@{}}
\toprule
$j$&$r=7$&$r=8$\\
\midrule
0&$77$&$-108$\\
1&$-21\,888$&$30\,816$\\
2&$3\,056\,400$&$-4\,319\,712$\\
3&$-279\,343\,488$&$396\,365\,760$\\
4&$18\,785\,001\,816$&$-26\,762\,194\,368$\\
5&$-990\,582\,482\,871^{\mathrm{L}}$&$1\,417\,083\,274\,944$\\
6&$42\,628\,445\,802\,720^{\mathrm{T}}$&$-61\,240\,866\,198\,030^{\mathrm{L}}$\\
7&&$2\,219\,436\,252\,644\,292^{\mathrm{T}}$\\
\bottomrule
\end{tabular*}
\par\vspace{5pt}
\begin{tabular*}{\linewidth}{@{\extracolsep{\fill}}rrr@{}}
\toprule
$j$&$r=9$&$r=10$\\
\midrule
0&$147$&$195$\\
1&$-42\,048$&$-55\,872$\\
2&$5\,909\,040$&$7\,865\,136$\\
3&$-543\,587\,328$&$-724\,783\,104$\\
4&$36\,798\,017\,256$&$49\,149\,799\,272$\\
5&$-1\,953\,648\,786\,816$&$-2\,614\,037\,109\,120$\\
6&$84\,656\,491\,507\,872$&$113\,475\,722\,659\,488$\\
7&$-3\,076\,446\,290\,237\,541^{\mathrm{L}}$&$-4\,131\,227\,875\,463\,424$\\
8&$95\,600\,850\,715\,191\,612^{\mathrm{T}}$&$128\,614\,094\,128\,386\,909^{\mathrm{L}}$\\
9&&$-3\,473\,732\,506\,478\,780\,544^{\mathrm{T}}$\\
\bottomrule
\end{tabular*}
\end{table}
\clearpage
\begin{table}[H]
\centering\small\renewcommand{\arraystretch}{1.23}
\caption{Charged decantic coefficients $\Om_{r,-d}[j]$ for all independent $d>0$ through rank ten. The first charged sector occurs at rank two. All $j<j_*$ vanish. A third entry is available for $d=1$ and $r\ge5$.}\label{tab:highcharged}
\begin{tabular*}{\linewidth}{@{\extracolsep{\fill}}rrrrrrr@{}}
\toprule
$r$&$d$&$\delta_d$&$j_*$&$\Om[j_*]$&$\Om[j_*+1]$&$\Om[j_*+2]$\\
\midrule
2&1&$1/4$&0&$(-21/4)^{\mathrm{S}}$&$1430$&\\
\addlinespace[2.2pt]
3&1&$2/3$&0&$33$&$-11\,500$&\\
\addlinespace[2.2pt]
4&1&$1/8$&1&$57$&$-20\,505^{\mathrm{L}}$&\\
&2&$1/2$&1&$-204$&$(1\,324\,971/16)^{\mathrm{L}}$&\\
\addlinespace[2.2pt]
5&1&$3/5$&1&$93$&$-34\,500$&$12\,640\,330^{\mathrm{A}}$\\
&2&$2/5$&2&$336$&$-139\,562^{\mathrm{L}}$&\\
\addlinespace[2.2pt]
6&1&$1/12$&2&$-144$&$54\,050$&$-20\,048\,042^{\mathrm{A}}$\\
&2&$1/3$&3&$528$&$-222\,783$&\\
&3&$3/4$&3&$-738$&$321\,320^{\mathrm{L}}$&\\
\addlinespace[2.2pt]
7&1&$4/7$&2&$213$&$-80\,500$&$30\,072\,063^{\mathrm{A}}$\\
&2&$2/7$&4&$792$&$-336\,765$&\\
&3&$1/7$&5&$1116$&$-490\,806^{\mathrm{L}}$&\\
\addlinespace[2.2pt]
8&1&$1/16$&3&$303$&$-115\,000$&$43\,146\,873^{\mathrm{A}}$\\
&2&$1/4$&5&$-1140$&$487\,014$&\\
&3&$9/16$&6&$1620$&$-716\,094^{\mathrm{L}}$&\\
&4&$0$&7&$-2322$&$1\,051\,960$&\\
\addlinespace[2.2pt]
9&1&$5/9$&3&$417$&$-158\,700$&$59\,708\,299^{\mathrm{A}}$\\
&2&$2/9$&6&$1584$&$-678\,711$&\\
&3&$0$&8&$2268$&$-1\,005\,750^{\mathrm{L}}$&\\
&4&$8/9$&8&$3267$&$-1\,485\,120$&\\
\addlinespace[2.2pt]
10&1&$1/20$&4&$-558$&$212\,750$&$-80\,192\,168^{\mathrm{A}}$\\
&2&$1/5$&7&$2136$&$-917\,037$&\\
&3&$9/20$&9&$-3078$&$1\,367\,820^{\mathrm{L}}$&\\
&4&$4/5$&10&$4455$&$-2\,029\,664$&\\
&5&$1/4$&11&$-6240$&$2\,882\,988$&\\
\bottomrule
\end{tabular*}
\par\smallskip
\parbox{\linewidth}{\footnotesize Each row represents $h_{r,-d}=q^{-c_L/24+\delta_d+j_*}(\Om[j_*]+\Om[j_*+1]\,q+\cdots)$. The opposite residue has the same series. At $d=r/2$ it is already the same component. Empty cells carry no prediction.}
\end{table}
\clearpage

\phantomsection
\addcontentsline{toc}{section}{References}
\markboth{References}{References}
\begingroup
\small
\apptocmd{\thebibliography}{\setlength{\itemsep}{2.6pt plus .6pt}\setlength{\parsep}{0pt}\raggedright}{}{}
\bibliographystyle{unsrt}
\bibliography{references}

@article{Candelas,
  author         = {P. Candelas and X. C. de la Ossa and P. S. Green and L. Parkes},
  title          = {{A pair of Calabi--Yau manifolds as an exactly soluble superconformal theory}},
  journal        = {Nucl. Phys. B},
  volume         = {359},
  year           = {1991},
  pages          = {21--74},
  doi            = {10.1016/0550-3213(91)90292-6},
  note           = {\href{https://doi.org/10.1016/0550-3213(91)90292-6}{doi:10.1016/0550-3213(91)90292-6}}
}

@article{BCOV,
  author         = {M. Bershadsky and S. Cecotti and H. Ooguri and C. Vafa},
  title          = {{Kodaira--Spencer theory of gravity and exact results for quantum string amplitudes}},
  journal        = {Commun. Math. Phys.},
  volume         = {165},
  year           = {1994},
  pages          = {311--428},
  archivePrefix  = {arXiv},
  eprint         = {hep-th/9309140},
  note           = {\href{https://arxiv.org/abs/hep-th/9309140}{\mbox{arXiv:hep-th/9309140}}}
}

@article{HKQ,
  author         = {{M.-x.} Huang and A. Klemm and S. Quackenbush},
  title          = {{Topological string theory on compact Calabi--Yau: modularity and boundary conditions}},
  journal        = {Lect. Notes Phys.},
  volume         = {757},
  year           = {2009},
  pages          = {45--102},
  archivePrefix  = {arXiv},
  eprint         = {hep-th/0612125},
  note           = {\href{https://arxiv.org/abs/hep-th/0612125}{\mbox{arXiv:hep-th/0612125}}}
}

@article{HKKW,
  author         = {{M.-x.} Huang and S. Katz and A. Klemm and X. Wang},
  title          = {{Refined BPS numbers on compact Calabi--Yau threefolds from Wilson loops}},
  journal        = {JHEP},
  volume         = {08},
  year           = {2025},
  pages          = {178},
  doi            = {10.1007/JHEP08(2025)178},
  archivePrefix  = {arXiv},
  eprint         = {2503.16270},
  note           = {\href{https://arxiv.org/abs/2503.16270}{\mbox{arXiv:2503.16270}}}
}

@misc{GV,
  author         = {R. Gopakumar and C. Vafa},
  title          = {{M-theory and topological strings I, II}},
  archivePrefix  = {arXiv},
  eprint         = {hep-th/9809187},
  relatedEprint  = {hep-th/9812127},
  note           = {\href{https://arxiv.org/abs/hep-th/9809187}{\mbox{arXiv:hep-th/9809187}} and \href{https://arxiv.org/abs/hep-th/9812127}{\mbox{arXiv:hep-th/9812127}}}
}

@article{Thomas,
  author         = {R. P. Thomas},
  title          = {{A holomorphic Casson invariant for Calabi--Yau 3-folds, and bundles on K3 fibrations}},
  journal        = {J. Differential Geom.},
  volume         = {54},
  year           = {2000},
  pages          = {367--438},
  archivePrefix  = {arXiv},
  eprint         = {math/9806111},
  note           = {\href{https://arxiv.org/abs/math/9806111}{\mbox{arXiv:math/9806111}}}
}

@article{MNOP,
  author         = {D. Maulik and N. Nekrasov and A. Okounkov and R. Pandharipande},
  title          = {{Gromov--Witten theory and Donaldson--Thomas theory I, II}},
  journal        = {Compos. Math.},
  volume         = {142},
  year           = {2006},
  pages          = {1263--1285 and 1286--1304},
  archivePrefix  = {arXiv},
  eprint         = {math/0312059},
  relatedEprint  = {math/0406092},
  note           = {\href{https://arxiv.org/abs/math/0312059}{\mbox{arXiv:math/0312059}} and \href{https://arxiv.org/abs/math/0406092}{\mbox{arXiv:math/0406092}}}
}

@article{PT,
  author         = {R. Pandharipande and R. P. Thomas},
  title          = {{Curve counting via stable pairs in the derived category}},
  journal        = {Invent. Math.},
  volume         = {178},
  year           = {2009},
  pages          = {407--447},
  archivePrefix  = {arXiv},
  eprint         = {0707.2348},
  note           = {\href{https://arxiv.org/abs/0707.2348}{\mbox{arXiv:0707.2348}}}
}

@misc{Bridgeland,
  author         = {T. Bridgeland},
  title          = {{Hall algebras and curve-counting invariants}},
  archivePrefix  = {arXiv},
  eprint         = {1002.4374},
  note           = {\href{https://arxiv.org/abs/1002.4374}{\mbox{arXiv:1002.4374}}}
}

@article{Vertex,
  author         = {M. Aganagic and A. Klemm and M. Mari{\~n}o and C. Vafa},
  title          = {{The topological vertex}},
  journal        = {Commun. Math. Phys.},
  volume         = {254},
  year           = {2005},
  pages          = {425--478},
  archivePrefix  = {arXiv},
  eprint         = {hep-th/0305132},
  note           = {\href{https://arxiv.org/abs/hep-th/0305132}{\mbox{arXiv:hep-th/0305132}}}
}

@article{LocalD4,
  author         = {S. Alexandrov and J. Manschot and B. Pioline},
  title          = {{S-duality and refined BPS indices}},
  journal        = {Commun. Math. Phys.},
  volume         = {380},
  year           = {2020},
  pages          = {755--810},
  archivePrefix  = {arXiv},
  eprint         = {1910.03098},
  note           = {\href{https://arxiv.org/abs/1910.03098}{\mbox{arXiv:1910.03098}}}
}

@article{LocalVW,
  author         = {S. Alexandrov},
  title          = {{Vafa--Witten invariants from modular anomaly}},
  journal        = {Commun. Number Theory Phys.},
  volume         = {15},
  year           = {2021},
  pages          = {149--219},
  archivePrefix  = {arXiv},
  eprint         = {2005.03680},
  note           = {\href{https://arxiv.org/abs/2005.03680}{\mbox{arXiv:2005.03680}}}
}

@article{Blowup,
  author         = {S. Alexandrov},
  title          = {{Rank $N$ Vafa--Witten invariants, modularity and blow-up}},
  journal        = {Adv. Theor. Math. Phys.},
  volume         = {25},
  year           = {2021},
  pages          = {275--308},
  archivePrefix  = {arXiv},
  eprint         = {2006.10074},
  note           = {\href{https://arxiv.org/abs/2006.10074}{\mbox{arXiv:2006.10074}}}
}

@article{MSW,
  author         = {J. Maldacena and A. Strominger and E. Witten},
  title          = {{Black hole entropy in M-theory}},
  journal        = {JHEP},
  volume         = {12},
  year           = {1997},
  pages          = {002},
  archivePrefix  = {arXiv},
  eprint         = {hep-th/9711053},
  note           = {\href{https://arxiv.org/abs/hep-th/9711053}{\mbox{arXiv:hep-th/9711053}}}
}

@article{MMT,
  author         = {R. Minasian and G. W. Moore and D. Tsimpis},
  title          = {{Calabi--Yau black holes and $(0,4)$ sigma models}},
  journal        = {Commun. Math. Phys.},
  volume         = {209},
  year           = {2000},
  pages          = {325--352},
  archivePrefix  = {arXiv},
  eprint         = {hep-th/9904217},
  note           = {\href{https://arxiv.org/abs/hep-th/9904217}{\mbox{arXiv:hep-th/9904217}}}
}

@article{GSY,
  author         = {D. Gaiotto and A. Strominger and X. Yin},
  title          = {{The M5-brane elliptic genus: modularity and BPS states}},
  journal        = {JHEP},
  volume         = {08},
  year           = {2007},
  pages          = {070},
  archivePrefix  = {arXiv},
  eprint         = {hep-th/0607010},
  note           = {\href{https://arxiv.org/abs/hep-th/0607010}{\mbox{arXiv:hep-th/0607010}}}
}

@article{GY,
  author         = {D. Gaiotto and X. Yin},
  title          = {{Examples of M5-brane elliptic genera}},
  journal        = {JHEP},
  volume         = {11},
  year           = {2007},
  pages          = {004},
  archivePrefix  = {arXiv},
  eprint         = {hep-th/0702012},
  note           = {\href{https://arxiv.org/abs/hep-th/0702012}{\mbox{arXiv:hep-th/0702012}}}
}

@article{Farey,
  author         = {J. de Boer and M. C. N. Cheng and R. Dijkgraaf and J. Manschot and E. Verlinde},
  title          = {{A Farey tail for attractor black holes}},
  journal        = {JHEP},
  volume         = {11},
  year           = {2006},
  pages          = {024},
  archivePrefix  = {arXiv},
  eprint         = {hep-th/0608059},
  note           = {\href{https://arxiv.org/abs/hep-th/0608059}{\mbox{arXiv:hep-th/0608059}}}
}

@article{Modern,
  author         = {J. Manschot and G. W. Moore},
  title          = {{A modern Fareytail}},
  journal        = {Commun. Number Theory Phys.},
  volume         = {4},
  year           = {2010},
  pages          = {103--159},
  archivePrefix  = {arXiv},
  eprint         = {0712.0573},
  note           = {\href{https://arxiv.org/abs/0712.0573}{\mbox{arXiv:0712.0573}}}
}

@article{Space,
  author         = {J. Manschot},
  title          = {{On the space of elliptic genera}},
  journal        = {Commun. Number Theory Phys.},
  volume         = {2},
  year           = {2008},
  pages          = {803--833},
  archivePrefix  = {arXiv},
  eprint         = {0805.4333},
  note           = {\href{https://arxiv.org/abs/0805.4333}{\mbox{arXiv:0805.4333}}}
}

@article{DM,
  author         = {F. Denef and G. W. Moore},
  title          = {{Split states, entropy enigmas, holes and halos}},
  journal        = {JHEP},
  volume         = {11},
  year           = {2011},
  pages          = {129},
  archivePrefix  = {arXiv},
  eprint         = {hep-th/0702146},
  note           = {\href{https://arxiv.org/abs/hep-th/0702146}{\mbox{arXiv:hep-th/0702146}}}
}

@article{Stability,
  author         = {J. Manschot},
  title          = {{Stability and duality in $\mathcal N=2$ supergravity}},
  journal        = {Commun. Math. Phys.},
  volume         = {299},
  year           = {2010},
  pages          = {651--676},
  archivePrefix  = {arXiv},
  eprint         = {0906.1767},
  note           = {\href{https://arxiv.org/abs/0906.1767}{\mbox{arXiv:0906.1767}}}
}

@article{Flows,
  author         = {J. Manschot},
  title          = {{Wall-crossing of D4-branes using flow trees}},
  journal        = {Adv. Theor. Math. Phys.},
  volume         = {15},
  year           = {2011},
  pages          = {1--42},
  archivePrefix  = {arXiv},
  eprint         = {1003.1570},
  note           = {\href{https://arxiv.org/abs/1003.1570}{\mbox{arXiv:1003.1570}}}
}

@article{Split,
  author         = {A. Collinucci and T. Wyder},
  title          = {{The elliptic genus from split flows and Donaldson--Thomas invariants}},
  journal        = {JHEP},
  volume         = {05},
  year           = {2010},
  pages          = {081},
  archivePrefix  = {arXiv},
  eprint         = {0810.4301},
  note           = {\href{https://arxiv.org/abs/0810.4301}{\mbox{arXiv:0810.4301}}}
}

@article{Meiosis,
  author         = {W. {Van Herck} and T. Wyder},
  title          = {{Black hole meiosis}},
  journal        = {JHEP},
  volume         = {04},
  year           = {2010},
  pages          = {047},
  archivePrefix  = {arXiv},
  eprint         = {0909.0508},
  note           = {\href{https://arxiv.org/abs/0909.0508}{\mbox{arXiv:0909.0508}}}
}

@article{Multicentre,
  author         = {N. Gaddam},
  title          = {{Elliptic genera from multi-centers}},
  journal        = {JHEP},
  volume         = {05},
  year           = {2016},
  pages          = {076},
  archivePrefix  = {arXiv},
  eprint         = {1603.01724},
  note           = {\href{https://arxiv.org/abs/1603.01724}{\mbox{arXiv:1603.01724}}}
}

@article{Mstrings,
  author         = {B. Haghighat and A. Iqbal and C. Koz\c{c}az and G. Lockhart and C. Vafa},
  title          = {{M-strings}},
  journal        = {Commun. Math. Phys.},
  volume         = {334},
  year           = {2015},
  pages          = {779--842},
  archivePrefix  = {arXiv},
  eprint         = {1305.6322},
  note           = {\href{https://arxiv.org/abs/1305.6322}{\mbox{arXiv:1305.6322}}}
}

@article{Minimal,
  author         = {B. Haghighat and A. Klemm and G. Lockhart and C. Vafa},
  title          = {{Strings of minimal 6d SCFTs}},
  journal        = {Fortschr. Phys.},
  volume         = {63},
  year           = {2015},
  pages          = {294--322},
  archivePrefix  = {arXiv},
  eprint         = {1412.3152},
  note           = {\href{https://arxiv.org/abs/1412.3152}{\mbox{arXiv:1412.3152}}}
}

@article{CL,
  author         = {D. Ceppi and G. Lockhart},
  title          = {{M5 branes on ADE singularities: BPS spectrum and partition functions}},
  journal        = {JHEP},
  volume         = {07},
  year           = {2026},
  pages          = {157},
  archivePrefix  = {arXiv},
  eprint         = {2510.19682},
  note           = {\href{https://arxiv.org/abs/2510.19682}{\mbox{arXiv:2510.19682}}}
}

@article{MPS,
  author         = {J. Manschot and B. Pioline and A. Sen},
  title          = {{Wall-crossing from Boltzmann black hole halos}},
  journal        = {JHEP},
  volume         = {07},
  year           = {2011},
  pages          = {059},
  archivePrefix  = {arXiv},
  eprint         = {1011.1258},
  note           = {\href{https://arxiv.org/abs/1011.1258}{\mbox{arXiv:1011.1258}}}
}

@article{JS,
  author         = {D. Joyce and Y. Song},
  title          = {{A theory of generalized Donaldson--Thomas invariants}},
  journal        = {Mem. Amer. Math. Soc.},
  volume         = {217},
  year           = {2012},
  archivePrefix  = {arXiv},
  eprint         = {0810.5645},
  note           = {\href{https://arxiv.org/abs/0810.5645}{\mbox{arXiv:0810.5645}}}
}

@misc{KS,
  author         = {M. Kontsevich and Y. Soibelman},
  title          = {{Stability structures, motivic Donaldson--Thomas invariants and cluster transformations}},
  archivePrefix  = {arXiv},
  eprint         = {0811.2435},
  note           = {\href{https://arxiv.org/abs/0811.2435}{\mbox{arXiv:0811.2435}}}
}

@article{VW,
  author         = {C. Vafa and E. Witten},
  title          = {{A strong coupling test of S-duality}},
  journal        = {Nucl. Phys. B},
  volume         = {431},
  year           = {1994},
  pages          = {3--77},
  archivePrefix  = {arXiv},
  eprint         = {hep-th/9408074},
  note           = {\href{https://arxiv.org/abs/hep-th/9408074}{\mbox{arXiv:hep-th/9408074}}}
}

@article{ABMP,
  author         = {S. Alexandrov and S. Banerjee and J. Manschot and B. Pioline},
  title          = {{Multiple D3-instantons and mock modular forms I}},
  journal        = {Commun. Math. Phys.},
  volume         = {353},
  year           = {2017},
  pages          = {379--411},
  archivePrefix  = {arXiv},
  eprint         = {1605.05945},
  note           = {\href{https://arxiv.org/abs/1605.05945}{\mbox{arXiv:1605.05945}}}
}

@article{AP,
  author         = {S. Alexandrov and B. Pioline},
  title          = {{Black holes and higher depth mock modular forms}},
  journal        = {Commun. Math. Phys.},
  volume         = {374},
  year           = {2019},
  pages          = {549--625},
  archivePrefix  = {arXiv},
  eprint         = {1808.08479},
  note           = {\href{https://arxiv.org/abs/1808.08479}{\mbox{arXiv:1808.08479}}}
}

@article{ABanomaly,
  author         = {S. Alexandrov and K. Bendriss},
  title          = {{Modular anomaly of BPS black holes}},
  journal        = {JHEP},
  volume         = {12},
  year           = {2024},
  pages          = {180},
  archivePrefix  = {arXiv},
  eprint         = {2408.16819},
  note           = {\href{https://arxiv.org/abs/2408.16819}{\mbox{arXiv:2408.16819}}}
}

@article{ABmock,
  author         = {S. Alexandrov and K. Bendriss},
  title          = {{Mock modularity of Calabi--Yau threefolds}},
  journal        = {Adv. Theor. Math. Phys.},
  volume         = {30},
  year           = {2026},
  pages          = {1231--1347},
  archivePrefix  = {arXiv},
  eprint         = {2411.17699},
  note           = {\href{https://arxiv.org/abs/2411.17699}{\mbox{arXiv:2411.17699}}}
}

@article{AGMP,
  author         = {S. Alexandrov and N. Gaddam and J. Manschot and B. Pioline},
  title          = {{Modular bootstrap for D4-D2-D0 indices on compact Calabi--Yau threefolds}},
  journal        = {Adv. Theor. Math. Phys.},
  volume         = {27},
  year           = {2023},
  pages          = {683--744},
  archivePrefix  = {arXiv},
  eprint         = {2204.02207},
  note           = {\href{https://arxiv.org/abs/2204.02207}{\mbox{arXiv:2204.02207}}}
}

@misc{BMT,
  author         = {A. Bayer and E. Macr{\`i} and Y. Toda},
  title          = {{Bridgeland stability conditions on threefolds I: Bogomolov--Gieseker type inequalities}},
  archivePrefix  = {arXiv},
  eprint         = {1103.5010},
  note           = {\href{https://arxiv.org/abs/1103.5010}{\mbox{arXiv:1103.5010}}}
}

@article{Toda,
  author         = {Y. Toda},
  title          = {{Bogomolov--Gieseker type inequality and counting invariants}},
  journal        = {J. Topol.},
  volume         = {6},
  year           = {2013},
  pages          = {217--250},
  archivePrefix  = {arXiv},
  eprint         = {1112.3411},
  note           = {\href{https://arxiv.org/abs/1112.3411}{\mbox{arXiv:1112.3411}}}
}

@article{FT,
  author         = {S. Feyzbakhsh and R. P. Thomas},
  title          = {{Curve counting and S-duality}},
  journal        = {\'Epijournal G\'eom. Alg\'ebrique},
  volume         = {7},
  year           = {2023},
  doi            = {10.46298/epiga.2023.volume7.9818},
  archivePrefix  = {arXiv},
  eprint         = {2007.03037},
  note           = {\href{https://doi.org/10.46298/epiga.2023.volume7.9818}{doi:10.46298/epiga.2023.volume7.9818}, \href{https://arxiv.org/abs/2007.03037}{\mbox{arXiv:2007.03037}}}
}

@article{FT1,
  author         = {S. Feyzbakhsh and R. P. Thomas},
  title          = {{Rank $r$ DT theory from rank $1$}},
  journal        = {J. Amer. Math. Soc.},
  volume         = {36},
  year           = {2023},
  pages          = {795--826},
  archivePrefix  = {arXiv},
  eprint         = {2108.02828},
  note           = {\href{https://arxiv.org/abs/2108.02828}{\mbox{arXiv:2108.02828}}}
}

@misc{Feyz,
  author         = {S. Feyzbakhsh},
  title          = {{Explicit formulae for rank zero DT invariants and the OSV conjecture}},
  archivePrefix  = {arXiv},
  eprint         = {2203.10617},
  note           = {\href{https://arxiv.org/abs/2203.10617}{\mbox{arXiv:2203.10617}}}
}

@article{AFKPS,
  author         = {S. Alexandrov and S. Feyzbakhsh and A. Klemm and B. Pioline and T. Schimannek},
  title          = {{Quantum geometry, stability and modularity}},
  journal        = {Commun. Number Theory Phys.},
  volume         = {18},
  year           = {2024},
  pages          = {49--151},
  archivePrefix  = {arXiv},
  eprint         = {2301.08066},
  note           = {\href{https://arxiv.org/abs/2301.08066}{\mbox{arXiv:2301.08066}}}
}

@article{AFKP,
  author         = {S. Alexandrov and S. Feyzbakhsh and A. Klemm and B. Pioline},
  title          = {{Quantum geometry and mock modularity}},
  journal        = {Commun. Number Theory Phys.},
  volume         = {20},
  year           = {2026},
  pages          = {97--148},
  archivePrefix  = {arXiv},
  eprint         = {2312.12629},
  note           = {\href{https://arxiv.org/abs/2312.12629}{\mbox{arXiv:2312.12629}}}
}

@misc{CYC,
  author         = {S. Alexandrov and S. Feyzbakhsh and A. Klemm and B. Pioline and T. Schimannek},
  collaboration  = {CYCLOPS},
  title          = {{Pushing the boundaries: new MSW invariants for compact Calabi--Yau threefolds}},
  archivePrefix  = {arXiv},
  eprint         = {2612.02600},
  note           = {For the {CYCLOPS} Collaboration, \href{https://arxiv.org/abs/2612.02600}{\mbox{arXiv:2612.02600}}}
}

@misc{DetCY,
  author         = {J. McGovern and E. Scheidegger},
  title          = {{MSW invariants for a determinantal Calabi--Yau threefold}},
  archivePrefix  = {arXiv},
  eprint         = {2612.04265},
  note           = {\href{https://arxiv.org/abs/2612.04265}{\mbox{arXiv:2612.04265}}}
}

@misc{Wrapped,
  author         = {Z.-Z. Wang},
  title          = {{Wrapped M5 branes, ADE currents and the MSW elliptic genus}},
  howpublished   = {To appear}
}

@misc{Count,
  author         = {Z.-Z. Wang},
  title          = {{Worldsheet constructions and multiplet splitting in MSW theory}},
  year           = {2026},
  archivePrefix  = {arXiv},
  eprint         = {2612.41418},
  note           = {\href{https://arxiv.org/abs/2612.41418}{\mbox{arXiv:2612.41418}}}
}

@article{HMM,
  author         = {J. A. Harvey and R. Minasian and G. W. Moore},
  title          = {{Non-abelian tensor-multiplet anomalies}},
  journal        = {JHEP},
  volume         = {09},
  year           = {1998},
  pages          = {004},
  archivePrefix  = {arXiv},
  eprint         = {hep-th/9808060},
  note           = {\href{https://arxiv.org/abs/hep-th/9808060}{\mbox{arXiv:hep-th/9808060}}}
}

@article{OSTY,
  author         = {K. Ohmori and H. Shimizu and Y. Tachikawa and K. Yonekura},
  title          = {{Anomaly polynomial of general 6d SCFTs}},
  journal        = {Progr. Theor. Exp. Phys.},
  volume         = {2014},
  year           = {2014},
  pages          = {103B07},
  archivePrefix  = {arXiv},
  eprint         = {1408.5572},
  note           = {\href{https://arxiv.org/abs/1408.5572}{\mbox{arXiv:1408.5572}}}
}

@article{QQ,
  author         = {F. Denef},
  title          = {{Quantum quivers and Hall/hole halos}},
  journal        = {JHEP},
  volume         = {10},
  year           = {2002},
  pages          = {023},
  archivePrefix  = {arXiv},
  eprint         = {hep-th/0206072},
  note           = {\href{https://arxiv.org/abs/hep-th/0206072}{\mbox{arXiv:hep-th/0206072}}}
}

@article{BF,
  author         = {K. Behrend and B. Fantechi},
  title          = {{Symmetric obstruction theories and Hilbert schemes of points on threefolds}},
  journal        = {Algebra Number Theory},
  volume         = {2},
  year           = {2008},
  pages          = {313--345},
  archivePrefix  = {arXiv},
  eprint         = {math/0512556},
  note           = {\href{https://arxiv.org/abs/math/0512556}{\mbox{arXiv:math/0512556}}}
}

@article{Behrend,
  author         = {K. Behrend},
  title          = {{Donaldson--Thomas type invariants via microlocal geometry}},
  journal        = {Ann. of Math.},
  volume         = {170},
  year           = {2009},
  pages          = {1307--1338},
  archivePrefix  = {arXiv},
  eprint         = {math/0507523},
  note           = {\href{https://arxiv.org/abs/math/0507523}{\mbox{arXiv:math/0507523}}}
}

@article{Darboux,
  author         = {O. Ben-Bassat and C. Brav and V. Bussi and D. Joyce},
  title          = {{A Darboux theorem for shifted symplectic structures on derived Artin stacks, with applications}},
  journal        = {Geom. Topol.},
  volume         = {19},
  year           = {2015},
  pages          = {1287--1359},
  archivePrefix  = {arXiv},
  eprint         = {1312.0090},
  note           = {\href{https://arxiv.org/abs/1312.0090}{\mbox{arXiv:1312.0090}}}
}

@misc{cyclic,
  author         = {O. van Garderen},
  title          = {{Cyclic $A_\infty$ algebras and Calabi--Yau structures in the analytic setting}},
  archivePrefix  = {arXiv},
  eprint         = {2306.00771},
  note           = {\href{https://arxiv.org/abs/2306.00771}{\mbox{arXiv:2306.00771}}}
}

@article{weighted,
  author         = {V. Arena and S. Obinna},
  title          = {{The integral Chow ring of weighted blow-ups}},
  journal        = {Algebra Number Theory},
  volume         = {19},
  year           = {2025},
  pages          = {1231--1258},
  archivePrefix  = {arXiv},
  eprint         = {2307.01459},
  note           = {With an appendix by D.~Abramovich, \href{https://arxiv.org/abs/2307.01459}{\mbox{arXiv:2307.01459}}}
}

@article{Simpson,
  author         = {C. T. Simpson},
  title          = {{Moduli of representations of the fundamental group of a smooth projective variety I}},
  journal        = {Publ. Math. IH\'ES},
  volume         = {79},
  year           = {1994},
  pages          = {47--129},
  doi            = {10.1007/BF02698887},
  note           = {\href{https://doi.org/10.1007/BF02698887}{doi:10.1007/BF02698887}}
}

@article{Kapustka,
  author         = {M. Kapustka},
  title          = {{Geometric transitions between Calabi--Yau threefolds related to Kustin--Miller unprojections}},
  journal        = {J. Geom. Phys.},
  volume         = {61},
  year           = {2011},
  pages          = {1309--1318},
  archivePrefix  = {arXiv},
  eprint         = {1005.5558},
  note           = {\href{https://arxiv.org/abs/1005.5558}{\mbox{arXiv:1005.5558}}}
}

@misc{Davies,
  author         = {R. Davies},
  title          = {{Classification and properties of hyperconifold singularities and transitions}},
  archivePrefix  = {arXiv},
  eprint         = {1309.6778},
  note           = {\href{https://arxiv.org/abs/1309.6778}{\mbox{arXiv:1309.6778}}}
}

@misc{LN,
  author         = {H. Lange and P. E. Newstead},
  title          = {{Higher rank BN-theory for curves of genus 6}},
  archivePrefix  = {arXiv},
  eprint         = {1703.09024},
  note           = {\href{https://arxiv.org/abs/1703.09024}{\mbox{arXiv:1703.09024}}}
}

@article{Li,
  author         = {C. Li},
  title          = {{On stability conditions for the quintic threefold}},
  journal        = {Invent. Math.},
  volume         = {218},
  year           = {2019},
  pages          = {301--340},
  archivePrefix  = {arXiv},
  eprint         = {1810.03434},
  note           = {\href{https://arxiv.org/abs/1810.03434}{\mbox{arXiv:1810.03434}}}
}

@misc{Koseki,
  author         = {N. Koseki},
  title          = {{Stability conditions on Calabi--Yau double/triple solids}},
  archivePrefix  = {arXiv},
  eprint         = {2007.00044},
  note           = {\href{https://arxiv.org/abs/2007.00044}{\mbox{arXiv:2007.00044}}}
}

@misc{FKLR,
  author         = {S. Feyzbakhsh and N. Koseki and Z. Liu and N. Rekuski},
  title          = {{Stability conditions on Calabi--Yau threefolds via Brill--Noether theory of curves}},
  archivePrefix  = {arXiv},
  eprint         = {2509.24990},
  note           = {\href{https://arxiv.org/abs/2509.24990}{\mbox{arXiv:2509.24990}}}
}

@article{RationalBPS,
  author         = {J. Manschot},
  title          = {{BPS invariants of semi-stable sheaves on rational surfaces}},
  journal        = {Lett. Math. Phys.},
  volume         = {103},
  year           = {2013},
  pages          = {895--918},
  archivePrefix  = {arXiv},
  eprint         = {1109.4861},
  note           = {\href{https://arxiv.org/abs/1109.4861}{\mbox{arXiv:1109.4861}}}
}

@article{SurfaceBPS,
  author         = {J. Manschot},
  title          = {{BPS invariants of $\mathcal N=4$ gauge theory on a surface}},
  journal        = {Commun. Number Theory Phys.},
  volume         = {6},
  year           = {2012},
  pages          = {497--516},
  archivePrefix  = {arXiv},
  eprint         = {1103.0012},
  note           = {\href{https://arxiv.org/abs/1103.0012}{\mbox{arXiv:1103.0012}}}
}

@article{VWIterated,
  author         = {J. Manschot},
  title          = {{Vafa--Witten theory and iterated integrals of modular forms}},
  journal        = {Commun. Math. Phys.},
  volume         = {371},
  year           = {2019},
  pages          = {787--831},
  archivePrefix  = {arXiv},
  eprint         = {1709.10098},
  note           = {\href{https://arxiv.org/abs/1709.10098}{\mbox{arXiv:1709.10098}}}
}

@article{EllipticCY,
  author         = {A. Klemm and J. Manschot and T. Wotschke},
  title          = {{Quantum geometry of elliptic Calabi--Yau manifolds}},
  journal        = {Commun. Number Theory Phys.},
  volume         = {6},
  year           = {2012},
  pages          = {849--917},
  archivePrefix  = {arXiv},
  eprint         = {1205.1795},
  note           = {\href{https://arxiv.org/abs/1205.1795}{\mbox{arXiv:1205.1795}}}
}

@article{HallInverse,
 author = {M. Reineke},
 title = {{Counting rational points of quiver moduli}},
 journal = {Int. Math. Res. Not.},
 volume = {2006},
 pages = {70456},
 year = {2006},
 doi = {10.1155/IMRN/2006/70456},
 note = {\href{https://arxiv.org/abs/math/0505389}{\mbox{arXiv:math/0505389}}}
}

@article{Qloc,
 author = {T. Weist},
 title = {{Localization in quiver moduli spaces}},
 journal = {Represent. Theory},
 volume = {17},
 pages = {382--425},
 year = {2013},
 note = {\href{https://arxiv.org/abs/0903.5442}{\mbox{arXiv:0903.5442}}}
}

@misc{Rekuski,
  author = {N. Rekuski},
  title = {{An asymptotic $\Gamma$-BMT inequality}},
  year = {2026},
  note = {\href{https://arxiv.org/abs/2610.31399}{\mbox{arXiv:2610.31399}}}
}

@article{Bloch,
  author = {S. Bloch},
  title = {{Semi-regularity and de Rham cohomology}},
  journal = {Invent. Math.},
  volume = {17},
  year = {1972},
  pages = {51--66}
}

@article{TodaHall,
  author = {Y. Toda},
  title = {{Hall algebras in the derived category and higher-rank DT invariants}},
  journal = {Algebr. Geom.},
  volume = {7},
  year = {2020},
  pages = {240--262},
  note = {\href{https://doi.org/10.14231/AG-2020-008}{doi:10.14231/AG-2020-008}}
}
\endgroup
\end{document}